\documentclass[
aps,
prb,
superscriptaddress,
amsmath,amssymb,
longbibliography, array]{revtex4-2}
\usepackage{bm,physics,mathtools}
\usepackage{graphicx}
\usepackage{xurl}
\usepackage[breaklinks=true,colorlinks=true,citecolor=blue,linkcolor=blue,urlcolor=blue]{hyperref}
\usepackage{setspace}
\usepackage{booktabs} 
\usepackage{xcolor}    
\usepackage{tikz}      
\usetikzlibrary{arrows.meta}  

\makeatletter
\def\l@subsubsection#1#2{}
\def\l@paragraph#1#2{}
\def\l@subparagraph#1#2{}
\newcommand\hidesubsectionsintoc{\def\l@subsection##1##2{}}
\newcommand{\topicrow}[1]{\multicolumn{3}{@{}l}{\rule{0pt}{2.6ex}\textbf{#1}}\tabularnewline[0.4ex]}
\makeatother

\begin{document}

\title{Superconducting Quantum Technology Education in the OpenSuperQPlus project}

\author{Baksa Kolok}
\affiliation{Department of Theoretical Physics, Institute of Physics, Budapest University of Technology and Economics, M\H{u}egyetem rkp. 3., H-1111 Budapest, Hungary}\affiliation{HUN-REN-BME-BCE Quantum Technology Research Group, M\H{u}egyetem rkp. 3., H-1111 Budapest, Hungary}

\author{Vera P. Bader}
\affiliation{Walther-Meißner-Institut, Bayerische Akademie der Wissenschaften, 85748 Garching, Germany}
\author{Daniel Bulmash
}
\affiliation{IQM Quantum Computers, Georg-Brauchle-Ring 23-25, 80992, Munich, Germany}
\author{Xiaolong Deng}
\affiliation{Leibniz Supercomputing Centre, Boltzmannstr. 1, D-85748 Garching, Germany}
\author{Michele Faucci Giannelli}
\affiliation{Department of Microtechnology and Nanoscience, Chalmers University of Technology, 41296 Gothenburg, Sweden}
\author{Quentin~Ficheux}
\affiliation{Univ.~Grenoble Alpes, CNRS, Grenoble INP, Institut N\'eel, 38000 Grenoble,
France}
\author{Stefan Filipp}
\affiliation{Walther-Meißner-Institut, Bayerische Akademie der Wissenschaften, 85748 Garching, Germany}\affiliation{Technical University of Munich, TUM School of Natural Sciences,
Department of Physics, 85748 Garching, Germany}
\author{Amber van Hauwermeiren}
\affiliation{Orange Quantum Systems, Elektronicaweg 2, 2628 XG Delft, The Netherlands.}
\author{Anton Frisk Kockum}
\affiliation{Department of Microtechnology and Nanoscience, Chalmers University of Technology, 41296 Gothenburg, Sweden}

\author{Felix Motzoi}
\affiliation{Institute for Theoretical Physics, University of Cologne, D-50937 Cologne, Germany}
\affiliation{Forschungszentrum J\"ulich GmbH, Peter Gr\"unberg Institute, Quantum Control (PGI-8), 52425 J\"ulich, Germany}

\author{Gheorghe~Sorin~Paraoanu}
\affiliation{Department of Applied Physics,
Aalto University, P.O. Box 15100, FI-00076 Espoo, Finland}
\author{Mikel Sanz}
\affiliation{Department of Physical Chemistry, University of the Basque Country UPV/EHU, Apartado 644, 48080 Bilbao, Spain}
\affiliation{EHU Quantum Center, University of the Basque Country UPV/EHU, Apartado 644, 48080 Bilbao, Spain}
\affiliation{Basque Center for Applied Mathematics (BCAM), Alameda de Mazarredo 14, 48009 Bilbao, Spain}
\author{Vivek Sinha}
\affiliation{QuTech, Delft University of Technology, Delft, The Netherlands}
\author{Frank K. Wilhelm}
\affiliation{Peter-Grünberg-Institute for Quantum Computing Analytics (PGI-12), Forschungszentrum J\"ulich GmbH, 52428 J\"ulich, Germany and Theoretical Physics, Saarland University, 66123 Saarbrücken, Germany}

\author{Andr\'as P\'alyi}
\affiliation{Department of Theoretical Physics, Institute of Physics, Budapest University of Technology and Economics, M\H{u}egyetem rkp. 3., H-1111 Budapest, Hungary}\affiliation{HUN-REN-BME-BCE Quantum Technology Research Group, M\H{u}egyetem rkp. 3., H-1111 Budapest, Hungary}

\date{\today}

\begin{abstract}
Superconducting circuits are a leading platform for quantum computing. Building fault-tolerant processors on this platform requires a workforce that combines multiple disciplines, including computer science, physics, materials science, and electrical and mechanical engineering. 
In this article, we describe and evaluate the education and training activities of OpenSuperQPlus, a European consortium of universities, research centres, and companies that builds superconducting quantum processors. 
Consortium partners reported their educational activities with a common template, giving a snapshot of more than 100 activities. We analyse and evaluate these data through nine questions, covering training paths, learning resources, student engagement, teaching across disciplinary backgrounds, the role of industry, the impact of generative artifical intelligence (AI), hands-on access to hardware, and teaching capacity. Our analysis shows that, collectively, the partners cover the key competencies from circuit quantization to the calibration of real processors, and offer every level of hardware access, from virtual laboratories and cloud processors to dilution-refrigerator practicals. Our study also identifies challenges worthwhile to address, e.g., to extend hardware-specific training beyond the few sites that currently offer it, to rethink teaching, learning, and the evaluation of student performance in the age of generative AI, and to bring machine-learning methods for quantum hardware, already developed in the partners' research, into teaching. We conclude with recommendations for the consortium, for educators establishing teaching in superconducting quantum technology, and for universities, companies, funding agencies, and policymakers.
\end{abstract}

\maketitle

\tableofcontents

\section{Introduction}
\label{sec:introduction}

Superconducting quantum technologies are at the forefront of the global effort to turn quantum computing from a laboratory achievement into a scalable and useful computational platform~\cite{Clarke2008superconducting,Devoret2013superconducting,Kjaergaard2020superconducting}.
Over the past decade, superconducting devices have grown from few-qubit prototypes into processors with tens to more than a hundred qubits~\cite{Arute2019quantum,Kim2023evidence,GoogleQAI2025below}, and some of these processors are open to external users through cloud platforms~\cite{IBMQuantumPlatform,Last2020quantum}.
Single-qubit gate errors below $10^{-4}$ and two-qubit gate errors below $10^{-3}$ have been demonstrated~\cite{Li2024DoubleTransmonCoupler,Marxer2026Above999}, and cryogenic and microwave wiring has been engineered for processors at the 100-qubit scale~\cite{Krinner2019engineering}.
With this increase in qubit quality, quantum error correction has moved from proposal to experiment: superconducting processors have run repeated error-correction cycles on surface-code logical qubits~\cite{Krinner2022realizing}, shown that the logical error rate decreases as the code is enlarged~\cite{GoogleQAI2023suppressing,GoogleQAI2025below}, decoded errors in real time~\cite{GoogleQAI2025below,Caune2026realtime}, and entangled two logical qubits~\cite{Wang2026lattice}.

Nevertheless, the field remains in a highly active development stage.
Today's processors are still noisy~\cite{Preskill2018nisq}, and error correction encodes each logical qubit in many physical qubits~\cite{Fowler2012surface,Bravyi2024high}.
As a result, application-relevant algorithms are estimated to need of the order of a million physical qubits~\cite{Gidney2025rsa,Mohseni2024build}.
Building fault-tolerant, application-relevant quantum computers requires progress not only in qubit design~\cite{Levenson-Falk_2025} and fabrication~\cite{VanDamme2024cmos}, but also in materials science~\cite{deLeon2021materials,Siddiqi2021engineering}, chip packaging~\cite{Kosen2022building}, control electronics~\cite{Brennan2025interfaces}, cryogenics~\cite{Krinner2019engineering,Mohseni2024build}, calibration~\cite{Klimov2024optimizing}, software stacks~\cite{Shehata2026openqse, Burgholzer2026qdmi}, algorithms~\cite{Montanaro2016algorithms, Dalzell2025algorithms}, benchmarking~\cite{Acuaviva2026benchmarking, Zimboras2025kpi}, and error correction~\cite{Mohseni2024build}.
This technological complexity creates a strong and growing need for a skilled, interdisciplinary workforce~\cite{Fox2020preparing,Greinert2023future,OECD2025primer}, which is also reinforced by the rapidly growing investment in the field~\cite{McKinsey2026monitor}.

Future progress will depend on researchers, engineers, technicians, software developers, educators, and application specialists who can work across the boundaries of physics, engineering, computer science, application domains, and industry~\cite{Fox2020preparing,Hughes2022assessing,Greinert2024,Goorney2026job,Hasanovic2022quantum}.
Education and training in superconducting quantum technologies are therefore essential to ensure that the next generation can contribute effectively to this rapidly advancing field and help translate scientific breakthroughs into practical quantum technologies~\cite{Aiello2021achieving,UKQuantumSkills2024}.
This need is also recognised at the European policy level: the Union of Skills names quantum computing among the breakthrough technologies in which European companies struggle to find skilled workers~\cite{EC2025UnionSkills}, and both the Quantum Europe Strategy and the proposed Quantum Act make skills an explicit objective~\cite{EC2025QuantumStrategy,EC2026QuantumAct}.

Training such a workforce is also part of the mission of OpenSuperQPlus (OSQ+), a project of the European Quantum Flagship \cite{deTouzalin2016manifesto,Acin2018roadmap} that builds superconducting quantum computers \cite{CORDIS_OSQplus}.
OSQ+ implements the Flagship's strategic research agenda for superconducting quantum computing \cite{QuantumFlagship2024SRIA} and, in line with European quantum policy \cite{EC2025QuantumStrategy,EC2026QuantumAct,EU2022DigitalDecade,EC2023declaration}, has the long-term goal of a 1,000-qubit quantum computer made in Europe. Its 28 partners from academia, research organisations and industry develop demonstrator systems that will be accessible to scientific and industrial users through cloud platforms, and the project's open-access approach is also meant to build a broad user community and to support the education of the next generation of quantum scientists and engineers. The partners that contributed to this article are listed in Table~\ref{tab:institutions}; together they teach along the whole hardware chain of superconducting quantum computing, from circuit design to the operation of processors.

This article provides a concise overview of the educational activities within OSQ+, with a particular focus on superconducting quantum computing. It situates these efforts within the broader global landscape of quantum technology education~\cite{Kaur2022defining,Metwalli2026ecosystem}, where a rapidly growing international community is actively developing curricula, training programmes, and interdisciplinary skill sets to meet the demands of the emerging quantum workforce~\cite{Aiello2021achieving,Asfaw2022building,Goorney2024masters}. 
The global community also surveys what is taught~\cite{Meyer2022,Meyer2024introductory} and is converging on a common language for the required competences~\cite{Greinert2023towards,Greinert2025extending,Greinert2025CFQTv3}.
In Europe, the work of the DigiQ network of quantum technology master's programmes~\cite{DigiQ} and of three other Quantum Flagship education projects is now being consolidated and scaled by the European Quantum Academy, launched in 2026 under the Quantum Europe Strategy~\cite{EQA2026,EC2025QuantumStrategy}.
National workforce strategies~\cite{NSTC2022workforce,UKQuantumSkills2024} reflect the same momentum, as does the proclamation of 2025 as the International Year of Quantum Science and Technology~\cite{UN2024IYQ}.
In light of this momentum, this article highlights the relevance and timeliness of coordinated educational initiatives, which aim to bridge fundamental science, engineering, and application-driven perspectives. Furthermore, it outlines the diverse entry points into the field of superconducting quantum technologies, emphasizing potential career pathways ranging from quantum physicists and experimental researchers to quantum engineers, hardware specialists, and quantum software developers~\cite{Hughes2022assessing,Greinert2025extending,Goorney2026job}. 
By mapping these trajectories alongside OSQ+ activities, the article aims to clarify how targeted education and training can support the development of a skilled and versatile next-generation quantum workforce.

The intended audience of this article is broad. First, it addresses high-school and university students who are curious about superconducting quantum computing and wish to understand how they might enter this rapidly developing field.
Quantum physics is already part of many secondary-school curricula~\cite{Stadermann2019analysis,KrijtenburgLewerissa2017insights}.
Quantum computing and quantum technologies are also being introduced at this level, both within existing courses and through extracurricular and outreach programmes~\cite{GrageraGarces2025highschool,Economou2020teaching,Bondani2022introducing,Seskir2022quantum}.
For these readers, the article aims to provide orientation: what background knowledge is useful, what kinds of skills are needed, and which educational or career pathways can lead toward contributing to superconducting quantum technologies.
Second, the article is intended for educators, lecturers, outreach coordinators, and curriculum developers who are already active in quantum science and technology education, or who are considering entering this area. For this audience, the article offers a structured overview of OSQ+ education activities, highlights available resources and training formats, and points toward shared practices that may support the development of effective, inclusive, and interdisciplinary quantum education programmes.
Third, the article concludes with recommendations (Sec.~\ref{sec:recommendations}), some of them addressing further stakeholders such as companies, funding agencies and policymakers, who shape the conditions under which such programmes can grow.

This article evaluates the current state of education and training in superconducting quantum technology within OSQ+.
Thirteen of the 28 partners, together with six universities through which partners deliver teaching (Table~\ref{tab:institutions}), reported their educational activities, e.g., degree programmes, courses, and public resources; the data represent a snapshot as of 1 November 2026.
From these data and discussions among the authors, we selected nine questions that matter to students choosing a path and to educators designing one, and we answered each question by a cross-partner reading of the reported activities.
Each activity was classified by type and institution; degree paths were further divided into bachelor and master level (Tables \ref{tab:trainingpaths:bachelor} and \ref{tab:trainingpaths:master}), courses and programmes were mapped onto ten topics within superconducting quantum technology (Table \ref{tab:trainingpaths:sctopics}), and hands-on activities onto levels of hardware access (Sec.~\ref{subsec:handson}).
The data are self-reported, at a fixed date, gathered only within the consortium. Consequently, this is not a systematic European survey; also, it does not measure learning outcomes. 
However, it gives a detailed picture of what a large industry--academia consortium offers for one hardware platform.

The rest of the article is organised as follows.
Section~\ref{sec:analysis} presents our evaluation of the state of play, organised along the nine questions, from training paths and learning resources to generative AI, hands-on access to hardware and teaching capacity.
Section~\ref{sec:recommendations} derives recommendations for the consortium, for educators, and for universities, companies, funding agencies, and policymakers, and Section~\ref{sec:conclusions} concludes.
The reported data are collected in Appendices~\ref{app:universitytrainingpaths}--\ref{app:misc}.

\begin{table}[tbp]
\centering
\small
\renewcommand{\arraystretch}{1.15}
\setlength{\tabcolsep}{4pt}
\caption{Institutions contributing to the OSQ+ education data. The upper block lists the OSQ+ partners; the lower block lists institutions that are not OSQ+ partners but deliver education jointly with an OSQ+ partner. Details of the joint offerings are given in Appendices~\ref{app:universitytrainingpaths}--\ref{app:misc}.}
\label{tab:institutions}
\begin{tabular}{@{}p{0.47\linewidth}p{0.14\linewidth}p{0.33\linewidth}@{}}
\toprule
Institution & Short name & Role in OSQ+ education \\
\midrule
\raggedright Aalto University & Aalto & \raggedright OSQ+ partner \tabularnewline
\raggedright Budapest University of Technology and Economics & BME & \raggedright OSQ+ partner \tabularnewline
\raggedright Chalmers University of Technology & Chalmers & \raggedright OSQ+ partner \tabularnewline
\raggedright Centre National De La Recherche Scientifique & CNRS & OSQ+ partner \tabularnewline
\raggedright Commissariat à l’Energie Atomique et aux Energies Alternatives & CEA & OSQ+ partner \tabularnewline
\raggedright Delft University of Technology & TU Delft & \raggedright OSQ+ partner \tabularnewline
\raggedright Forschungszentrum Jülich GmbH & FZJ & OSQ+ partner \tabularnewline
\raggedright HUN-REN Wigner Research Centre for Physics & Wigner & \raggedright OSQ+ partner \tabularnewline
\raggedright IQM Quantum Computers & IQM & \raggedright OSQ+ partner \tabularnewline
\raggedright Leibniz Supercomputing Centre & LRZ & \raggedright OSQ+ partner \tabularnewline
\raggedright Orange Quantum Systems & OrangeQS & \raggedright OSQ+ partner \tabularnewline
\raggedright University of the Basque Country & EHU & \raggedright OSQ+ partner \tabularnewline
\raggedright Walther Meissner Institute & WMI & \raggedright OSQ+ partner \tabularnewline
\midrule
\raggedright Leiden University & Leiden & \raggedright Joint MSc (QIST) with TU Delft \tabularnewline
\raggedright Ludwig-Maximilians-Universit\"at M\"unchen & LMU & \raggedright Host university; education with OSQ+ partners LRZ and WMI \tabularnewline
\raggedright Saarland University & UdS & \raggedright Host university; education with OSQ+ partner FZJ  \tabularnewline
\raggedright Technical University of Munich & TUM & \raggedright Host university; education with OSQ+ partners LRZ and WMI \tabularnewline
\raggedright Université Grenoble Alpes & UGA & \raggedright Host university; teaching with OSQ+ partners CNRS and CEA \tabularnewline
\raggedright University of Cologne & UZK & \raggedright Host university; education with OSQ+ partner FZJ \tabularnewline
\bottomrule
\end{tabular}
\end{table}

\section{Analysis and evaluation of education activities in OSQ+ }
\label{sec:analysis}

\subsection{Which university training paths are available?}
\label{sec:analysis:trainingpaths}

Developing quantum technology requires the joint effort of at least four disciplines: physics, mathematics, computer science, and electrical engineering.
The most efficient contributors to the field can combine methods and experiences from several of these disciplines.
The OSQ+ partners are committed to training the next generation of researchers and engineers in superconducting quantum technology.
They offer several training paths into the quantum technology community, from traditional physics programmes to interdisciplinary programmes dedicated to quantum technology.

This subsection describes these paths and how they connect.
In particular, we ask which path best suits a student, given their background and interests.
The analysis draws on the education data provided by the partners and collected in Appendices~\ref{app:universitytrainingpaths}--\ref{app:misc}.
Nine related universities, five of them OSQ+ partners and four hosting partner institutes, report 16 degree-level offerings (Tables~\ref{tab:trainingpaths:bachelor} and~\ref{tab:trainingpaths:master}): 5 at bachelor level and 11 at master level.

\begin{table}[tbp]
\centering
\footnotesize
\caption{Bachelor-level training paths reported by OSQ+ related universities. Numbers in parentheses refer to the entries of Appendix~\ref{app:universitytrainingpaths}, from which entry backgrounds and outgoing competences are condensed. EE: electrical engineering; CS: computer science. At TU Delft, astronomy students take both foundational modules.}
\renewcommand{\arraystretch}{1.15}
\setlength{\tabcolsep}{4pt}
\begin{tabular}{@{}p{0.12\linewidth}p{0.30\linewidth}p{0.22\linewidth}p{0.34\linewidth}@{}}
\toprule
Partner & Programme & Entry background & Outgoing competences \\
\midrule
\raggedright Aalto & \raggedright B.Sc.\ in Quantum Technology (\ref{app:aalto:b-sc-in-quantum-technology}) & \raggedright Secondary school & \raggedright Theory and experiment in quantum physics and devices; programming, chip design, nanofabrication \tabularnewline
\raggedright BME & \raggedright Physicist-engineer BSc (\ref{app:bme:physicist-engineer-bsc}) & \raggedright Secondary school & \raggedright Physicist-engineers with R\&D potential for technology-intensive companies \tabularnewline
\raggedright Chalmers & \raggedright Engineering Physics BSc (\ref{app:chalmers:engineering-physics-bsc}) & \raggedright Secondary school & \raggedright Foundations of quantum physics; some group theses in quantum technology research \tabularnewline
\raggedright UdS & \raggedright BSc in Quantum Engineering (\ref{app:uds:bsc-and-msc-in-quantum-engineering}) & \raggedright Secondary school & \raggedright Foundations in physics and engineering \tabularnewline
\raggedright TU Delft & \raggedright Minor Quantum Science and Quantum Information (\ref{app:tu-delft:minor-quantum-science-and-quantum-information}) & \raggedright BSc students in (applied) physics, astronomy, EE, (applied) mathematics or CS & \raggedright Foundations of quantum science and technology; solid-state qubits; interdisciplinary hardware/software project work \tabularnewline
\bottomrule
\end{tabular}
\label{tab:trainingpaths:bachelor}
\end{table}

\textit{Bachelor programmes.}
At the bachelor level, students lay the foundations (Table~\ref{tab:trainingpaths:bachelor}).
Besides general physics programmes, Aalto (App.~\ref{app:aalto:b-sc-in-quantum-technology}), BME (App.~\ref{app:bme:physicist-engineer-bsc}), Chalmers (App.~\ref{app:chalmers:engineering-physics-bsc}), and UdS (App.~\ref{app:uds:bsc-and-msc-in-quantum-engineering}) offer bachelor programmes that combine physics with engineering.
At Aalto, the dedicated Major in Quantum Technology, part of the Bachelor's Programme in Science and Technology, provides a multidisciplinary education in quantum physics, nanofabrication, and computer science from the start.
TU Delft also opens the field to bachelor students of (applied) physics, astronomy, electrical engineering, (applied) mathematics, and computer science through an interdisciplinary minor (App.~\ref{app:tu-delft:minor-quantum-science-and-quantum-information}).

\begin{table}[tbp]
\centering
\footnotesize
\caption{Master-level training paths reported by OSQ+ related universities. Numbers in parentheses refer to the entries of Appendix~\ref{app:universitytrainingpaths}. n.r.: not reported.}
\renewcommand{\arraystretch}{1.15}
\setlength{\tabcolsep}{4pt}
\begin{tabular}{@{}p{0.12\linewidth}p{0.30\linewidth}p{0.22\linewidth}p{0.34\linewidth}@{}}
\toprule
Partner & Programme & Entry background & Outgoing competences\\
\midrule
\raggedright Aalto & \raggedright M.Sc.\ in Engineering Physics, Materials Physics and Quantum Technology major (\ref{app:aalto:m-sc-in-engineering-physics}) & \raggedright Physics, materials science or engineering & \raggedright Theoretical, numerical and experimental physics; careers in industry or research \tabularnewline
\raggedright BME & \raggedright MSc in Physics (\ref{app:bme:msc-in-physics}) & \raggedright Physics or engineering & \raggedright Expertise in applied physics or fundamental research; scientific programming, lab work \tabularnewline
\raggedright Chalmers & \raggedright Physics MSc, Quantum Technology profile track (\ref{app:chalmers:the-quantum-technology-profile-track-in-physics-msc}) & \raggedright Physics, mathematics, EE, materials science or chemical engineering & \raggedright Quantum physics with hands-on device technology; R\&D careers in quantum computing and electronics \tabularnewline
\raggedright Chalmers & \raggedright Nanotechnology MSc, Quantum Engineering profile track (\ref{app:chalmers:the-quantum-engineering-profile-track-in-the-nanotechnology-master-program}) & \raggedright n.r. & \raggedright n.r. \tabularnewline
\raggedright EHU & \raggedright Master in Quantum Science \& Technology (\ref{app:ehu:master-quantum-science-technology-qst}) & \raggedright Physics, engineering physics, mathematics, chemistry or electronic engineering & \raggedright Research at the forefront of quantum physics and technology; preparation for doctoral studies \tabularnewline
\raggedright UdS & \raggedright MSc in Quantum Engineering (\ref{app:uds:bsc-and-msc-in-quantum-engineering}) & \raggedright Quantum engineering or related, with physics and EE credits & \raggedright Scientific work and technological implementation of research; careers in research or the quantum industry \tabularnewline
\raggedright UZK & \raggedright Physics MSc, Specialization in Foundation of Quantum Technology (\ref{app:uzk:physics-msc-specialization-in-foundations-of-quantum-technology-matter-light-and-information}) & \raggedright Physics background & \raggedright Quantum information and technology, with knowledge of underlying physics \tabularnewline

\raggedright TU Delft & \raggedright MSc Applied Physics, Physics for Quantum Devices and Quantum Computing (\ref{app:tu-delft:msc-applied-physics-physics-for-quantum-devices-and-quantum-computing}) & \raggedright (Applied) physics or equivalent; selected other backgrounds via approved bridging routes & \raggedright Advanced applied physics; quantum hardware, superconducting devices, control and error correction through selected courses; independent research \tabularnewline
\raggedright TU Delft, Leiden & \raggedright MSc Quantum Information Science \& Technology (QIST), joint degree (\ref{app:tu-delft:msc-quantum-information-science-technology-qist}) & \raggedright (Applied) physics, astronomy, (applied) mathematics, EE or CS; requisite prior knowledge & \raggedright Quantum information, devices, control, programming, architecture and system integration; interdisciplinary research and design \tabularnewline
\raggedright UGA & \raggedright Master~2 Quantum Information and Quantum Engineering, QIQE (\ref{app:uga:master-2-in-quantum-information-and-quantum-engineering-qiqe}) & \raggedright First year of a science master (M1) & \raggedright Experiments on superconducting circuits and instrumentation; research internship towards a PhD \tabularnewline
\raggedright TUM/LMU & \raggedright Master in Quantum Science \& Technology (\ref{app:tum-lmu:master-quantum-science-technology-qst}) & \raggedright Physics, or engineering or natural science with quantum mechanics & \raggedright Interdisciplinary research and industrial projects; careers in research, industry and services \tabularnewline
\bottomrule
\end{tabular}
\label{tab:trainingpaths:master}
\end{table}

\textit{Master programmes.}
At the master level, students specialize (Table~\ref{tab:trainingpaths:master}).
Six of the 11 master offerings are quantum tracks or majors within physics, applied physics, or nanotechnology masters, offered by Aalto (App.~\ref{app:aalto:m-sc-in-engineering-physics}), BME (App.~\ref{app:bme:msc-in-physics}), Chalmers (Apps.~\ref{app:chalmers:the-quantum-technology-profile-track-in-physics-msc} and~\ref{app:chalmers:the-quantum-engineering-profile-track-in-the-nanotechnology-master-program}), TU Delft, and a joint program between UZK, RWTH, and Uni.~Bonn through the ML4Q German cluster of excellence (App.~\ref{app:uzk:physics-msc-specialization-in-foundations-of-quantum-technology-matter-light-and-information}), and (App.~\ref{app:tu-delft:msc-applied-physics-physics-for-quantum-devices-and-quantum-computing}).
The other five are masters dedicated to quantum science and technology:
Quantum Information Science \& Technology, offered jointly by TU Delft and Leiden University (App.~\ref{app:tu-delft:msc-quantum-information-science-technology-qist});
Quantum Science \& Technology, offered jointly by TUM and LMU with contributions from WMI (App.~\ref{app:tum-lmu:master-quantum-science-technology-qst});
Quantum Science \& Technology at EHU (App.~\ref{app:ehu:master-quantum-science-technology-qst});
Quantum Information and Quantum Engineering at UGA (App.~\ref{app:uga:master-2-in-quantum-information-and-quantum-engineering-qiqe});
and Quantum Engineering at UdS (App.~\ref{app:uds:bsc-and-msc-in-quantum-engineering}).
Superconducting devices are taught at all partner universities, either within a broader course, as at BME (App.~\ref{app:bme:quantum-computing-architectures}) and UdS (App.~\ref{app:uds:bsc-and-msc-in-quantum-engineering}), or in a dedicated course, as at Chalmers (App.~\ref{app:chalmers:superconducting-devices-fundamentals-and-applications}), UZK (App.~\ref{app:uzk:introduction-to-superconducting-qubits}), and EHU, where the Quantum Technologies course develops superconducting circuits from first principles (App.~\ref{app:ehu:quantum-technologies}).

\textit{Research and industry orientation.}
The programmes differ in their emphasis rather than in their ultimate career destinations.
Physics master's programmes with a quantum track typically provide disciplinary depth in the physical principles, modelling and experimental methods underlying quantum technologies.
Dedicated interdisciplinary programmes combine physics, engineering, mathematics and computer science, with particular emphasis on quantum system design and integration.
Both types of programme prepare students for research and industrial careers through specialised coursework, research projects and, where available, professional or business-oriented education.
Homologation modules, such as those offered in the first quarter of QIST (App.~\ref{app:tu-delft:msc-quantum-information-science-technology-qist}), establish a common knowledge base among students from different disciplines~\cite{Ercan2026Homologation} (see Sec.~\ref{sec:qistbackgrounds}),
while multidisciplinary team projects develop their ability to address quantum technology challenges collaboratively.

\textit{Entry points by background.}
Students can reach superconducting quantum technology from several starting points. Table~\ref{tab:entrypoints} is meant as orientation for prospective students; the careers listed are typical, not exclusive.

\begin{table}[tbp]
\centering
\footnotesize
\caption{Entry points into superconducting quantum technology at OSQ+ partners, by the student's starting point. Admission requirements and bridging opportunities vary between programmes. Interdisciplinary master's programmes may additionally incorporate homologation modules to establish a common knowledge base among admitted students.}
\renewcommand{\arraystretch}{1.15}
\begin{tabular}{@{}p{0.22\linewidth}p{0.43\linewidth}p{0.27\linewidth}@{}}
\toprule
Starting point & Path at OSQ+ partners & Typical careers \\
\midrule
\raggedright High school & \raggedright Bachelor in physics, engineering physics, electrical engineering, mathematics, computer science or quantum technology & \raggedright Any of the roles below \tabularnewline \midrule
\raggedright Bachelor studies in relevant disciplines & \raggedright Interdisciplinary quantum minor, where available, followed by suitable MSc studies & \raggedright Preparation for research and engineering careers \tabularnewline \midrule
\raggedright Physics or engineering physics bachelor & \raggedright Quantum track in a physics master or dedicated quantum technology master & \raggedright Quantum physicist, experimental researcher, hardware specialist \tabularnewline \midrule
\raggedright Electrical engineering bachelor & \raggedright Dedicated quantum technology master or eligible physics master via an approved bridging route & \raggedright Quantum engineer, hardware specialist \tabularnewline \midrule
\raggedright Computer science or mathematics bachelor & \raggedright Dedicated quantum technology master, subject to prior-knowledge requirements & \raggedright Quantum software developer, quantum algorithm researcher \tabularnewline 
\bottomrule
\end{tabular}
\label{tab:entrypoints}
\end{table}

\textit{Coverage of superconducting topics.}
Table~\ref{tab:trainingpaths:sctopics} groups the reported courses and programmes by topic in superconducting quantum computing. All 10 organisations teach the principles of superconducting qubits, but in very different depth. Aalto, Chalmers, UGA and the joint TUM–LMU master, whose superconducting courses are taught by WMI,
report specialised courses and practical training in superconducting technology. 
Their students can follow the whole hardware chain, from superconductivity and circuit QED through device design, fabrication, cryogenics and microwave engineering to calibration experiments on real superconducting qubits. 
UZK emphasises the theory and control of superconducting circuits. 
At Delft, the Applied Physics track combines superconducting device and circuit modelling with options in open-system dynamics, noise, numerical control and error decoding.
Cleanroom fabrication and electron microscopy develop experimental skills, and a restricted elective adds microwave instrumentation. 
LRZ approaches the hardware from the system side, evaluating and benchmarking real processors in a course that combines HPC and quantum computing. 
The other programmes take a wider view, in which superconducting qubits are one platform among several. 
BME and EHU teach them in courses that compare different physical implementations, while UdS places them within quantum engineering. 
The joint Delft--Leiden QIST programme connects device physics to programming, cryogenic control electronics and computer architecture through computational projects, Quantum Inspire coursework and research projects.
Table~\ref{tab:trainingpaths:sctopics} compares selected educational activities. 
Its entries do not measure the full capabilities of each institution.

All of the above pathways can lead to specialized research through projects and theses (App.~\ref{app:misc}).

\begin{table}[tbp]
\centering
\footnotesize\linespread{0.80}\selectfont
\renewcommand{\arraystretch}{1.0}
\setlength{\tabcolsep}{4pt}
\setlength{\aboverulesep}{0.25ex}
\setlength{\belowrulesep}{0.4ex}
\begin{tabular}{@{}p{0.44\linewidth}p{0.54\linewidth}@{}}
\toprule
Topic and typical content & Organisations \\
\midrule
\raggedright \textbf{Superconducting qubits: principles and platforms.} Operating principles; qubit types and couplers; architectures and scalability; comparison with other platforms
& \raggedright Aalto (\ref{app:aalto:quantum-circuits}),
BME (\ref{app:bme:quantum-computing-architectures}),
Chalmers (\ref{app:chalmers:superconducting-devices-fundamentals-and-applications}, \ref{app:chalmers:building-and-programming-a-quantum-computer}),
TU Delft (\ref{app:tu-delft:minor-quantum-science-and-quantum-information}, \ref{app:tu-delft:superconductor-quantum-bits-tn3166-b}),
UdS (\ref{app:uds:bsc-and-msc-in-quantum-engineering}),
UZK (\ref{app:uzk:introduction-to-superconducting-qubits}),
EHU (\ref{app:ehu:quantum-computing-and-applications}, \ref{app:ehu:quantum-technologies}),
UGA (\ref{app:uga:solid-state-qubits}),
WMI (\ref{app:tum-wmi:quantum-computing-with-superconducting-qubits-basic-concepts}, \ref{app:tum-wmi:quantum-computing-with-superconducting-qubits-from-fabrication-to-algorithms}),
LRZ (\ref{app:lrz:practical-course-experimental-evaluation-and-characterization-of-quantum-computing-systems}) \tabularnewline
\midrule
\raggedright \textbf{Superconductivity, Josephson circuits and circuit QED.} Josephson effect; SQUIDs; circuit quantization; transmon, flux and fluxonium qubits
& \raggedright Aalto (\ref{app:aalto:quantum-circuits}, \ref{app:aalto:quantum-labs}),
Chalmers (\ref{app:chalmers:superconductivity-and-low-temperature-physics}, \ref{app:chalmers:superconducting-devices-fundamentals-and-applications}),
TU Delft (\ref{app:tu-delft:superconductor-quantum-bits-tn3166-b}, \ref{app:tu-delft:modelling-of-superconducting-devices-ap3472}),
UZK (\ref{app:uzk:introduction-to-superconducting-qubits}),
UGA (\ref{app:uga:solid-state-qubits}),
WMI (\ref{app:tum-wmi:quantum-computing-with-superconducting-qubits-from-fabrication-to-algorithms}, \ref{app:tum-wmi:advanced-lab-course}), EHU (\ref{app:ehu:quantum-technologies}) \tabularnewline
\midrule
\raggedright \textbf{Open-system dynamics and noise characterization.} Lindblad and Kraus descriptions; relaxation and dephasing; noise spectroscopy; dynamical decoupling; error profiles of real devices
& \raggedright Chalmers (\ref{app:chalmers:open-quantum-systems}), TU Delft (\ref{app:tu-delft:quantum-sensing-and-measurement-tn3156}, \ref{app:tu-delft:qubit-dynamics-and-quantum-control-qist4300}),
UZK (\ref{app:uzk:introduction-to-superconducting-qubits}, \ref{app:uzk:quantum-sensing-and-control}),
EHU (\ref{app:ehu:quantum-computing-and-quantum-information-i}, \ref{app:ehu:quantum-computing-and-applications}),
UGA (\ref{app:uga:master-2-in-quantum-information-and-quantum-engineering-qiqe}),
WMI (\ref{app:tum-wmi:quantum-computing-with-superconducting-qubits-from-fabrication-to-algorithms}),
LRZ (\ref{app:lrz:practical-course-experimental-evaluation-and-characterization-of-quantum-computing-systems}) \tabularnewline
\midrule
\raggedright \textbf{Pulse-level control and gate design.} Microwave pulse shaping; optimal and robust control; direct and mediated two-qubit gates; gate-error optimization
& \raggedright TU Delft (gate models and simulated control, \ref{app:tu-delft:theoretical-concepts-of-quantum-hardware-ap3433}, \ref{app:tu-delft:qubit-dynamics-and-quantum-control-qist4300}),
UZK (\ref{app:uzk:introduction-to-superconducting-qubits}, \ref{app:uzk:quantum-sensing-and-control}),
WMI (\ref{app:tum-wmi:quantum-computing-with-superconducting-qubits-from-fabrication-to-algorithms}, \ref{app:tum-wmi:advanced-lab-course}),
LRZ (\ref{app:lrz:practical-course-experimental-evaluation-and-characterization-of-quantum-computing-systems}) \tabularnewline
\midrule
\raggedright \textbf{Calibration, readout and benchmarking protocols.} Spectroscopy; Rabi, Ramsey and echo sequences; $T_1$ and $T_2$; dispersive and single-shot readout; randomized and cross-entropy benchmarking
& \raggedright Aalto (\ref{app:aalto:quantum-labs}),
Chalmers (\ref{app:chalmers:open-quantum-systems}), TU Delft (\ref{app:tu-delft:theoretical-concepts-of-quantum-hardware-ap3433}, \ref{app:tu-delft:quantum-sensing-and-measurement-tn3156}),
UZK (\ref{app:uzk:introduction-to-superconducting-qubits}),
UGA (\ref{app:uga:transmon-qubit-calibration-practicals}),
WMI (\ref{app:tum-wmi:quantum-computing-with-superconducting-qubits-from-fabrication-to-algorithms}, \ref{app:tum-wmi:advanced-lab-course}),
LRZ (\ref{app:lrz:practical-course-experimental-evaluation-and-characterization-of-quantum-computing-systems}) \tabularnewline
\midrule
\raggedright \textbf{Device design and fabrication.} Chip design and simulation; cleanroom processes; link to industrial manufacturing
& \raggedright Aalto (\ref{app:aalto:b-sc-in-quantum-technology}, \ref{app:aalto:quantum-circuits}),
Chalmers (\ref{app:chalmers:fundamentals-of-micro-and-nanotechnology}, \ref{app:chalmers:modeling-and-fabrication-of-micro-nanodevices}),
TU Delft (\ref{app:tu-delft:modelling-of-superconducting-devices-ap3472}, \ref{app:tu-delft:nanotechnology-ap3222}),
UGA (\ref{app:uga:from-nanofabrication-in-research-labs-to-vlsi}),
WMI (\ref{app:tum-wmi:quantum-computing-with-superconducting-qubits-from-fabrication-to-algorithms}) \tabularnewline
\midrule
\raggedright \textbf{Experiments on real superconducting hardware.} Transmon calibration in a dilution refrigerator; Josephson-junction, parametric-amplifier and SQUID experiments; processor evaluation
& \raggedright Aalto (\ref{app:aalto:m-sc-in-engineering-physics}, \ref{app:aalto:quantum-labs}),
Chalmers (\ref{app:chalmers:from-quantum-optics-to-quantum-technologies}, \ref{app:chalmers:open-quantum-systems}),
UGA (\ref{app:uga:transmon-qubit-calibration-practicals}),
WMI (\ref{app:tum-wmi:advanced-lab-course}),
LRZ (\ref{app:lrz:practical-course-experimental-evaluation-and-characterization-of-quantum-computing-systems}) \tabularnewline
\midrule
\raggedright \textbf{Cryogenics and microwave engineering.} Low-temperature physics and dilution refrigerators; microwave engineering; cryoelectronics; quantum-limited amplification
& \raggedright Aalto (\ref{app:aalto:m-sc-in-engineering-physics}),
Chalmers (\ref{app:chalmers:superconductivity-and-low-temperature-physics}, \ref{app:chalmers:the-quantum-engineering-profile-track-in-the-nanotechnology-master-program}), TU Delft (\ref{app:tu-delft:quantum-computer-architecture-qist4400}, \ref{app:tu-delft:electronics-for-physicists-ap3652}),
UGA (\ref{app:uga:master-2-in-quantum-information-and-quantum-engineering-qiqe}, \ref{app:uga:transmon-qubit-calibration-practicals}),
WMI (\ref{app:tum-wmi:quantum-computing-with-superconducting-qubits-from-fabrication-to-algorithms}, \ref{app:tum-wmi:advanced-lab-course}) \tabularnewline
\midrule
\raggedright \textbf{Quantum error correction and error mitigation.} Stabilizer formalism; surface codes; Knill--Laflamme conditions; bosonic (cat) codes
& \raggedright Aalto (\ref{app:aalto:practical-quantum-computing}),
TU Delft (\ref{app:tu-delft:quantum-error-correction-ap3452}),
UdS (\ref{app:uds:introduction-to-quantum-information}),
UZK (\ref{app:uzk:quantum-information-theory}, \ref{app:uzk:introduction-to-superconducting-qubits}),
EHU (\ref{app:ehu:quantum-computing-and-applications}),
UGA (\ref{app:uga:quantum-algorithms}),
WMI (\ref{app:tum-wmi:quantum-computing-with-superconducting-qubits-from-fabrication-to-algorithms}),
LRZ (\ref{app:lrz:practical-course-experimental-evaluation-and-characterization-of-quantum-computing-systems}) \tabularnewline
\midrule
\raggedright \textbf{Quantum programming and processor access.} Qiskit, Cirq and Stim; cloud and on-site processors; HPC--QC integration; full-stack team projects
& \raggedright Aalto (\ref{app:aalto:practical-quantum-computing}),
Chalmers (\ref{app:chalmers:building-and-programming-a-quantum-computer}, \ref{app:chalmers:quantum-computing}),
TU Delft (\ref{app:tu-delft:fundamentals-of-quantum-information-qist4310}),
EHU (\ref{app:ehu:master-quantum-science-technology-qst}),
UGA (\ref{app:uga:quantum-algorithm-practicals-ibm-q}),
WMI (\ref{app:tum-wmi:advanced-lab-course}),
LRZ (\ref{app:lrz:practical-course-experimental-evaluation-and-characterization-of-quantum-computing-systems}) \tabularnewline
\bottomrule
\end{tabular}
\caption{Superconducting quantum computing topics in the programmes and courses reported by OSQ+ partners; numbers in parentheses refer to Appendices~\ref{app:universitytrainingpaths} and~\ref{app:courses}. Overview courses covering several qubit platforms count in the first row, and elsewhere only where they treat the topic in depth.}
\label{tab:trainingpaths:sctopics}
\end{table}

\subsection{What are public resources we use and recommend?}
\label{sec:recommended-resources}

Learning material on quantum computing is abundant, but newcomers to
superconducting quantum technology often lack a sense of the order in
which to read it. Introductory quantum information texts rarely mention
circuits, while the research literature assumes fluency in both quantum
optics and microwave engineering. Table~\ref{tab:recommended-resources}
lists the openly available or widely accessible resources
that OSQ+ partners use in their teaching or
recommend to students. Resources developed by OSQ+ partners themselves
are discussed in Sec.~\ref{sec:partner-public-resources}. One example shared by the two lists is the circuit textbook used in Delft's Modelling of Superconducting Devices course (App.~\ref{app:tu-delft:modelling-of-superconducting-devices-ap3472}). The list reflects what partners
reported; it is not a systematic review, and leaving out a resource
implies no judgement about it.
 
\begin{table}[tbp!]
\caption{Public resources recommended by OSQ+ partners, ordered along a
learning path. Levels indicate where partners find each resource most
useful.}
\label{tab:recommended-resources}
\footnotesize
\begin{tabular}{@{}p{0.34\linewidth}p{0.20\linewidth}p{0.38\linewidth}@{}}
\hline\hline
\raggedright Resource & \raggedright Type, level & \raggedright Why we recommend it \tabularnewline
\hline
\topicrow{Quantum information foundations}
\raggedright Watrous, \emph{Understanding Quantum Information and Computation}~\cite{watrous2025understanding}
  & \raggedright Free online course (IBM), notes; BSc--MSc
  & \raggedright Needs only linear algebra; suits engineers and computer scientists \tabularnewline
\hline
\topicrow{Quantum circuits and circuit QED}
\raggedright Ciani, DiVincenzo, Terhal, \emph{Lecture Notes on Quantum Electrical Circuits}~\cite{ciani2024lecture}
  & \raggedright Open-access notes; MSc--PhD
  & \raggedright Systematic path from Kirchhoff's laws to quantized circuits \tabularnewline
\raggedright Vool, Devoret, \emph{Introduction to quantum electromagnetic circuits}~\cite{vool2017introduction}
  & \raggedright Tutorial article; MSc
  & \raggedright Short, pedagogical entry to circuit quantization \tabularnewline
\raggedright Garc\'ia Ripoll, \emph{Quantum Information and Quantum Optics with Superconducting Circuits}~\cite{garciaripoll2022quantum}
  & \raggedright Textbook; MSc--PhD
  & \raggedright Links circuits, quantum optics and quantum information \tabularnewline
\raggedright Blais \emph{et al.}, \emph{Circuit quantum electrodynamics}~\cite{blais2021circuit}
  & \raggedright Review; MSc--PhD
  & \raggedright Standard reference on circuit QED \tabularnewline
\raggedright Krantz \emph{et al.}, \emph{A quantum engineer's guide to superconducting qubits}~\cite{krantz2019quantumengineersquide}
  & \raggedright Review; MSc--PhD
  & \raggedright Engineering view of design, control and readout \tabularnewline
\raggedright Devoret, Wallraff, Martinis, \emph{Superconducting qubits: a short review}~\cite{devoret2004superconductingqubits}
  & \raggedright Lecture notes; MSc--PhD
  & \raggedright Physical intuition behind today's qubits \tabularnewline
\hline
\topicrow{Operating a processor}
\raggedright L.~Chen, PhD thesis~\cite{chen2025addressing}
  & \raggedright Open-access thesis; MSc--PhD
  & \raggedright Detailed account of processor calibration \tabularnewline
  \raggedright M\"uller, Calarco, Motzoi, \emph{Quantum Control}~\cite{quantumcontrolintro}
  & \raggedright Lecture notes; MSc--PhD
  & \raggedright Introductory notes for quantum control methods \tabularnewline
\raggedright Google Quantum AI, \emph{Hands-on quantum error correction}~\cite{googleqai2024qec}
  & \raggedright Free online course; MSc--PhD
  & \raggedright Practical surface-code course with open-source tools \tabularnewline
\hline
\topicrow{Curated gateway}
\raggedright InstituteQ, \emph{Open educational materials}~\cite{instituteq_oem}
  & \raggedright Web collection; all levels
  & \raggedright Material organized by learning goal \tabularnewline
\hline\hline
\end{tabular}
\end{table}
 
The table follows a learning path we found repeatedly in partner
curricula. Watrous' course~\cite{watrous2025understanding}, used at BME as
the core material of a quantum information course, gives a common
starting point for students from physics, engineering and computer
science. The step specific to superconducting technology is circuit
quantization. Here partners recommend the lecture notes of Ciani
\emph{et al.}~\cite{ciani2024lecture}, which begin with a question
natural to physicists and engineers alike: how do Kirchhoff's laws carry
over to quantum mechanics? The tutorial by Vool and
Devoret~\cite{vool2017introduction} offers a shorter first reading, and
the textbook by Garc\'ia Ripoll~\cite{garciaripoll2022quantum} a
course-length treatment. The reviews by Blais
\emph{et al.}~\cite{blais2021circuit}, Krantz
\emph{et al.}~\cite{krantz2019quantumengineersquide}, and Devoret
\emph{et al.}~\cite{devoret2004superconductingqubits} then take students
to the research frontier.
 
Pedagogical material on operating a processor, i.e., calibration and error correction, remains scarce, although
this is where much of the demand for skilled people lies. Partners turn
to research theses, which document calibration procedures in far more
detail than journal articles~\cite{chen2025addressing}, and to the
error-correction course by Google Quantum AI~\cite{googleqai2024qec},
which brings students to current research within a few hours. A useful pedagogical introduction to to practical quantum control methods is given in \cite{quantumcontrolintro}. For
learners looking for their next step, InstituteQ maintains a curated
collection of open materials~\cite{instituteq_oem}.
 
These recommendations will age at different rates. Textbooks and reviews
on circuit quantization and circuit QED describe stable physics, whereas
online courses and platforms change quickly; links should be read as a
snapshot at the time of data collection.









\subsection{What are useful public resources we provide?}
\label{sec:partner-public-resources}

The public resources for education offered by OSQ+ partners reflect the breadth of backgrounds of people who want (and/or need) to learn about quantum computing. Potential learners range from the general public, policymakers, and professionals without a (quantum) physics background, to undergraduate and graduate students in physics and established researchers. To meet this demand, there are several categories of resources for education offered: online written and interactive education materials, access to quantum computers, information about tools for running quantum computers, and various outreach efforts to the general public. Below, we provide more information about each of these categories.

\emph{Education materials.}
Online education materials provided by OSQ+ partners are listed in Table~\ref{tab:education-material}. As shown there, TU Delft, Aalto, IQM, and Wigner provide extensive collections of courses and/or course materials, ranging from short introductions to deep dives into advanced topics. The materials in these collections span written notes, interactive widgets, and explanatory videos with animations, with something for learners at all levels. In addition, Chalmers and UdS make lecture notes or self-study decks from their BSc and MSc courses on quantum information available to anyone interested, with a target audience of university students and working professionals in adjacent fields. Delft's resources span device physics, architecture, algorithms, and error correction. School of Quantum videos and QuTech360 recordings can be used independently; the Academy also offers paid professional courses (App.~\ref{app:tu-delft:qutech-academy-and-online-professional-education}). 

\begin{table}
\centering
\footnotesize
\caption{Education material made freely available by OSQ+ partner universities and companies.}
\renewcommand{\arraystretch}{1.15}
\setlength{\tabcolsep}{4pt}
\begin{tabular}{@{}p{0.12\linewidth}p{0.60\linewidth}p{0.12\linewidth}p{0.10\linewidth}@{}}
\toprule
Partner & Material & Level & Reference \\
\midrule
\raggedright TU Delft & 
\raggedright QuTech Academy online course materials, School of Quantum videos and QuTech360 research seminars
& \raggedright All levels 
& \raggedright \cite{QuTechAcademy} 
\tabularnewline
\raggedright TU Delft/FZJ & \raggedright Open-access lecture notes on quantum electrical circuits & \raggedright MSc & \raggedright \cite{ciani2024lecture} \tabularnewline
\raggedright TU Delft & \raggedright qgym tutorial notebooks for reinforcement learning in quantum compilation & \raggedright BSc/MSc & \raggedright \cite{qgym2023} \tabularnewline

\raggedright Aalto & 
\raggedright InstituteQ: several courses with interactive written chapters
& \raggedright All levels
& \raggedright \cite{instituteq_oem} 
\tabularnewline
\raggedright IQM & 
\raggedright IQM Academy: interactive learning modules, tutorial Jupyter notebooks
& \raggedright All levels
& \raggedright \cite{IQMAcademy} 
\tabularnewline
\raggedright Wigner & 
\raggedright Quantum Circuit Repository: an open repository for quantum circuits, algorithms, code and teaching material
& \raggedright All levels
& \raggedright \cite{QuantumCircuitRepository} 
\tabularnewline
\raggedright Wigner & 
\raggedright QCanvas: an open-access web platform for teaching and learning quantum computing, working as an infinite shared canvas 
& \raggedright All levels
& \raggedright \cite{QCanvas} 
\tabularnewline
\raggedright Chalmers & 
\raggedright Lecture notes from an MSc course on the theory of quantum computing, mostly quantum algorithms 
& \raggedright BSc--MSc
& \raggedright \cite{Kockum2023} 
\tabularnewline
\raggedright UdS & 
\raggedright Self-study deck from an undergraduate course on quantum information 
& \raggedright BSc--MSc
& \raggedright --- 
\tabularnewline
\raggedright EHU & 
\raggedright QuSquare: an open-source, hardware-agnostic benchmark suite for pre-fault-tolerant quantum processors, together with the openly available code and data of a cross-platform benchmark of nine cloud-accessible processors 
& \raggedright All levels
& \raggedright \cite{AgPS26,HS26} 
\tabularnewline
\bottomrule
\end{tabular}
\label{tab:education-material}
\end{table}

\emph{Access to quantum computers.}
Through Quantum Inspire~\cite{QuantumInspire}, the public quantum computing platform developed by QuTech (TU Delft and TNO), users can access the superconducting Tuna processors, with 5, 9, and 17 qubits~\cite{QITransmons}. 
Registration is free. Registered users can execute circuits on shared hardware and simulators free of charge for eligible non-commercial educational and research purposes.
Commercial use requires separate arrangements~\cite{QITerms}. Similarly, IQM provides access through IQM Resonance~\cite{IQMResonance} to several superconducting quantum processors, with the largest currently having 54 qubits. These platforms enable learners to implement quantum algorithms and investigate the behaviour and limitations of real quantum computing systems.

\emph{Tools for running quantum computers.}
OrangeQS provide extensive education materials for users of their open-source operating system Juice, used to control superconducting quantum computers~\cite{Juice}. Chalmers provides materials for learning Tergite~\cite{Tergite}, an open-source software stack for running quantum computers, and Bragi-quantum~\cite{Bragi}, an open-source calibration toolkit capable of bring-up and fast calibration of large QPUs. 

\emph{Engaging the general public.}
Several OSQ+ partners do various outreach events about quantum computing for the general public. Examples include Chalmers arranging an open house for its quantum-computing lab during the International Science Festival Gothenburg, and WMI doing the same during a campus open day, as well as WMI having exhibits showcasing quantum processors at various museums (App.~\ref{app:wmi:superconducting-quantum-processors-presented-as-exhibits}) and hosting, in collaboration with Munich Quantum Valley (MQV), an interactive booth on quantum computing at public events such as trade fairs (App.~\ref{app:wmi:booths-at-public-science-and-technology-events-in-collaboration-with-mqv}, \ref{app:wmi:open-day-and-tum-campus-open-day}).

\subsection{What methods do we use to engage students?}\label{sec:engagestudents}

Across partners, student engagement relies on a small number of recurring mechanisms. They span the whole educational pathway, from first contact at the bachelor level to full integration into research teams at the PhD level.

\emph{Hands-on access to real quantum hardware.}
The most direct way to engage students is to let them work and gain experience
with real devices. At Institut N\'eel, students take part in practicals in
which they learn to calibrate qubits on a dedicated setup, including a dilution
refrigerator
(App.~\ref{app:uga:transmon-qubit-calibration-practicals}),
and implement quantum algorithms on IBM Quantum
(App.~\ref{app:uga:quantum-algorithm-practicals-ibm-q}).
At WMI, hands-on quantum laboratory courses give students practical experience
with quantum technologies and experimental techniques
(App.~\ref{app:tum-wmi:advanced-lab-course}).
At Aalto, the Quantum Labs course includes the characterization of transmon
devices (App.~\ref{app:aalto:quantum-labs}), and the Aalto Q-20 superconducting
quantum computer is used in some of the courses
(App.~\ref{app:aalto:m-sc-in-engineering-physics}).
At LRZ, a practical course organised jointly with TUM and LMU gives students
direct exposure to real quantum hardware through the BEAST testbed
(App.~\ref{app:lrz:practical-course-experimental-evaluation-and-characterization-of-quantum-computing-systems}).
Where cryogenic access is not feasible, cloud platforms offer an alternative
such as the IQM Resonance service (App.~\ref{app:iqm:iqm-resonance}).
At WMI, students access and measure real quantum devices via the cloud during
lectures, performing quantum gates and coherence measurements (T$_1$ and
T$_2$). Similar experiences are available at Chalmers where students can
perform measurements on small QPUs during lab courses or summer projects
(Apps.~\ref{app:chalmers:open-quantum-systems}
and~\ref{app:chalmers:internships}).
At TU Delft, students use Quantum Inspire to execute quantum circuits on real
superconducting processors and explore the effects of hardware constraints and
noise (App.~\ref{app:tu-delft:quantum-inspire}), while EHU students benefit
from access to an IBM System Two through the Ikerbasque-IBM quantum center
(App.~\ref{app:ehu:master-quantum-science-technology-qst}).
IQM Resonance offers some free circuit-level execution on IQM quantum computers
in the cloud. Finally, the OrangeQS Virtual Quantum R\&D Lab allows to practise
the characterization and tune-up of superconducting qubits in a simulated setup
(App.~\ref{app:orangeqs:virtual-quantum-r-d-lab}); more details are provided in
Section~\ref{subsec:handson}.

\emph{Integration into research and project work.}
Chalmers integrates students into the full QPU life cycle. Experimental PhD
students contribute to the design, fabrication, and measurement of QPUs.
Theoretical PhD students gain comparable experience in algorithm development
and QPU modelling. Master's students attend classroom and laboratory courses in
their first year and join these research activities in their second.
At TU Delft, two recent teams in the QIST Multidisciplinary Team Project
worked on real superconducting processors accessed through Quantum
Inspire~\cite{QuantumInspire}: in 2025, a team compared quantum phase
estimation on an emulator and on Tuna-5~\cite{QuTechTuna5}, and in 2026 another
built a conversational workflow for the Quantum Approximate Optimization
Algorithm (QAOA) and ran it on Tuna-17~\cite{QuTechTuna17}. Limited hardware
availability led students to reflect on which claims the measurements could
support and which questions had to be addressed in simulation. Both teams also
presented their work to academic and industrial audiences
(Apps.~\ref{app:tu-delft:qist-multidisciplinary-team-project-mdp}
and~\ref{app:tu-delft:delft-quantum-showcase}).

Internships offer a further way into research: in the QIQE master at UGA the
entire spring semester is a research internship in a laboratory or industrial
environment
(App.~\ref{app:uga:master-2-in-quantum-information-and-quantum-engineering-qiqe}),
and the UZK MSc specialization includes an optional research internship
(App.~\ref{app:uzk:physics-msc-specialization-in-foundations-of-quantum-technology-matter-light-and-information}).
Aalto offers summer internships (App.~\ref{app:aalto:summer-internships}) and
Chalmers several internships every year in experimental and theoretical quantum
technology (App.~\ref{app:chalmers:internships}), while TUM PREP invites
Bachelor's and Master's students from selected partner universities abroad to
spend about 8 weeks on a research project at TUM
(App.~\ref{app:tum-wmi:tum-prep}).
Most partners also offer BSc and MSc thesis projects within their quantum
research groups, covering both experimental and theoretical topics
(Apps.~\ref{app:aalto:thesis-work}, \ref{app:chalmers:thesis-work}
and~\ref{app:tu-delft:thesis-work}).
For many students, this is the first sustained experience working within a
research team.

\emph{Challenge-based formats and hackathons.}
Competitive, playful formats lower the barrier to entry and encourage
experimentation. IQM runs hackathons and challenges
(App.~\ref{app:iqm:webinars-and-hackathons}). WMI's Qlympics are a
challenge-based environment in which students solve assigned exercises and
deepen their understanding through interactive tasks.
The Munich-based student club PushQuantum offers real-world focused education
in quantum tech for students from all disciplines through workshops,
hackathons, and visits to companies working in the quantum technology sector
(App.~\ref{app:tum:pushquantum}).
Chalmers also sponsors hackathons, such as those organised by Chalmers Next
Labs (App.~\ref{app:chalmers:hackathons}), which engage students at all levels.

\emph{Seminars and journal clubs, including student-led ones.}
Regular seminars expose students to a broad range of academic and industry
perspectives. Some formats are deliberately designed by and for early-career
researchers. Aalto's Entangled Seminar, run by the Department of Applied
Physics, is an initiative for postdocs and students in which staff and
professors are deliberately excluded, creating a space where junior researchers
can speak freely.
The Quantum Pizza Seminars at EHU follow a similar spirit, being organised by
and for PhD students and postdocs.
Aalto also hosts the Aalto Quantum Physics seminar, where students are
encouraged to give talks alongside external speakers, and InstituteQ organizes
a high-level colloquium covering quantum materials, devices, and software.
WMI's journal club is open to participants from Bachelor's students to
postdoctoral researchers and beyond
(App.~\ref{app:tum-wmi:journal-club}). It trains students to critically read
the literature by evaluating interpretations, questioning assumptions, and
discussing the significance and limitations of published results.
WMI additionally organises the Superconducting Quantum Circuits seminar, where
students present state-of-the-art developments in the field
(App.~\ref{app:tum-wmi:seminar-superconducting-quantum-circuits}).
QuTech360 seminars bring research from different QuTech divisions to a common
audience (App.~\ref{app:tu-delft:qutech-academy-and-online-professional-education}).
Recordings on topics including quantum hardware and control electronics can be
reused in teaching. All universities also run research seminars that are open
to students of all levels.

\emph{Schools.}
Schools provide intensive, immersive exposure to the field and a chance to
network beyond the home institution. Aalto and InstituteQ have regularly
organised such schools, including \emph{Open Quantum Systems and Mesoscopic
Physics} (Vierum\"aki, Finland, 7--12 December 2025) and the \emph{Spring
School on Quantum Optics in Coherent Circuits} (Kilpisj\"arvi, Lapland,
4--10 May 2026). Chalmers, through the WACQT Graduate School, organises a
biennial summer school for PhD students (most recently 18--22 August 2025 at
Aspen\"as Herrg\aa rd, near Gothenburg; App.~\ref{app:chalmers:wacqt-summer-school}), and WACQT also supports the Quantum
Autumn School (Stockholm, 3--7 November 2025).
At TU Delft, the IEEE EDS Quantum Technologies Summer School combined lectures
with laboratory and cleanroom visits, company interactions and group
presentations of scientific papers in its August 2025 programme
(App.~\ref{app:tu-delft:ieee-eds-quantum-technologies-summer-school}).
Industry partners also organise schools: the IQM Quantum School, held online in
December 2025 and again in August 2026, reached about 1500 students worldwide
with 9 hours of lectures and interactive labs on the IQM Resonance platform
(App.~\ref{app:iqm:iqm-quantum-school}). 

\emph{Contact with industry.}
Many of our education activities bring students into direct contact with the
quantum industry. The interaction is bi-directional, with companies
contributing to teaching activities and students carrying out research in
companies.
Examples of the former are IQM giving invited lectures in Aalto's Quantum
Circuits course (App.~\ref{app:aalto:quantum-circuits}), the TUM--LRZ--LMU
practical course on quantum computing systems including vendor talks
(App.~\ref{app:lrz:practical-course-experimental-evaluation-and-characterization-of-quantum-computing-systems}),
the CEO of a superconducting-circuit start-up contributing to the UGA QIQE
seminar series (App.~\ref{app:uga:qiqe-and-nanophysics-seminars}), and the TUM
student initiative PushQuantum that organizes visits to quantum companies
(App.~\ref{app:tum:pushquantum}).
In the opposite direction, the QIST business-oriented route at TU Delft
includes an application-oriented project with a company
(App.~\ref{app:tu-delft:msc-quantum-information-science-technology-qist}), the
QIQE research internship at UGA can be carried out in an industrial environment
(App.~\ref{app:uga:master-2-in-quantum-information-and-quantum-engineering-qiqe}),
and students at Chalmers can carry out their master and PhD projects at
companies such as SAAB, AstraZeneca, and Ericsson (App.~\ref{app:chalmers:thesis-work}).
Such contact shows students concrete career paths and keeps their training
close to the needs of the companies building superconducting quantum
computers; Section~\ref{sec:uni_private_complement} discusses these links in
more detail.

Taken together, these mechanisms are complementary and give students
several ways in, depending on their interests and personalities. Some
start from the lab bench, where hardware access and project work build
practical skills; others from challenges and hackathons, which build
motivation; and others from seminars, journal clubs and schools, which
build scientific culture and community. Because these formats overlap, a
student who enters through one can naturally move on to the others as
they progress.

\subsection{How do we adjust subjects toward audiences with different backgrounds?}
\label{sec:qistbackgrounds}

Superconducting quantum technology draws on physics, electrical engineering, computer science and materials science, and most classes mix students from several of these disciplines. A common difficulty is a course that silently assumes one of these backgrounds: physicists meet unfamiliar circuit and microwave terminology, engineers meet the formalism of quantum mechanics without its motivation, and computer scientists meet both. The partners address this in three complementary ways: by bridging gaps before or at the start of a programme, by designing individual courses to be accessible from more than one background, and by using shared project and laboratory work as common ground.

\emph{Bridging at entry.}
In the QIST joint MSc at TU Delft and Leiden University, students build a common foundation through a compulsory first-quarter component called homologation~\cite{Ercan2026Homologation} (App.~\ref{app:tu-delft:msc-quantum-information-science-technology-qist}). Instructors teach undergraduate material at graduate pace in three clusters: quantum physics and mathematics, computer science and information theory, and electronics and computer engineering. In consultation with instructors, students select the two clusters that best complement their prior knowledge, but all students must pass an examination in each of the three clusters. Students thus follow different routes to the same assessment. The clusters use a flipped-classroom approach: students study material independently and use contact time to solve problems, discuss their reasoning and clarify concepts with instructors, while the Orientation Team Project running in parallel lets them apply what they learn in multidisciplinary teams~\cite{Ercan2026Homologation}. 

The Delft minor in Quantum Science and Quantum Information follows the same principle at bachelor level: students start with a foundational module in either quantum physics or information and computation, depending on their background (App.~\ref{app:tu-delft:minor-quantum-science-and-quantum-information}). At UGA, the bridging begins before admission: quantum-oriented elective lectures are available in the curricula that lead to the Master~2 in Quantum Information and Quantum Engineering, and applicants are strongly encouraged to take them. 
The master itself then opens with general lectures, for example on quantum optics and open quantum systems, that consolidate the quantum-physics knowledge of all students (App.~\ref{app:uga:master-2-in-quantum-information-and-quantum-engineering-qiqe}).

\emph{Courses designed for more than one background.}
Several courses are built so that students from different disciplines can enter them on equal terms. At BME, the course Quantum Information Processing requires only linear algebra and is based on Watrous' lecture notes, so that engineering students without a background in quantum physics can follow it (App.~\ref{app:bme:quantum-information-processing}; Table~\ref{tab:recommended-resources}). Chalmers offers the course Quantum engineering, aimed explicitly at electrical engineers, materials scientists and other applied physicists entering nanoscale physics (App.~\ref{app:chalmers:quantum-engineering}). At EHU, the Quantum Technologies course develops superconducting circuits from classical circuit theory and the Josephson relations before quantising them, so that students arriving from engineering recognise the starting point and those arriving from physics recognise the destination (App.~\ref{app:ehu:quantum-technologies}). At UGA, the Quantum Algorithms course explains quantum programming as distinct from classical programming for a broad audience (App.~\ref{app:uga:quantum-algorithms}). At Aalto, quantum courses are offered by departments of physics, of electronics and nanoengineering, and of computer science, and the Quantum Labs course is organised jointly by two departments (Apps.~\ref{app:aalto:quantum-labs}, \ref{app:aalto:practical-quantum-computing} and~\ref{app:aalto:introduction-to-quantum-technology}), so that each discipline meets the subject in its own terms.

\emph{Shared practice as common ground.}
Laboratories and team projects are where students from different backgrounds converge. At EHU, the Quantum Labs course is explicitly described as the point at which students from different backgrounds acquire a common experimental practice, independently of the platform on which they later specialise (App.~\ref{app:ehu:quantum-labs}). In QIST, the Orientation Team Project in the first year and the Multidisciplinary Team Project in the second year bring students with different technical backgrounds together on open-ended challenges (Apps.~\ref{app:tu-delft:msc-quantum-information-science-technology-qist} and~\ref{app:tu-delft:qist-multidisciplinary-team-project-mdp}). 

\emph{What needed adjustment, and what remains difficult.}
Student feedback has been reported to the QIST homologation~\cite{Ercan2026Homologation}. The first cohort (2023--24) raised a different problem in each cluster: the quantum physics schedule was too compressed, some students found the mathematics too easy, students asked for earlier and more explicit mathematical intuition in computer science and information theory, and the electronics material was dense, heavy in jargon and short of exercises. Instructors responded by rescheduling, adding topics and a reader, and coordinating more closely between clusters. Feedback from the 2025--26 cohort shows, however, that pacing in quantum physics, intuition-building in computer science and information theory, and the density of the electronics material were only partially resolved. The self-assessment test used to support cluster choice was not perceived as useful and has been discontinued from 2026--27 onward, leaving the choice to instructor consultation alone. The authors conclude that ongoing feedback loops and alignment between instructors are essential to keep such a module responsive: bridging modules for mixed cohorts are not designed once but revised continually.

\subsection{How do university and non-university education activities complement each other?}
\label{sec:uni_private_complement}

Degree programmes are not the only route into superconducting quantum technology. The partners also report two kinds of non-university education: activities outside the degree curriculum, such as schools, hackathons, workshops and professional courses, even when a university runs them (App.~\ref{app:nonuniversity}); and activities run by organisations other than universities, in particular companies that build quantum computers or the software that controls them. Two OSQ+ partners, IQM and OrangeQS, are such companies, and both report educational activities, from online courses and schools to cloud access, on-site systems and virtual laboratories (Apps.~\ref{app:nonuniversity}, \ref{app:resourcesandservices} and~\ref{app:misc}). Companies can offer what universities find hard to provide on their own: access to current hardware and to the software that runs it, short formats that reach many learners at once, and direct contact with the employers of future graduates. Universities, in turn, provide training sustained over years, research experience and recognised qualifications.

In this part, we discuss how universities prepare students for work in the quantum industry through internships, company projects and thesis work (Sec.~\ref{sec:uni_private_complement:future}); we describe the educational activities of IQM (Sec.~\ref{sec:IQM}) and the products and services that companies offer for education (Sec.~\ref{sec:industry-products}); and finally we outline our activities that connect education and industry, including professional education for audiences beyond the technical workforce (Sec.~\ref{sec:synergy}). 
Hands-on access to hardware, to which several of these products contribute, is treated in Sec.~\ref{subsec:handson}.

\subsubsection{Preparing students as a future workforce for the quantum industry}
\label{sec:uni_private_complement:future}

The quantum computing industry requires a well-educated and experienced workforce, with skill sets that can often only be acquired at specific research groups at universities and research institutes. It is in the nature of the production of quantum systems in the industry to be interdisciplinary. 
In the experience of the industrial partners, the disciplines most needed in the current phase of the quantum computing industry are mathematics and computer science, experimental and theoretical physics, electrical engineering, data science, mechanical, cryogenic and mechatronic engineering, as well as materials science. 
Job-market data confirm the demand beyond physics: in an analysis of quantum technology job posts~\cite{Goorney2026job}, electronics was the third most requested degree subject after physics and software, while engineering and chemistry or materials science were each requested in more than a tenth of the posts.

A common way for students to find their fit in the industry is to perform an internship at a company or complete their thesis at a company. The QIST program at the TU Delft (App.~\ref{app:tu-delft:msc-quantum-information-science-technology-qist}) offers a business-oriented route in which students can carry out an application-oriented research project in collaboration with a company. The business orientation combines a research thesis with business or entrepreneurship education, or an internship (App.~\ref{app:tu-delft:msc-quantum-information-science-technology-qist}). Delft's Applied Physics MSc offers non-academic internships and company-defined projects within its professional orientation. The 2026--27 Applied Physics regulations list Systems Engineering for Physicists (AP3832) and the Systems Engineering Company Project (AP3841). 
In the Systems Engineering Company Project (App.~\ref{app:tu-delft:msc-applied-physics-physics-for-quantum-devices-and-quantum-computing}),
multidisciplinary teams address a company-defined engineering problem under academic guidance. Industry also contributes to thesis assessment: two OrangeQS staff served on the committee for a study of pulse distortions in superconducting qubit control~\cite{Arumugan2023}.

WMI maintains a close connection with the student-led initiative 
PushQuantum (App.~\ref{app:tum:pushquantum}) at TUM,
which gives participants the opportunity to discover quantum technologies beyond the classroom. Its activities combine practical learning with interaction and collaboration, including hands-on workshops, hackathons, and visits to quantum technology companies. The club is a place for students from different backgrounds to develop practical skills, and learn about current developments and career opportunities in quantum technology.

InstituteQ organizes the yearly 
Finnish Quantum Days (App.~\ref{app:aalto:summer-schools-and-international-scientific-meetings}), which blends talks from science policymakers, industry representatives, and academics. It provides students direct connections with non-university actors, exposing them to different problems and ways of thinking.

\subsubsection{Educational activities by IQM}
\label{sec:IQM}

Given their unique assets of institutional expertise and access to their own hardware, European quantum computing companies like IQM are well-positioned to offer their own educational materials, lectures, and interactives, although they typically engage students on shorter timescales than universities.

IQM Academy (App.~\ref{app:iqm:iqm-academy})
is a fully open, free learning platform for anyone interested in quantum computing. IQM Academy includes 13 learning modules with interactive widgets and exercises and 20+ tutorial Juypter notebooks which work using IQM's cloud quantum computers. IQM Academy is intended to be approachable and interactive rather than encyclopedic with a target audience ranging from beginners to active researchers. It focuses on high-level concepts that are useful on long time scales, and its aim is to give anyone the core information needed to dig into whatever topic they are interested in next.

IQM Quantum Schools (App.~\ref{app:iqm:iqm-quantum-school})
are semiannual online mini-courses; in three iterations, they have reached approximately 2000 students worldwide. Two mini-course aimed to bring students from zero quantum knowledge to a working knowledge of the fundamentals of quantum computing, while the third focused on quantum error correction. Giving students the chance to practice the concepts using real quantum hardware is a major emphasis of Quantum School events. 

IQM is also active in giving guest lectures at universities, sponsor summer schools, running webinars and organizing hackathons. At Aalto University, the Quantum Circuits course contains a number of invited lectures from IQM. IQM has organized a Quantum Hack in Madrid and provides challenges and mentorship for ~5-10 other hackathons per year.

\subsubsection{Products and services offered by industry for education}

\label{sec:industry-products}

On the way to fault-tolerant, commercially useful, large-scale quantum computers, smaller prototypes are made available by  companies for students to try and learn quantum programming. These systems are usually accessed through the cloud. For students in engineering and applied sciences, access to physical hardware is still essential. Virtual Quantum R\&D Lab environments, interactive documentation of products and open-source frameworks are also explored for their potential educational value.

A pioneering example of a company service to quantum computer cloud access is the IBM Quantum Platform~\cite{IBMQuantumPlatform}. 
IBM is not part of the OSQ+ consortium, but their services are used for education within OSQ+. 
For example, as part of the QIQE Master 2 programme at UGA,  students can follow Quantum Algorithm Practicals, a course that focuses on implementing quantum algorithms on superconducting quantum processors and simulators using the IBM's platform. 
The course is complementary to the Quantum Algorithms lecture, enabling students to translate theoretical concepts into working code executed on real quantum hardware.

IQM offers quantum computer access to educators via two different platforms. IQM Resonance  (App.~\ref{app:iqm:iqm-resonance})
is a cloud quantum computing service. It operates on a freemium model, allowing free circuit-level execution on three different quantum computers with up to 54 qubits in multiple topologies. Pulse-level access is available to premium users. 
IQM Spark (App.~\ref{app:iqm:iqm-spark})
is a 5-qubit quantum computer which is purchased by and installed at the educational institution. Spark is intended to enable both researchers and students to work hands-on at any level of the stack. In addition to circuit execution through standard SDKs, pulse-level access is available through IQM’s open source library, enabling a wide range of physics- and calibration-related experiments. Institutions have full ownership over the machine and can also choose to allow students access to the control software and electronics racks, enabling educational activities at the instrument level.

When access to a real quantum computing device is difficult, a virtual environment emulating the functionality of the hardware can provide a useful alternative. 
In a pilot with Dutch universities of applied sciences, OrangeQS is testing such a solution, called Virtual Quantum R\&D Lab (App.~\ref{app:orangeqs:virtual-quantum-r-d-lab}). 
This environment is built on the company's open-source frameworks Juice, which monitors and controls quantum R\&D and chip-production workflows, and Quantify (co-maintained by OrangeQS and QBlox), a Python-based framework that schedules experiments and communicates with control electronics~\cite{Juice,Quantify} (App.~\ref{app:orangeqs:orangeqs-juice-quantify}). Students who train in the virtual lab therefore work with software designed to operate real superconducting hardware, and a community forum hosted by OrangeQS is open to students and teachers who use and extend these frameworks.

\subsubsection{Creating synergy between education and industry}
\label{sec:synergy}

Aalto University Executive Education and Professional Development offers education on scientific, engineering and business themes, including quantum technology, as part of lifelong learning for current and future business leaders (App.~\ref{app:aalto:aalto-university-executive-education-and-professional-development}).

Chalmers developed open source applications that have extensive documentation on how to calibrate a quantum processor and operate a software stack that are crucial for students to learn and deeply understand how to carry out experiments on large QPUs. 
The Tergite software stack~\cite{Tergite} is used to provide access to the WACQT quantum computer~\cite{WACQTqpu}.
Furthermore, two calibration toolkits were developed, 
Tergite-autocalibration~\cite{TergiteAutocalibration}
was the first attempt and is still used in production for the above mentioned QPU, while  
Bragi-quantum~\cite{Bragi}
is the latest addition and provide a more flexible environment that support both production and research efforts.

At the Delft Quantum Showcase, students present work alongside research groups and quantum technology companies. The 2026 exhibition gave the QIST project team a setting to discuss its prototype with prospective users and employers (App.~\ref{app:tu-delft:delft-quantum-showcase}).
University-led professional education also reaches audiences beyond the technical quantum workforce. At TU Delft's Campus The Hague, the Academy for Public Professionals offers a masterclass introducing government and policy professionals to the principles, realistic applications and limitations of quantum computing; participants practise separating hype from innovation by assessing a recent industry press release (App.~\ref{app:tu-delft:masterclass-quantum-technologies-for-public-professional}).
Such courses help universities support informed policy and governance of quantum technologies.

WMI plays an integral role in the MQV. As part of its industry-research exchange, MQV gGmbH, the non-profit company that coordinates Munich Quantum Valley, will launch a comprehensive, practice-oriented continuing education program to bridge the gap between quantum research and industry, offering tailored training from introductory workshops to advanced modules on quantum computing and applications (App.~\ref{app:mqv-wmi:mqv-ggmbh-industry-research-exchange}). Embedded within the broader MQV ecosystem, the program leverages world-leading expertise, fosters bidirectional knowledge exchange, and serves as a gateway to the 
Quantum Pathway~\cite{MQVQuantumPathway}
for industrial co-development and access to quantum hardware. 
Built on the success of the 
Quantum LifeLong Learning~\cite{TUMQL3}
initiative, it ensures up-to-date, scientifically robust content and ongoing engagement through the MQV Partner Network.

\subsection{How is AI changing education for superconducting quantum technologies?}
\label{subsec:ai}

In recent years, generative AI has brought disruptive changes to many areas
of society and technology, and education is no exception~\cite{Kasneci2023}.
Tools based on large language models are now widely used by students for, e.g., 
self-tutoring, problem-solving, literature search, coding assistance, and the
drafting of written work~\cite{vonGarrel2023,Freeman2025}.
Educators are increasingly exploring their potential for course design,
student assessment, and the generation of teaching materials~\cite{Ogunleye2024},
including in quantum computing~\cite{Krupp2025}.
Education research is already addressing the effect of AI assistance in learning~\cite{Bastani2025}.

In this subsection, we discuss the specific challenges this rapid change poses for students and educators in our field, and summarize how OSQ+ partners already use AI in education. 
We note that the common template used to collect partner contributions did not explicitly ask about AI use. Nevertheless, the data do document a small number of AI-related examples of educational activities. 
Quantifying the level of adoption of AI-related tools or associated learning improvements is beyond the scope of this work. 

\subsubsection{Challenges in assessing students' performance}
\label{sec:ai-assessment}

An immediate challenge that generative AI poses to quantum technology education
is the pressure it places on traditional forms of student assessment. Within 2
years, language models went from narrowly passing an introductory physics
course~\cite{Kortemeyer2023} to passing the written components of an entire
physics degree, failing only laboratory work and a project assessed by
viva~\cite{Pimbblet2025}; AI-written short physics essays already earned
first-class marks while evading plagiarism detection~\cite{Yeadon2023}.
A large language model can thus produce a competent literature review, derive
standard results in quantum mechanics, or generate plausible quantum circuit
code in seconds, which undermines the usefulness of take-home assignments and
written problem sets for performance evaluation. For quantum science and
technology in particular, much of the foundational knowledge assessed (e.g.,
basics of quantum physics, models of decoherence, quantum error correction) is
described in well-documented technical material that current AI systems handle
with reasonable competence~\cite{Minami2025}.

The above challenge is driving a rethinking of what assessment should look like: 
There is a growing emphasis on assessment techniques where AI assistance for the students can be controlled or forbidden altogether; e.g., in-person oral examinations, oral presentations, closed-book problem-solving tests, and hands-on laboratory work \cite{Pimbblet2025}.
OSQ+ partners do offer a variety of such hands-on practical courses, including the Quantum Labs course at Aalto (App.~\ref{app:aalto:quantum-labs}), the Transmon Qubit Calibration Practicals at UGA (App.~\ref{app:uga:transmon-qubit-calibration-practicals}), the Advanced Lab Course at TUM/WMI (App.~\ref{app:tum-wmi:advanced-lab-course}), the course Experimental Evaluation and Characterization of Quantum Computing
Systems at LRZ (App.~\ref{app:lrz:practical-course-experimental-evaluation-and-characterization-of-quantum-computing-systems}), and the Quantum Labs course at EHU (App.~\ref{app:ehu:quantum-labs}).
Cloud access to quantum computers, e.g., through Quantum Inspire (App.~\ref{app:tu-delft:quantum-inspire}) and IQM Resonance (App.~\ref{app:iqm:iqm-resonance}), might be an economical alternative to hands-on, in-person practicals, with the caveat that such hardware exercises are not automatically AI-proof.
For example, Qiskit code for a qubit relaxation measurement can be generated by AI; the assessment of such exercises therefore should be complemented by in-person discussion where the student provides an explanation of the code and an interpretation of the experiment and the data.

\subsubsection{When AI can write your thesis}
\label{sec:ai-thesis}

Recent AI-based results in mathematics, computer science, and quantum information theory (see, e.g., Refs.~\cite{Georgiev2025,Aaronson2026} as early examples) strongly suggest that the nature of theoretical BSc, MSc, and PhD theses in quantum science and technology will change rapidly in the coming years.
For a thesis that consists primarily of reviewing existing literature, reproducing known derivations, and applying standard numerical methods to textbook models, current AI tools provide substantial assistance at every stage, and the boundary between assistance and substitution becomes difficult to judge.

The thesis as an assessment of independent ability will therefore need to
evolve.
Possible
responses include making an independent contribution an explicit criterion for BSc or MSc thesis;
integrating such theses more closely with ongoing research; asking students to keep and submit a record of code versions, design choices and unsuccessful attempts; and giving more weight to
the oral defence as a test of genuine understanding~\cite{Storey2026}.
Supervisors and examination boards will need to revisit how thesis work is
defined, supervised, and assessed, and to state clearly which uses of AI are
permitted and how they should be documented.

\subsubsection{Student projects building chat interfaces to quantum hardware}

Using quantum computers can be made easier by a chat interface. 
Our data set describes two student projects that built such a functionality.
Both projects were carried out in the
Multidisciplinary Team Project of the joint TU Delft--Leiden master's
programme in Quantum Information Science and Technology (QIST)
(App.~\ref{app:tu-delft:qist-multidisciplinary-team-project-mdp}), where student teams take on an open-ended challenge proposed by a supervisor.
Both teams worked with
Quantum Inspire, the public platform of QuTech that gives access to
simulators and to small superconducting processors (App.~\ref{app:tu-delft:quantum-inspire}).

In 2025, a student team built QI Buddy, a chat assistant and circuit builder for
beginners. 
A learner describes a circuit in plain language, and the assistant generates the corresponding Qiskit code. 
To keep its answers grounded, the assistant used retrieval-augmented generation: before answering, it looked up relevant passages in curated Quantum Inspire documentation.
The team evaluated the prototype with technical benchmarks and user feedback.

In 2026, another team tackled optimisation problems such as Max-Cut and the travelling salesman problem using Quantum Approximate Optimization Algorithm (QAOA), a hybrid method in which a classical optimiser tunes the parameters of a quantum circuit. 
In the team's solution, a language model
interpreted the user's input and suggested parameters, while conventional, deterministic software formulated the mathematical problem and constructed the circuit. 
The final workflow linked parameter initialisation, classical optimisation, error mitigation and the interpretation of results.

Besides the above student projects, a related initiative is the newly funded programme Human and Artificial Intelligence Advancing Quantum Technology (HAIQ), supported by the Dutch Research Council.
It will extend Quantum Inspire with AI-assisted learning and experimentation environments~\cite{QuTech2026HAIQ}. 
Students and citizens will be able to explore quantum concepts, design circuits and run experiments on real superconducting processors. Games will invite citizens to contribute to quantum research. This work will extend the educational reach of quantum processors developed within and in alignment with OSQ+ (see Sec.~\ref{sec:partner-public-resources}).

\subsubsection{Teaching AI tools for quantum technology}
\label{sec:ai-ml-teaching}

AI and machine learning (ML) are not only reshaping how learning is done and
how education is delivered; they are also becoming tools of quantum technology
itself~\cite{Krenn2023}. 
First, we discuss classical ML applied to quantum hardware; then, we turn to the distinct field of quantum machine learning. 

Within the OSQ+ consortium, classical ML methods have been developed for multiple layers of
the superconducting stack: learning device models
from data and calibrating gates~\cite{Wittler2021}, designing entangling-gate
pulses by reinforcement learning~\cite{Nguyen2024}, improving multiplexed
transmon readout by ML post-processing of the measurement
signal~\cite{Chen2023}, 
providing environments in which reinforcement-learning
agents are trained and benchmarked for quantum compilation tasks such as qubit
mapping, routing and scheduling~\cite{qgym2023},
and decoding a surface code on transmon hardware with a
recurrent neural network~\cite{Ali2024}.

Educational activities in our data set provide a useful basis for further research and development into those directions. 
For example, BME includes data science and AI in its physicist-engineer degree (App.~\ref{app:bme:physicist-engineer-bsc}).
TU Delft's Artificial Intelligence for Physicists, 
an elective course available in Applied Physics and QIST, develops general skills in training and evaluating models through a Python project~\cite{DelftAP3751}.
Furthermore, TU Delft's qgym tutorials \cite{qgym2023} (App.~\ref{app:tu-delft:qgym-tutorial-notebooks-for-quantum-compilation}), and five of TU Delft bachelor's thesis projects built upon qgym (App.~\ref{app:tu-delft:bachelor-end-projects-in-hardware-aware-quantum-compilation}) illustrate how students can apply classical reinforcement learning to quantum compilation. 
Given the broad expertise of engineers and researchers in applying classical ML to quantum technology, as well as the increasing demand for these techniques for efficient scale-up and automatization of quantum computers, we anticipate a systematic and rapid increase of related educational activities within the OSQ+ consortium in the near future.

A second, distinct meeting point of the ML and quantum technology is quantum machine learning
(QML), which asks whether quantum computers can learn from data more
efficiently than classical computers~\cite{Biamonte2017,Schuld2021}. 
Several QML proposals have already been tested on superconducting hardware~\cite{Havlicek2019,Huang2022,Ding2019}, but whether QML offers a practical advantage on classical data remains an open research question~\cite{Cerezo2022}.
For students, QML is
therefore best taught together with these caveats, as a research frontier rather than an established tool. 
In the OSQ+ data, QML appears in a handful of
courses:
Aalto lists a dedicated Quantum Machine Learning course in its Engineering
Physics master's programme (App.~\ref{app:aalto:m-sc-in-engineering-physics}); the Chalmers course on Quantum
Computing covers the intersection of quantum computing and machine
learning (App.~\ref{app:chalmers:quantum-computing}; see also \cite{Kockum2023}); the Cologne course on
Quantum Information Theory includes distribution learning (App.~\ref{app:uzk:quantum-information-theory});
and the WMI course Quantum Computing with Superconducting Qubits: From
Fabrication to Algorithms lists machine learning among the applications of
superconducting quantum computers (App.~\ref{app:tum-wmi:quantum-computing-with-superconducting-qubits-basic-concepts}).

\subsubsection{AI in the educator's toolkit}

Although student's fast adoption of AI tools demands extra efforts from educators to rethink assessment techniques, the same tools also offer a growing range of practical benefits to educators.
AI helps to specify entry requirements and intended learning outcomes, to prepare and proofread lecture notes, to develop exercises and assessments, and to adapt materials for different audiences. 
Among OSQ+ partners, comparing course descriptions with AI assistance can help partners identify gaps, overlaps and opportunities to develop materials together.

A further use case is when the lecturer designs a sequence of activities supported by a domain-specific digital learning assistant. 
The lecturer curates a knowledge base of validated course materials, worked solutions, common misconceptions, assessment criteria and hints. 
Retrieval-augmented generation  draws on this material, while instructional rules guide the assistant's response according to the learner's prior knowledge and the purpose of the exercise.
The worked solution guides the feedback from the digital assistant to the student without being shown to the student.
Unlike open-domain general-purpose AI assistants, with this domain-specific solution the educator has strong control over scientific accuracy, pedagogical suitability, and alignment with the intended learning outcomes. 
The price to pay for this is the elevated cost of developing such a tool, as well as the necessary hardware and software infrastructure.

\subsection{How do students get hands-on access to superconducting quantum hardware?}
\label{subsec:handson}

There are several ways to provide students with hands-on experience in superconducting quantum computing, each offering different levels of access to the hardware and experimental workflows. Cloud access allows students to execute experiments on real quantum processors without requiring direct access to a dilution refrigerator or control infrastructure. Dedicated laboratory courses, in contrast, offer opportunities to gain more direct experience with the underlying hardware, for example by calibrating qubits, characterizing their coherence properties, and understanding how microwave pulses implement quantum operations.

Rather than being alternatives, combining these approaches and sharing existing infrastructure is particularly valuable. Not every university needs to operate its own quantum hardware to offer hands-on education. Cloud access, shared hardware resources, and local laboratory courses on a subsystem level can complement each other. Going one step further, these concepts can also be extended to environments that do not rely on physical hardware at all. Simulator-backed workflows allow students to explore hardware-control concepts without requiring permanent access to a dilution refrigerator.

In the following, we outline several examples of hands-on educational activities. The approaches are not mutually exclusive but complement each other. The building blocks can be chosen and combined individually depending on the learning objectives. This subsection is structured into four parts: access through cloud platforms, direct access to laboratory hardware, shared hardware infrastructure, and virtual lab environments.

\subsubsection{Access to real quantum processors via cloud platforms}
\label{sec:handson-cloud}

Within the Master's course “Quantum Computing with Superconducting Qubits: Basic Concepts”, WMI provides students with cloud access to calibrated quantum chips fabricated in-house. This allows students to perform measurements such as Rabi oscillations, $T_1$, $T_2^*$, and $T_2$ echo as these concepts are introduced in the lectures. Later in the course, students can put their knowledge into practice by participating in a Qlympics challenge. Using the same cloud access, they work on a series of assigned tasks that encourage them to apply the measurement concepts in a playful and interactive way. The accompanying Jupyter notebook also includes explanations that serve as a refresher and support students throughout the exercises, promoting interactive, hands-on learning (App.~\ref{app:tum-wmi:quantum-computing-with-superconducting-qubits-basic-concepts}).

Within MSc education at TU Delft, including the QIST programme, students gain hands-on experience with superconducting quantum hardware through Quantum Inspire, the public quantum computing platform developed by QuTech (TU Delft and TNO)~\cite{QuTechTuna17}. The platform provides access to real superconducting quantum processors and simulators, allowing students to execute quantum circuits, investigate hardware constraints and noise effects, explore device connectivity, and compare simulated and experimental results. A previous edition of Fundamentals of Quantum Information included a platform tutorial and algorithm homework (App.~\ref{app:tu-delft:fundamentals-of-quantum-information-qist4310}). The QIST multidisciplinary projects document physical execution: the 2025 team compared an emulator prediction with Tuna-5 measurements, while limited Tuna-17 availability in 2026 led the team to use calibration-informed simulations for its systematic comparisons (App.~\ref{app:tu-delft:qist-multidisciplinary-team-project-mdp}). Public tutorial notebooks also provide examples of hardware-aware circuit transpilation, Bell-state preparation, and qubit relaxation and Rabi oscillation experiments using mid-circuit measurements~\cite{QITransmonTutorial}. Such circuit-level experimentation complements direct laboratory-based education without requiring students to operate a dilution refrigerator or dedicated control electronics (App.~\ref{app:tu-delft:quantum-inspire}).

Universities and research institutions do not necessarily need to develop and build their own quantum computers from scratch. Instead, they can purchase ready-to-use educational quantum computing systems from providers such as IQM. IQM Spark is a 5-qubit quantum computer purchased and installed at the educational institution. It is intended to enable both researchers and students to work hands-on at different levels of the stack. In addition to circuit execution through standard software development kits, pulse-level access is available through IQM’s open source library IQM Pulla, enabling a wide range of physics- and calibration-related experiments. Institutions have full ownership of the machine and can also provide students with access to the control software and electronics racks, enabling educational activities at the instrument level (App.~\ref{app:iqm:iqm-spark}). Aalto owns a commercial IQM 20-qubit superconducting quantum computer (Aalto Q20) and is offering access via the LUMI high-performance supercomputer operated by CSC–IT Center for Science. This access has already been integrated into dedicated courses (App.~\ref{app:aalto:quantum-circuits}).

However, a dedicated, in-house quantum hardware stack is not a prerequisite for providing students with hands-on experience on real quantum processors. IQM also offers IQM Resonance, a cloud-based quantum computing service that allows free circuit-level execution on three different quantum computers with up to 54 qubits and multiple topologies. Pulse-level access is available to premium users (App.~\ref{app:iqm:iqm-resonance}).

Similarly, universities can integrate practical quantum computing exercises into their courses using cloud access provided by IBM Quantum, without having to purchase or operate their own hardware. UGA uses the IBM Quantum cloud platform with the focus on implementing elementary quantum algorithms on superconducting quantum processors and simulators. Following a learning-by-doing approach, students work in small groups to develop practical skills in Python programming, quantum circuit design, and algorithm implementation using Qiskit. The course complements the theoretical Quantum Algorithms lecture by allowing students to execute their circuits on real quantum hardware (App.~\ref{app:uga:master-2-in-quantum-information-and-quantum-engineering-qiqe}). Chalmers offers a computer exercise as part of its Master's course "Quantum Computing", in which students run programs on IBM Quantum computers via cloud access (App.~\ref{app:chalmers:quantum-computing}).
At EHU, students benefit from access to IBM quantum hardware through the regional quantum technology ecosystem, including the Ikerbasque-IBM quantum center, which provides access to an IBM System Two (App.~\ref{app:ehu:master-quantum-science-technology-qst}).

For smaller student groups, cloud access can be complemented by direct access to the quantum hardware, allowing students to perform experiments at the device level.

\subsubsection{Direct access to superconducting hardware in the laboratory}
\label{sec:handson-lab}
Aalto, Chalmers, UGA/Institut Néel, and WMI offer a hands-on laboratory course to students as a unique opportunity to calibrate superconducting transmon qubits from scratch on real quantum hardware. Working on a dedicated dilution refrigerator equipped with state-of-the-art microwave electronics, students carry out the full calibration sequence of a chip with multiple uncoupled transmon qubits, starting from resonator and qubit spectroscopy to identify transition frequencies, through time-domain measurements to extract coherence properties ($T_1$ and $T_2$), and culminating in the benchmarking of single-qubit gates. The goal is to provide hands-on experience with quantum computing hardware and programming, enabling students to understand and improve qubit performance in a realistic experimental setting. The program prepares students for careers in industry or in research, building up problem-solving skills and competences (App.~\ref{app:aalto:m-sc-in-engineering-physics}, \ref{app:chalmers:quantum-computing}, \ref{app:uga:transmon-qubit-calibration-practicals}, and \ref{app:tum-wmi:advanced-lab-course}).

Additionally, experiments on individual components can provide insights into cryogenic techniques and the functioning of individual components.
At WMI a low-temperature experiment at liquid helium temperature is conducted to investigate a Josephson junction. The experiment provides fundamental insights into the physics of Josephson junctions as well as into experimental techniques used in low-temperature research. Furthermore, students are introduced to Josephson parametric amplifiers, which play a key role in the low-noise amplification of weak microwave signals in superconducting quantum circuits. This provides insights into quantum-limited amplification and the role of Josephson devices in quantum measurement and readout (App.~\ref{app:tum-wmi:advanced-lab-course}).

At TU Delft, Nanotechnology includes assessed cleanroom fabrication, while Electronics for Physicists uses laboratory measurements to teach noise, interference, microwave techniques and instrumentation (Apps.~\ref{app:tu-delft:nanotechnology-ap3222} and~\ref{app:tu-delft:electronics-for-physicists-ap3652}). Selected experimental theses extend this subsystem-level training within quantum research groups (App.~\ref{app:tu-delft:thesis-work}). These routes develop skills that students can bring to a device-level calibration experiment.

\subsubsection{Shared access to research infrastructure}
The course Q-BEAST is organized jointly by TUM, LRZ, and LMU, and is closely linked to the testbed program BEAST (Bavarian Energy, Architecture and Software Testbed) at LRZ. Its objective is to complement theoretical quantum-computing education with direct exposure to real quantum hardware and experimental system evaluation. The curriculum integrates High Performance Computing with Quantum Computing. Instruction combines weekly lectures, vendor talks, progressive assignments, and projects (App.~\ref{app:lrz:practical-course-experimental-evaluation-and-characterization-of-quantum-computing-systems}).

\subsubsection{Virtual Laboratory Environments}
\label{sec:handson-virtual}

Cryogenic hardware, RF equipment and quantum devices are difficult to access for students. Therefore, OrangeQS is making a demo tool available, originally developed to showcase its OrangeQS Suite of frameworks and apps. In a pilot project with Dutch universities, this virtual Quantum R\&D Lab environment is being explored for educational purposes. One of its key components for education is Superconducting Qubit Tools, which provides documentation and 15 extensive tutorials on most basic and advanced single and multi-qubit experiments. These tutorials make use of a pulse-level simulator based on the Lindblad equation. A virtual server (Virtual Juice Box) is created that imitates a lab computer(s) used to connect to components, store and process data. The folders on this virtual 'Juice Box' server are persistent, so users can create notebooks and store files. The environment is complemented by a Juice dashboard, which provides an overview of the system and includes service logs, a task manager, and a fridge monitor. Further functionality is provided through Juice extensions, such as an instrument monitor, plot monitor, graph monitor, and test control. Various software tools commonly used in laboratory workflow are also integrated into the environment, including JupyterLab, InfluxDB, VS Code, Bluefors Control Software, Nextcloud, and Qiskit (App.~\ref{app:orangeqs:orangeqs-juice-quantify} and \ref{app:orangeqs:virtual-quantum-r-d-lab}).

\subsection{Who teaches, and how do we sustain teaching capacity?}
\label{sec:teaching-capacity}

\emph{Statement of the problem.}
The preceding questions describe what is taught across the institutions in OSQ+ and with which resources; this one concerns the people who teach it. The competences that distinguish superconducting quantum computing from quantum information in general---circuit quantization, microwave engineering, cryogenics, nanofabrication, and calibration practice---are held by few individuals in each country that also have the qualification for academic teaching, and in several of our institutions by one or two people per activity. That capacity appears in no inventory and is not protected by any staffing formula, while a growing student population and an expanding industry draw on it
simultaneously.

\emph{Why the question deserves attention.}
Work on the quantum workforce concerns almost exclusively the supply of graduates, not the supply of those who train them: the UK Quantum Skills Taskforce describes the evidence on the academic quantum workforce as very limited and recommends that it be analyzed rather than presenting such an analysis~\cite{UKQuantumSkills2024}. The little evidence that exists points one way. Among the 34 quantum companies interviewed in a recent study, the firms reported that they have drawn postdoctoral researchers away from academia and that the intermediate level staff, who are precisely those able to train newcomers, are the scarcest~\cite{Greinert2024}. Another survey of instructors of introductory quantum information courses found that few were subject specialists, some had begun with little prior experience~\cite{Meyer2022}. The pressure is not uniform, and the argument made above for students applies to those who teach them: a common core is indispensable, but beyond it training must follow the path the student intends, i.e., quantum software, quantum engineering, experimental hardware, or theory. The bottleneck has the same shape. Quantum information and algorithms draw on a wide pool of qualified lecturers and are well served by textbooks and open platforms; the hardware-facing competences rest on tacit, equipment-bound expertise that only a specialized practitioner can transmit.

\emph{Who teaches, and why the arrangement is fragile.}
Across the partners, teaching is delivered by professors and lecturers, by postdoctoral researchers and senior doctoral students, by technical staff responsible for cleanrooms, cryogenics and microwave electronics, by invited speakers from industry, and increasingly by open platforms. The person named in the course syllabus is frequently not the person who runs the laboratory or practice session. There are four mechanisms that make this arrangement fragile. 1) Specialists move to industry: the absolute numbers are small compared to artificial intelligence, but the fraction removed from a teaching pool of this size is large. 2) The layer being depleted is not mainly the professoriate but the postdoctoral and staff-scientist level, where laboratory teaching and supervision actually reside. 3) Enrollment grows quickly while staff lines, curriculum review cycles within a rigid university structure, and laboratory capacity do not, and hands-on teaching has a hard ceiling set by the number of available cryostats and cleanrooms. 4) Finally, whoever maintains a machine used for teaching fits no standard career category, neither researcher, nor lecturer, nor technician, and is therefore commonly on a fixed-term contract, which is not an attractive career.

\emph{Measures already in place.}
Dedicated positions are occasionally created to maintain instruments used in teaching. Cloud platforms and virtual environments, such as Quantum Inspire, IQM Academy and Resonance, the OrangeQS virtual quantum R\&D laboratory, reduce the local expert time needed to deliver content, though supervision, troubleshooting and assessment still consume substantial time. Industry acts in effect as distributed faculty, through the IQM lectures within Aalto's Quantum Circuits course, the vendor-supported HPC--QC training at LRZ and the industry--research exchange of MQV gGmbH. Teaching is shared between institutions, as in the InstituteQ EduQ coordination between Aalto and Helsinki, the joint TUM/LMU QST master's programme and the Delft--Leiden QIST master; schools multiply reach further, one specialist serving students from many institutions. Activities addressed to educators rather than learners are, by contrast, almost absent from the Appendix: the WEH Teaching academy that Saarland supports and teacher engagement within the Delft Qlabs network are nearly the only examples. At Delft, recorded QuTech360 seminars make specialist teaching on hardware and control electronics available beyond the original audience (App.~\ref{app:tu-delft:qutech-academy-and-online-professional-education}). The Tools from the Quantum Industry workshops bring practitioners into doctoral education (App.~\ref{app:tu-delft:tools-from-the-quantum-industry}).
Recommended measures that would go beyond current practice are collected in Sec.~\ref{sec:recommendations}.

\section{Recommendations}
\label{sec:recommendations}

The analysis and evaluation in Sec.~\ref{sec:analysis} shows a consortium whose strength lies in its collective reach: taken together, the partners cover the superconducting hardware chain from circuit quantization to the calibration of real processors, and offer every level of hardware access. It also shows where this reach is thin, from the few sites that teach hardware-specific skills and the few people who carry that teaching to the scarcity of evidence on learning outcomes. The five recommendations below build on these strengths and address these gaps; they are addressed to the OSQ+ consortium, to educators who wish to establish teaching in superconducting quantum technology, and to universities, companies, funding agencies, and policymakers.

\emph{Make hardware access a shared resource.}
Taken together, OSQ+ partners offer every level of hardware access, from virtual laboratories (Sec.~\ref{sec:handson-virtual}, App.~\ref{app:orangeqs:virtual-quantum-r-d-lab}) and cloud processors (Sec.~\ref{sec:handson-cloud}, Apps.~\ref{app:tu-delft:quantum-inspire} and~\ref{app:iqm:iqm-resonance}) to transmon calibration (Sec.~\ref{sec:handson-lab}).
However, each level is available at only a few sites, and full calibration practicals run at four of them, in small groups (Apps.~\ref{app:aalto:quantum-labs}, \ref{app:tum-wmi:advanced-lab-course} and~\ref{app:uga:transmon-qubit-calibration-practicals}). We therefore encourage the consortium to pool what its partners already have. One step is a common set of laboratory modules with portable instructions, expected data and known failure modes, so that a module developed at one site can run at another, or on a cloud processor or simulator. A second is a rotating school on superconducting hardware, building on the schools already organised by partners (Sec.~\ref{sec:engagestudents}), so that one specialist can teach students from many institutions.
A third is a dedicated educational tier on the OSQ+ demonstrators (Sec.~\ref{sec:partner-public-resources}): a course account that instructors can register for a class, similar to the classroom account IBM offers on its platform~\cite{IBMClassroomAccounts}, machine time reserved for scheduled lab sessions, and pulse-level access, so that students can learn instrument-level skills without their institution having to own a processor.

\emph{Turn research strengths into teaching, guided by industry needs.}
Academic and industrial partners of the consortium are well placed to close the main gaps in the competences taught. The skills that distinguish superconducting hardware work are the least widely taught: pulse-level control is taught at four of the 10 organisations in Table~\ref{tab:trainingpaths:sctopics}, and device fabrication, experiments on real hardware, and cryogenics and microwave engineering at 5 each. At the same time, partners have research results applying machine learning to calibration, pulse design, readout, decoding and compilation (Sec.~\ref{sec:ai-ml-teaching}). We recommend that universities and companies in the consortium develop open teaching modules on these topics together, building on platforms the consortium already runs: Quantum Inspire, IQM Resonance and Spark, and OrangeQS Juice with its virtual laboratory (Sec.~\ref{sec:industry-products}; Apps.~\ref{app:tu-delft:quantum-inspire}, \ref{app:iqm:iqm-resonance}, \ref{app:iqm:iqm-spark}, \ref{app:orangeqs:orangeqs-juice-quantify} and~\ref{app:orangeqs:virtual-quantum-r-d-lab}). Short courses or schools on the hardware around the chip, together with courses that give engineers a working literacy in quantum technology, would also open the field to mechanical, cryogenic, mechatronic and electrical engineers, whose skills the industrial partners need, and speed up their onboarding in quantum companies (Sec.~\ref{sec:uni_private_complement}). Described in terms of the European Competence Framework for Quantum Technologies~\cite{Greinert2025CFQTv3}, such modules could be adopted and recognised by other institutions.

\emph{Secure the people who teach.}
Universities, funding agencies, policymakers, and companies share responsibility for the bottleneck discussed in Sec.~\ref{sec:teaching-capacity}. Hands-on teaching of superconducting hardware often rests on one or two people per activity, frequently postdocs or fixed-term staff. These are the same people companies recruit, while enrolment grows faster than staff numbers and laboratory capacity. 
Funding agencies and universities can help by costing a permanent, recognised position for maintaining and teaching with any hardware bought for education into the proposal that buys it, rather than improvising after the purchase. 
For the more common case of hardware bought with research grants, funding agencies could let proposals include an education plan, budgeting time and money for teaching staff.
Companies already contribute lectures, platforms and thesis assessment (Secs.~\ref{sec:engagestudents} and~\ref{sec:uni_private_complement}). These contributions would be more durable if formalised, for example through named appointments, so that they depend less on individuals and marketing budgets. Policymakers implementing the Quantum Europe Strategy and the proposed Quantum Act~\cite{EC2025QuantumStrategy,EC2026QuantumAct}, and the European Quantum Academy~\cite{EQA2026}, could treat teaching capacity as a target in itself, not only the number of graduates. That includes train-the-trainer programmes for school teachers, lecturers and technician trainers, activities that are almost absent from our data (Apps.~\ref{app:tu-delft:quantumlab-delft-qlabs} and~\ref{app:uds:weh-teaching-academy}).

\emph{Start from what already exists.}
Educators who want to set up teaching focused on superconducting quantum technology do not need their own dilution refrigerator to offer meaningful hands-on training. Our data suggest a route that can be followed step by step. Start with open materials along the learning path of Tables~\ref{tab:recommended-resources} and~\ref{tab:education-material}, from quantum information foundations to circuit quantization. Use cloud processors and virtual laboratories for circuit-level and calibration exercises (Secs.~\ref{sec:handson-cloud} and~\ref{sec:handson-virtual}). Add component-level experiments, or a partnership with a site that runs device-level practicals, as resources allow (Sec.~\ref{sec:handson-lab}). Where students come from different disciplines, a bridging phase such as the QIST homologation helps them reach a common base (Sec.~\ref{sec:qistbackgrounds}, App.~\ref{app:tu-delft:msc-quantum-information-science-technology-qist}). Circuit theory can be taught so that both engineers and physicists recognise the starting point, as in the EHU Quantum Technologies course (App.~\ref{app:ehu:quantum-technologies}). Because generative AI now handles take-home tasks well, assessment should rest on data students acquired themselves, on a record of their process and on oral discussion, with a clear statement of which uses of AI are permitted (Secs.~\ref{sec:ai-assessment} and~\ref{sec:ai-thesis}). The EHU Quantum Labs course (App.~\ref{app:ehu:quantum-labs}) is one example of this approach.

\emph{Build an evidence base.}
For the consortium and for the European Quantum Academy, the most important next step is to find out how well existing education works, not only what is offered. Apart from the formative evaluation of the QIST homologation (Sec.~\ref{sec:qistbackgrounds}), the reported activities include no data on enrolment, learning outcomes or graduate destinations. Thirteen of the 28 partners contributed (Table~\ref{tab:institutions}) to the data in Apps.~\ref{app:universitytrainingpaths}--\ref{app:misc}, and the level of detail varies strongly between them. It would be useful to repeat the inventory regularly with an extended template that records enrolment and capacity, the role and contract type of the people who teach, policies on AI use, and any outcome data, with each activity described in terms of the competence framework~\cite{Greinert2025CFQTv3}. For laboratory and cloud-hardware courses (Sec.~\ref{subsec:handson}), a short common task given before and after the course, for example interpreting a coherence measurement, would allow comparison across sites at little cost. Shared through the European Quantum Academy~\cite{EQA2026}, such data would let teaching of superconducting quantum technology be planned on evidence.

\section{Conclusions}
\label{sec:conclusions}

We evaluated the state of education and training in superconducting quantum technology within the OSQ+ consortium, based on the activities reported by its partners. The evaluation shows a consortium whose strength lies in its collective reach. Together, the partners offer entry routes from physics, engineering, mathematics and computer science, cover key competencies from circuit quantization to the calibration of real processors, and provide every level of hardware access. Companies take part as educators and platform providers, so that students trained along these routes meet the instruments, software and failure modes of industrial practice.

The evaluation also identifies challenges and opportunities. First, hardware-specific training, now concentrated at a few sites, can be extended across the consortium by sharing laboratory modules, schools and access to the OSQ+ demonstrators. Second, generative AI calls for rethinking teaching, learning and the evaluation of student performance, with a stronger focus on oral discussions and hands-on laboratory work. 
Third, machine-learning methods for quantum hardware, already developed in the partners' research, can be brought into advanced courses, where students build on the device physics and test the methods against conventional approaches rather than using them as black boxes.
Realising these opportunities depends on securing the people who teach with research hardware. 

The recommendations of Sec.~\ref{sec:recommendations} translate these findings into concrete steps for the consortium, for educators establishing teaching in superconducting quantum technology, and for universities, companies, funding agencies and policymakers. Future editions of this study, extended by a systematic assessment of learning outcomes and a mapping of the reported activities onto the European Competence Framework for Quantum Technologies~\cite{Greinert2025CFQTv3}, would allow quantum technology education to be planned on evidence, to the benefit of students, educators, researchers, industry, and the wider society that will use quantum technologies.


\section*{Data availability}
The data supporting this article, collected from the consortium partners, are
available on Zenodo as an Excel file, together with the Python script that
generates the \LaTeX{} source of the appendices~\cite{kolok_2026_zenodo}.

\section*{Author contributions}

AP coordinated the study with the assistance of BK. All authors contributed to collecting the data set by reporting the education activities. BK set up and handled the data set. Each section was drafted by a section editor, and finalized with input from coauthors; the section editors were
BK (Secs.~\ref{sec:introduction} and~\ref{sec:analysis:trainingpaths}),
QF (Sec.~\ref{sec:recommended-resources}),
AFK (Sec.~\ref{sec:partner-public-resources}),
MFG (Sec.~\ref{sec:engagestudents}),
VS (Sec.~\ref{sec:qistbackgrounds}),
AvH (Sec.~\ref{sec:uni_private_complement}),
AP (Secs.~\ref{subsec:ai}, \ref{sec:recommendations} and~\ref{sec:conclusions}),
VB (Sec.~\ref{subsec:handson}) and
MS (Sec.~\ref{sec:teaching-capacity}).
All authors contributed to the design and content of the study through online meetings and email discussions, and all authors read and approved the final manuscript.

\acknowledgments
This work was primarily funded by the EU Flagship on Quantum Technology project OpenSuperQPlus100 (HORIZON-CL4-2022-QUANTUM-01-SGA, 101113946).

AFK and MFG are supported by the Knut and Alice Wallenberg Foundation through the Wallenberg Centre for Quantum Technology (WACQT). AFK is also supported by the Swedish Foundation for Strategic Research (grant numbers FFL21-0279 and FUS21-0063), the Norwegian Research Council through the Norwegian Quantum Software Center (NorQSoft, project number 361350). 
BK and AP are also supported by the HUN-REN Hungarian Research Network through the Supported Research Groups Programme, HUN-REN-BME-BCE Quantum Technology Research Group (TKCS-2024/34).
GSP also acknowledges financial support from the Research Council of Finland through the Finnish Quantum Flagship project 358877 at Aalto University and from Business Finland under the Rise to Challenge funding instrument project QScale (decision number 904/31/2026). FKW acknowledges support from the German Cluster of Excellence "Matter and Light for Quantum Computing" (ML4Q). MS acknowledged support from Project Grant No. PID2024-156808NB-I00 and Spanish Ramón y Cajal Grant No. RYC-2020-030503-I funded by MICIU/AEI/10.13039/501100011033 and by “ERDF A way of making Europe” and “ERDF Invest in your Future”, and and from Basque Government through Grant No.\ IT1470-22. WMI acknowledges funding from Munich Quantum Valley (MQV) and thanks S.\ Mehlhase for contributing the section on MQV gGmbH.

\appendix
\addtocontents{toc}{\protect\hidesubsectionsintoc}



\section{University training paths}
\label{app:universitytrainingpaths}

\subsection{Aalto University (Aalto)}

\subsubsection{B.Sc. in Quantum Technology}
\label{app:aalto:b-sc-in-quantum-technology}

\begin{itemize}

\item Key courses relevant for OSQ+: Introduction to Quantum Technology, Quantum Information, Quantum Materials, Quantum Labs, Quantum Circuits, Practical Quantum Computing.

\item Description: In order to prepare the workforce for tomorrow's quantum-based economy Aalto has developed a unique BSc level (major) program in Quantum Technology.  It provides the theoretical and experimental background in general quantum physics, quantum devices, programming, chip design, and nanofabrication.

\item Web: \url{https://www.aalto.fi/en/study-options/quantum-technology-bachelor-of-science-technology-master-of-science-technology}

\item Contact person: Assist. Prof. Anton Zasedatelev

\item Contact email: \href{mailto:anton.zasedatelev@aalto.fi}{anton.zasedatelev@aalto.fi}

\end{itemize}

\subsubsection{M.Sc. in Engineering Physics}
\label{app:aalto:m-sc-in-engineering-physics}

\begin{itemize}

\item Key courses relevant for OSQ+: Nanoelectronics, Low Temperature Physics and Cryogenics, Superconductivity, Quantum Many-Body Physics, Quantum Machine Learning

\item Description: The program offers a major in Materials Physics and Quantum Technology, with the goal of equipping the students with advanced skills in theoretical and numerical modeling as well as in experimental physics. Aalto Q-20 superconducting quantum computer is used in some of the courses. The program prepares students for careers in industry or in research, building up problem-solving skills and competences.

\item Contact person: Prof. Mika Sillänpää

\end{itemize}

\subsection{Budapest University of Technology and Economics (BME)}

\subsubsection{Physicist-engineer BSc}
\label{app:bme:physicist-engineer-bsc}

\begin{itemize}

\item Key courses relevant for OSQ+: Quantum Physics, Quantum Information Processing, Nanotechnology and Quantum Applications Specialization Laboratory.

\item Description: In response to the demand from technology-intensive companies in Hungary and worldwide, BME launched this program in 2023 to train physicist-engineers with strong R\&D potential. The program focuses on rapidly developing technological areas such as quantum and nanotechnology, data science and artificial intelligence, photonics, quantum optics and materials science, sustainable energetics, and nuclear technology. In collaboration with our industrial partners, we offer globally competitive, versatile knowledge in these fields to answer novel technological challenges.
Of particular relevance to OSQ+, the programme offers the specialization track Nanotechnology and Quantum Applications, covering areas such as the synthesis and preparation of nano-architectures and their application in novel sensor architectures, and information processing technologies including quantum computing.

\item Web: \url{https://fizikusmernok.bme.hu/en/}

\item Contact person: Andras Palyi

\item Contact email: \href{mailto:palyi.andras@ttk.bme.hu}{palyi.andras@ttk.bme.hu}

\end{itemize}

\subsubsection{MSc in Physics}
\label{app:bme:msc-in-physics}

\begin{itemize}

\item Key courses relevant for OSQ+: Quantum Information Processing, Quantum Computing Architectures.

\item Description: BME's MSc in Physics programme offers an established higher-education path to become expert in applied physics as well as fundamental research in physics, featuring lectures, problem-solving classes, hands-on scientific programming, lab courses, as well as thesis work. 
Specializations include (i) fundamental physics research, including theory as well as experiment, (ii) applied physics, with focus on materials science and applied optics, (iii) nuclear technology, and (iv) medical physics.
An upgrade of the programme forthcoming in 2026 Fall will establish a new specialization focusing on quantum technologies.

\item Web: \url{https://fizikusmsc.bme.hu/en/}

\item Contact person: Andras Palyi

\item Contact email: \href{mailto:palyi.andras@ttk.bme.hu}{palyi.andras@ttk.bme.hu}

\end{itemize}

\subsection{Chalmers University of Technology (Chalmers)}

\subsubsection{Engineering Physics BSc}
\label{app:chalmers:engineering-physics-bsc}

\begin{itemize}

\item Key courses relevant for OSQ+: \href{https://www.chalmers.se/en/education/your-studies/find-course-and-programme-syllabi/course-syllabus/TIF395/?acYear=2026%2F2027}{Quantum physics}

\item Description: The students in the Engineering Physics program have a mandatory 9-credit course called 
\href{https://www.chalmers.se/en/education/your-studies/find-course-and-programme-syllabi/course-syllabus/TIF395/?acYear=2026%2F2027}{Quantum physics} at the beginning of the third year of studies. This course is also mandatory for students in the Chemical Engineering with Engineering Physics program and can be taken as an elective by students at the Global Systems Engineering program and the Engineering Mathematics program. Furthermore, all bachelor students at Chalmers do a 15-credit bachelor thesis in three to six students during the spring term of their third year. Each year, several such groups do their bachelor thesis in the research groups at Chalmers that work on quantum technology.

\end{itemize}

\subsubsection{The Quantum Technology profile track in Physics MSc}
\label{app:chalmers:the-quantum-technology-profile-track-in-physics-msc}

\begin{itemize}

\item Key courses relevant for OSQ+: Quantum computing, Superconductivity and low-temperature physics, Quantum optics and Quantum Informatics, Superconducting devices, Fundamentals of micro and nano-fabrication, Modeling and fabrication, Open quantum systems, Science, innovation and entrepreneurship

\item Description: In this profile track, students explore how quantum physics is being transformed into a practical discipline, and applied to real technologies in the field of quantum computing. Chalmers carries out internationally leading research in this area, and is in charge of developing Sweden’s largest quantum computer right on campus.

    The students study quantum optics, superconducting devices, open quantum systems, and micro- and nanofabrication, combining fundamental quantum physics with hands-on understanding of the technologies used to build quantum systems.
    
    This opens up opportunities for research and development careers in quantum computing and devices, advanced electronics, and emerging high-technology industries.

\item Web: \url{https://www.chalmers.se/en/education/find-masters-programme/physics-msc/}

\end{itemize}

\subsubsection{The Quantum Engineering profile track in the Nanotechnology master program}
\label{app:chalmers:the-quantum-engineering-profile-track-in-the-nanotechnology-master-program}

\begin{itemize}

\item Key courses relevant for OSQ+: Quantum computing, Non-equilibrium processes, Superconducting devices, Open quantum systems, From quantum optics to quantum technology, Superconducting devices: fundamentals and applications, Superconductivity and low-temperature physics, Microwave engineering

\item Description: Note: Chalmers is reorganizing its master programs from 2027 such that this master program will be split up and no longer contain this profile track.

\item Web: \url{https://www.chalmers.se/en/education/your-studies/find-course-and-programme-syllabi/programme-overview/MPNAT/?acYear=2026/2027&year=1}

\end{itemize}

\subsection{Delft University of Technology (TU Delft)}

\subsubsection{Minor Quantum Science and Quantum Information}
\label{app:tu-delft:minor-quantum-science-and-quantum-information}

\begin{itemize}

\item Key courses relevant for OSQ+: Quantum Communication and Computation, Quantum Sensing and Measurement, Solid-State Quantum Bits, Quantum Engineering Group Project.

\item Description: The Minor Quantum Science and Quantum Information (QSQI), normally 30 ECTS, provides BSc students from (Applied) Physics, Astronomy, Electrical Engineering, (Applied) Mathematics and Computer Science with a multidisciplinary introduction to quantum science and technology. The programme combines a foundational module in either Quantum Physics or Information and Computation, depending on the student's academic background, with quantum communication and computation, sensing, and solid-state quantum devices. Astronomy students follow both foundational modules, resulting in a total study load of 35 ECTS. Of particular relevance to superconducting quantum technology, the Solid-State Quantum Bits module comprises Semiconductor Quantum Bits (4 ECTS) and Superconductor Quantum Bits (5 ECTS) (TN3166-B, App.~\ref{app:tu-delft:superconductor-quantum-bits-tn3166-b}). The minor concludes with the 6 ECTS Quantum Engineering Group Project, in which students work on the design, hardware and/or software components of a quantum device, providing an early connection between theoretical knowledge and practical quantum engineering.

\item Web: \url{https://qutechacademy.nl/bachelor/}

\item Contact person: Eva de Haan

\item Contact email: \href{mailto:Minor-QSQI-TNW@tudelft.nl}{Minor-QSQI-TNW@tudelft.nl}

\end{itemize}

\subsubsection{MSc Applied Physics -- Physics for Quantum Devices and Quantum Computing}
\label{app:tu-delft:msc-applied-physics-physics-for-quantum-devices-and-quantum-computing}

\begin{itemize}

\item Key courses relevant for OSQ+: Fundamentals of Quantum Information, Theoretical Concepts of Quantum Hardware (AP3433), Experimental State-of-the-Art in Quantum Hardware (AP3443), Quantum Error Correction, Modelling of Superconducting Devices, Qubit Dynamics and Quantum Control, Quantum Computer Architecture.

\item Description: The MSc Applied Physics track ``Physics for Quantum Devices and Quantum Computing'' provides a specialised TU Delft training route towards quantum hardware and superconducting quantum technology. It combines a strong foundation in applied and condensed-matter physics with specialised education in quantum information, quantum hardware, superconducting devices, quantum control, error correction and quantum computer architecture. The listed courses are options within the flexible curriculum of the 2-year, 120 ECTS MSc programme. Other options include advanced solid-state physics, nanotechnology, mesoscopic physics and quantum transport. Track-related options include assessed cleanroom fabrication in Nanotechnology (AP3222), practical electron microscopy (AP3252), and spectroscopy and transport theory in Mesoscopic Physics (AP3261), including Andreev reflection and Josephson junctions. Approximation Methods for Quantum Mechanics (AP3304) uses a transmon Hamiltonian to teach variational methods. Electronics for Physicists (AP3652), a general elective with restricted MSc access, offers microwave instrumentation laboratories. The research and development orientation includes the compulsory Systems Engineering for Physicists (AP3832, 5 ECTS) and, as one Professional Practice option, the Systems Engineering Company Project (AP3841, 15 ECTS), in which multidisciplinary teams address a company-defined engineering problem under academic guidance. The programme includes a 30 ECTS professional orientation component and a 45 ECTS MSc thesis. Thesis projects are carried out in the Quantum Nanoscience department, QuTech and related research groups, allowing students to connect theoretical and device-level education directly to ongoing quantum technology research.

\item Web: \url{https://www.tudelft.nl/en/education/programmes/masters/ap/msc-applied-physics/applied-physics-programme/track-physics-for-quantum-devices-and-quantum-computing}

\item Contact person: QuTech Academy

\item Contact email: \href{mailto:info-qutechacademy@tudelft.nl}{info-qutechacademy@tudelft.nl}

\end{itemize}

\subsubsection{MSc Quantum Information Science \& Technology (QIST)}
\label{app:tu-delft:msc-quantum-information-science-technology-qist}

\begin{itemize}

\item Key courses relevant for OSQ+: Homologation for QIST, Fundamentals of Quantum Information, Qubit Dynamics and Quantum Control, Quantum Computation and Quantum Programming, Quantum Devices and Interfaces, Quantum Computer Architecture, Orientation Team Project, Multidisciplinary Team Project.

\item Description: The MSc Quantum Information Science \& Technology (QIST) is a 2-year, 120 ECTS joint MSc programme offered by TU Delft and Leiden University, bringing together physics, mathematics, electrical engineering and computer science. Eligible backgrounds include physics, astronomy, mathematics, electrical engineering and computer science. A 10 ECTS homologation programme in the first quarter is compulsory and runs alongside the Orientation Team Project. In consultation with instructors, students select two of three clusters according to their prior knowledge. The three clusters offer 15 ECTS of instruction in total, and all students are assessed across all three~\cite{Ercan2026Homologation}. Alongside the homologation programme, the compulsory course Equipping the QIST Professional (QIST4000, 1 ECTS) provides a credit-bearing professional-skills strand that integrates career orientation, ethics and reflection early in the curriculum~\cite{Ercan2026Homologation}. The curriculum subsequently connects quantum information, devices, control, programming and computer architecture. In the first quarter of year one, students take the 5 ECTS Orientation Team Project (QIST4200). In the first quarter of year two, the 15 ECTS Multidisciplinary Team Project (QIST4500) brings students from different technical backgrounds together to address open-ended quantum challenges. The Joint Interdisciplinary Project (IFM4040) is an alternative to QIST4500. The research and design orientation includes a 44 ECTS MSc thesis. The business orientation combines a 30 ECTS research thesis with 14 ECTS of relevant business or entrepreneurship education, or an internship. Students can specialise in quantum computing and simulation, quantum communication, and quantum sensing and metrology.

\item Web: \url{https://www.tudelft.nl/en/education/programmes/masters/qist/msc-quantum-information-science-technology}

\item Contact person: Eva de Haan

\item Contact email: \href{mailto:Info-MSc-QIST@tudelft.nl}{Info-MSc-QIST@tudelft.nl}

\end{itemize}

\subsection{Saarland University (UdS)}

\subsubsection{BSc and MSc in Quantum Engineering}
\label{app:uds:bsc-and-msc-in-quantum-engineering}

\begin{itemize}

\item Key courses relevant for OSQ+: Quantum Computing

\item Description: It offers a solid education on the necessary physics and engnieering. Within it, there is a Quantum Computing course with a module on superconducting qubits

\item Web: \url{https://www.uni-saarland.de/en/study/programmes/master/quantum-engineering.html}

\item Contact person: Prof. Jürgen Eschner https://www.uni-saarland.de/

\end{itemize}

\subsection{Technical University of Munich / Ludwig-Maximilians-University Munich (TUM/LMU)}

\subsubsection{Master Quantum Science \& Technology (QST)}
\label{app:tum-lmu:master-quantum-science-technology-qst}

\begin{itemize}

\item Key courses relevant for OSQ+: Quantum Computing with Superconducting Qubits: Basic Concepts, Quantum Computing with Superconducting Qubits: From Fabrication to Algorithms, Advanced Lab Course, Journal Club, Seminar: Superconducting Quantum Circuits, QST Experiment course

\item Description: Quantum Science and Technology is a highly interdisciplinary field that brings together concepts and methods from numerous areas of contemporary science and technology. It offers significant opportunities for the development of future technologies in areas such as information processing, sensing, and computing. Key research directions include quantum computing, quantum sensing, quantum simulation, quantum materials, and quantum cryptography, among others.

The field is based on a fundamental understanding of quantum-mechanical principles while drawing extensively on neighboring disciplines, including mathematics, computer science, electrical engineering, and chemistry. Recognizing the interdisciplinary nature of this emerging field, the Technical University of Munich (TUM) and Ludwig-Maximilians-University Munich (LMU) jointly established the interdisciplinary Master's degree program in Quantum Science and Technology.

Students in the program benefit from Munich's strong research ecosystem, in particular through the close connection to the Excellence Cluster Munich Center for Quantum Science and Technology (MCQST).

\item Web: \url{https://academics.nat.tum.de/en/msc/qst}

\item Contact person: Student Academic Advisor Marianne Köpf

\item Contact email: \href{mailto:study@nat.tum.de}{study@nat.tum.de}

\end{itemize}

\subsection{University of Cologne (UZK)}

\subsubsection{Physics MSc, Specialization in Foundations of Quantum Technology: Matter, Light and Information}
\label{app:uzk:physics-msc-specialization-in-foundations-of-quantum-technology-matter-light-and-information}

\begin{itemize}

\item Key courses relevant for OSQ+: Quantum Information Theory, Platforms for Quantum Technologies, Quantum Sensing and Control, Introduction to Superconducting Qubits, Selected topics in Quantum Technology, Quantum Electronics and Qubits

\item Description: In this module, you will deepen previous knowledge, learn the basics of quantum technologies and specialize in one or more areas (matter, light and/or information), acquire and train new skills. This includes: to understand fundamental concepts of quantum technologies and information; to describe physical (matter- or light-based) platforms relevant to quantum technologies; to understand the benefits and challenges of conventional and topological quantum technologies; to translate theoretical concepts of quantum information into their physical realizations. The module prepares for topics of current research in quantum technology and towards their own research activity within the master thesis. The module is subdivided into core courses, specialized courses, an advanced seminar and a research internship and contains Lectures, problem classes, seminar (optional), research internship (guidance to independent research; optional).

\item Web: \url{https://physik.uni-koeln.de/en/studium-lehre/master-of-science/curriculum-courses/specialization-part/area-of-specialization-foundations-of-quantum-technologies-matter-light-information-ml4q}

\item Contact person: Prof. Erwann Bocquillon

\item Contact email: \href{mailto:bocquillon@ph2.uni-koeln.de}{bocquillon@ph2.uni-koeln.de}

\end{itemize}

\subsection{University of the Basque Country (EHU)}

\subsubsection{Master Quantum Science \& Technology (QST)}
\label{app:ehu:master-quantum-science-technology-qst}

\begin{itemize}

\item Key courses relevant for OSQ+: Quantum Computing and Quantum Information I, Quantum Computing and Quantum Information II, Quantum Optics, Quantum Technologies, Quantum Labs, Condensed Matter and Quantum Statistical Physics, Quantum Matter, Advanced Lab Course, \emph{Quantum Glue} Seminars, Colloquia of the EHU Quantum Center, BasQ-IBM Courses.

\item Description: Quantum physics lies at the center of science and engineering in our new century. Quantum Science and Technology EHU Master’s program squarely recognizes this fact by providing a solid foundation in several facets of quantum science and technology. Created in 2011, it is the first Master program on this topic in Spain. Teaching and mentoring responsibilities are undertaken by University teaching staff and Ikerbasque researchers, with proven track record in both teaching and research.

The objective of the Master is to bring students to the level of knowledge and experience that allows them to choose academic or professional careers inside or outside physics, acquiring the capability to undertake research at the forefront of quantum physics and technology.

It is a research-oriented master that can be considered a step towards doctoral studies. The students can choose among two possible career paths: Quantum Information and Technology and Fundamental Physics (Gravitation, Cosmology, Condensed Matter and Quantum Field Theory),  or even a superposition of the two, which makes this Master unique. The program provides students with transferable skills in acquisition, creation and presentation of knowledge, with special emphasis in individual work and initiative within a research group.

Students, additionally, may benefit from from the emerging research ecosystem in quantum technologies in the Basque Country, which counts with several research centers and institutions, as well as the Ikerbasque-IBM quantum center, which provides access to an IBM System II.

\item Web: \url{https://www.ehu.eus/en/web/master/master-science-quantum-technology}

\item Contact person: Master director, Asier L\'opez Eiguren

\item Contact email: \href{mailto:asier.lopez@ehu.eus}{asier.lopez@ehu.eus}

\end{itemize}

\subsection{Université Grenoble Alpes (UGA)}

\subsubsection{Master 2 in Quantum Information and Quantum Engineering (QIQE)}
\label{app:uga:master-2-in-quantum-information-and-quantum-engineering-qiqe}

\begin{itemize}

\item Key courses relevant for OSQ+: Open Quantum Systems, Quantum Condensed Matter, Quantum Optics, Solid State Qubits, Quantum Algorithms, Nanomagnetism and Spintronics, Microwaves and Cryoelectronics, From Nanofabrication in Research Labs to VLSI, Quantum Algorithm Practicals -- IBM-Q, QIQE and Nanophysics Seminars, Thematic and Interdisciplinary Projects.

\item Description: The QIQE Master 2, offered by Universit\'e Grenoble Alpes (UGA) and embedded within the QuantAlps research federation, trains students at the interface of fundamental quantum physics, experimental implementations, and quantum technologies. The fall semester (30 ECTS) is structured around three pillars -- Fundamentals, Implementations, and Instrumentation -- complemented by thematic and interdisciplinary projects, seminars, and hands-on practicals on real superconducting circuit experiments and IBM-Q cloud quantum processors. The spring semester (30 ECTS) is dedicated to a full research internship in a laboratory or industrial environment. The program is taught entirely in English and allows students to pursue the UGA Graduate School program in Quantum and to apply for QuanTEdu Excellence Scholarships, supporting a continuous Master-to-PhD pipeline.

\item Web: \url{https://master-nanosciences.univ-grenoble-alpes.fr/academic-program/quantum-information-quantum-engineering/}

\item Contact person: Pr Franck Balestro

\item Contact email: \href{mailto:franck.balestro@neel.cnrs.fr}{franck.balestro@neel.cnrs.fr}

\end{itemize}

\section{Highlighted courses}
\label{app:courses}

\subsection{Aalto University (Aalto)}

\subsubsection{Quantum Circuits}
\label{app:aalto:quantum-circuits}

\begin{itemize}

\item Contact person: Sorin Paraoanu

\item Contact email: \href{mailto:sorin.paraoanu@aalto.fi}{sorin.paraoanu@aalto.fi}

\item Description: The course provides a unique  learning path to equip the students with skills directly relevant for present-day superconducting quantum computing research and development. It introduces the students to circuits, transmission lines, superconductivity, and Josephson effect, and it shows how they all come together in the design of present-day quantum computers. The course features a COMSOL demo/hands-on practice, and has a number of invited invited lectures from IQM. At the end of the course, a visit is typically organized to a research lab on superconducting circuits or to Aalto Q20.

\end{itemize}

\subsubsection{Quantum Labs}
\label{app:aalto:quantum-labs}

\begin{itemize}

\item Contact person: Ilkka Tittonen, Laure Mercier de Lépinay

\item Contact email: \href{mailto:ilkka.tittonen@aalto.fi}{ilkka.tittonen@aalto.fi},
\href{mailto:laure.mercierdelepinay@aalto.fi}{laure.mercierdelepinay@aalto.fi}

\item Description: Laboratory course providing experimental projects such as: characterization of transmon devices. temperatude-dependent noise measurements, dual-path interference, quantization of conductance, SQUID magnetometry. The course is organized by two departments from two different schools at Aalto:  Department of Applied Physics and Department of Electronics and Nanoengineering.

\end{itemize}

\subsubsection{Practical Quantum Computing}
\label{app:aalto:practical-quantum-computing}

\begin{itemize}

\item Contact person: Alexandru Paler

\item Contact email: \href{mailto:alexandru.paler@aalto.fi}{alexandru.paler@aalto.fi}

\item Description: The attendees learn about algorithms, quantum gates, optimization, error correction, surface codes, lattice surgery, quantum key distribution. Students write Python scripts that simulate, compile and optimize quantum circuits and become familiar with Qiskit, Cirq, and Stim.
The participants have the opportunity to carry out small exploratory research projects related to the topics presented. The course is provided by the Department of Computer Science.

\end{itemize}

\subsubsection{Introduction to Quantum Technology}
\label{app:aalto:introduction-to-quantum-technology}

\begin{itemize}

\item Contact person: Matti Raasakka

\item Contact email: \href{mailto:matti.raasakka@aalto.fi}{matti.raasakka@aalto.fi}

\item Description: The course introduces basic concepts of quantum physics (Dirac notations, Bloch sphere, observables, measurements, Pauli matrices, entanglement, etc.). One of the key learning outcomes is identifying technological applications in sensing and communication utilizing control at the level of individual quantum states. The course is administered by the Department of Electronics and Nanoengineering.

\end{itemize}

\subsection{Budapest University of Technology and Economics (BME)}

\subsubsection{Quantum Information Processing}
\label{app:bme:quantum-information-processing}

\begin{itemize}

\item Contact person: Andras Palyi

\item Contact email: \href{mailto:palyi.andras@ttk.bme.hu}{palyi.andras@ttk.bme.hu}

\item Description: The course provides an introduction to quantum information theory, quantum communication, and quantum computing. 
The main prerequisite for the course is linear algebra, hence it is readily available for engineering students without quantum physics background.
The key background material for the course the lecture notes "Understanding Quantum Information and Computation
" by John Watrous.

\end{itemize}

\subsubsection{Quantum Computing Architectures}
\label{app:bme:quantum-computing-architectures}

\begin{itemize}

\item Contact person: Andras Palyi

\item Contact email: \href{mailto:palyi.andras@ttk.bme.hu}{palyi.andras@ttk.bme.hu}

\item Description: The course introduces the physical principles, control methods, and technological implementations underlying modern quantum computers.
After a general introduction to the fundamentals of quantum information processing and the most important minimal models (qubits, coupled qubits, oscillator, coupled qubit and oscillator), most of the course details the physics of  semiconductor spin qubits and superconducting qubits. 
Physical principles and models for initialization, qubit control, readout, and decoherence are covered, and key experiments are discussed.
The course concludes with a lecture on quantum computing architectures beyond spin and superconducting qubits, discussing the challenges of scalability and alternative platforms such as trapped ions, nitrogen-vacancy centers in diamond, and photonic quantum computers.

\end{itemize}

\subsection{Chalmers University of Technology (Chalmers)}

\subsubsection{Quantum mechanics}
\label{app:chalmers:quantum-mechanics}

\begin{itemize}

\item Contact person: Matthias Geilhufe

\item Contact email: \href{mailto:matthias.geilhufe@chalmers.se}{matthias.geilhufe@chalmers.se}

\item Description: As a continuation of the introductory quantum mechanics courses, this course aims at providing the students with a firm, deeper knowledge of nonrelativistic quantum mechanics, at demonstrating the power of quantum mechanics to describe microscopic phenomena, and at introducing the students to its contemporary applications. This will give the students insight in the physics underlying modern technology and in experiments that cannot be explained with classical physics. In this way, the course will help preparing the students for courses in, for example, condensed matter physics, quantum field theory, spectroscopy, or quantum computing.

Syllabus: \url{https://www.chalmers.se/en/education/your-studies/find-course-and-programme-syllabi/course-syllabus/TIF430/}

\end{itemize}

\subsubsection{Quantum engineering}
\label{app:chalmers:quantum-engineering}

\begin{itemize}

\item Contact person: Per Hyldgaard

\item Contact email: \href{mailto:hyldgaar@chalmers.se}{hyldgaar@chalmers.se}

\item Description: The objective for this course is to meet the increased need of knowledge about quantum engineering that electrical engineers, material scientists, and other applied physicists have entering the field of nanoscale physics and technology.

The goal of the course is to give students theoretical and technical skills to use quantum theory as tool in their continued studies and research. After completing the course in Quantum Engineering the student will have: acquired familiarity with basic tools of quantum mechanics, practical skills in solving standard quantum mechanical problems, understood and applied concepts of quantum tunneling, understood and used second quantization for the harmonic oscillator, gained numerical skills in treating scattering off and transmission through barriers, use the Lewis model of chemical bonding, apply valence bond and molecular orbital theory to common bonding situations in organic chemistry, and predict the structure of and the electron distribution in organic molecules.

Syllabus: \url{https://www.chalmers.se/en/education/your-studies/find-course-and-programme-syllabi/course-syllabus/FKA133/}

\end{itemize}

\subsubsection{Fundamentals of micro- and nanotechnology}
\label{app:chalmers:fundamentals-of-micro-and-nanotechnology}

\begin{itemize}

\item Contact person: Avgust Yurgens

\item Contact email: \href{mailto:avgust.yurgens@chalmers.se}{avgust.yurgens@chalmers.se}

\item Description: Microelectronics has had tremendous development during the last 10 years broadening the field of applications in many directions. The industry is constantly pushing the critical device dimensions down to the nanometer scale. This is not possible without development of the material science and nano-processing technology. A great many sophisticated instruments and techniques built up to make and characterize micro- and nano-scale devices have already become indispensable in virtually every research area and high-tech industry. There are numerous and growing novel applications in telecommunication, safety, photonics, optoelectronics, energy harvesting, micro-fluidics, sensors, information storage, etc. that demand reliable nano-processing techniques and tools. Further progress requires a continuous search for new materials (e.g. graphene), new physical principles of operation (e.g. spintronics) and advanced methods of fabrication, processing and characterization of nano-devices (e.g. focused-ion milling, x-ray- and near-field lithography). The course aims at giving a basic knowledge of modern micro- and nano-scale processing (pattern transfer by different lithography techniques; the plasma-, thermal-, and chemical processes for etching and modification of materials; thin film deposition methods), as well as characterization techniques for assessing the resulting materials- and device properties. Also, a few examples of basic processing steps for fabrication of CMOS-transistors, light-emitting diodes, lasers, micro-electromechanical systems and microfluidic devices will be described. Laboratory exercises in the clean room of the Microtechnology Centre at Chalmers (MC2) will demonstrate how the nano-scale fabrication equipment functions in reality.

Syllabus: \url{https://www.chalmers.se/en/education/your-studies/find-course-and-programme-syllabi/course-syllabus/FKA196/}

\end{itemize}

\subsubsection{From quantum optics to quantum technologies}
\label{app:chalmers:from-quantum-optics-to-quantum-technologies}

\begin{itemize}

\item Contact person: Witlef Wieczorek

\item Contact email: \href{mailto:witlef.wieczorek@chalmers.se}{witlef.wieczorek@chalmers.se}

\item Description: The course introduces how one can describe, manipulate, and detect quantum mechanical systems such as single atoms and photons, and how advances in the control and measurement of these systems are driving the so-called second quantum revolution through the four pillars of quantum technologies: quantum computation, quantum simulation, quantum communication, and quantum sensing. This revolution is being pushed forward by large research initiatives worldwide, such as the Wallenberg Centre for Quantum Technology (WACQT) in Sweden, of which Chalmers is the main node, the EU Quantum Flagship in Europe, and many more. The course gives an overview on this very active field of research and connects via lectures, exercise sessions, and a laboratory session in a state-of-the-art facility to ongoing research on quantum mechanical superconducting circuits, microwave photons, and optomechanical systems.

Syllabus: https://www.chalmers.se/en/education/your-studies/find-course-and-programme-syllabi/course-syllabus/MCC185/

\end{itemize}

\subsubsection{Building and programming a quantum computer}
\label{app:chalmers:building-and-programming-a-quantum-computer}

\begin{itemize}

\item Contact person: Simone Gasparinetti

\item Contact email: \href{mailto:simone.gasparinetti@chalmers.se}{simone.gasparinetti@chalmers.se}

\item Description: The course consists of lectures and a project. The main part is a challenge-driven project executed by two to four students. The students are given the unique opportunity to design a project centered around any layer of the quantum computing stack, or at the interface between layers. We are able to offer such projects thanks to the Wallenberg Centre for Quantum Technology, whose core project is to build a full-stack quantum computer based on superconducting circuits.

The course starts with seven lectures on the fundamentals of quantum mechanics, quantum software, and quantum hardware. Next, the students draft and receive feedback on their project proposals. The challenge-driven projects run for the rest of the semester under the supervision of academic personnel at Chalmers. At the end of the semester, the teams present their results, and hand in a written report.

Syllabus: \url{https://www.chalmers.se/en/education/your-studies/course-selection-and-registration/select-courses/choose-a-tracks-course/building-and-programming-a-quantum-computer/}

\end{itemize}

\subsubsection{Quantum computing}
\label{app:chalmers:quantum-computing}

\begin{itemize}

\item Contact person: Anton Frisk Kockum

\item Contact email: \href{mailto:anton.frisk.kockum@chalmers.se}{anton.frisk.kockum@chalmers.se}

\item Description: The aim of this overview course is to familiarise the students with both important quantum algorithms (such as Quantum Fourier transform, Phase estimation, and Shor's algorithm), variational quantum algorithms that utilise an interplay between classical and quantum computers (such as the Variational Quantum Eigensolver (VQE), and the Quantum Approximate Optimisation algorithms (QAOA), among others), and the intersection of quantum computing and machine learning. The course will also give the students practical experince of programming a quantum computer. Quantum computers are rapidly improving, and recently quantum computational primacy was achieved, i.e., a quantum computer was able to perform a computational task much faster than a classical computer. Quantum computing is expected to have applications in many areas of society. The course prepares the students for applying quantum computation to a variety of important problems.

Syllabus: \url{https://www.chalmers.se/en/education/your-studies/find-course-and-programme-syllabi/course-syllabus/MCC155/}

\end{itemize}

\subsubsection{Superconductivity and low-temperature physics}
\label{app:chalmers:superconductivity-and-low-temperature-physics}

\begin{itemize}

\item Contact person: Thilo Bauch

\item Contact email: \href{mailto:thilo.bauch@chalmers.se}{thilo.bauch@chalmers.se}

\item Description: Physical phenomena are often studied at low temperature, particularly within condensed matter physics. Coherence effects become dominating. The course contents are concentrated to a few sub-fields: (1) Studies of superconductors (about half the time), both an understanding of superconductivity starting from microscopic properties and of macroscopic quantum effects, particularly the Josephson effects. (2) Properties of superfluid helium and Bose-Einstein condensates, i.e. of macroscopic quantum fluids. (3) Low temperature techniques, i.e. a summary of different cooling methods, thermal properties of materials, thermometry, etc. The course is suitable for those that want to continue doing research in physics.

Syllabus: \url{https://www.chalmers.se/en/education/your-studies/find-course-and-programme-syllabi/course-syllabus/FMI036/}

\end{itemize}

\subsubsection{Open quantum systems}
\label{app:chalmers:open-quantum-systems}

\begin{itemize}

\item Contact person: G\"oran Johansson

\item Contact email: \href{mailto:goran.l.johansson@chalmers.se}{goran.l.johansson@chalmers.se}

\item Description: Realistic descriptions of systems used for quantum technologies need to include imperfections, originating from remaining weak interactions with uncontrolled parts of the environment. The effects of such imperfections are often described using Lindblad master equations, determining the time evolution of the system's density matrix. The purpose of this course is to go through both a microscopic derivation of these equations as well as to give examples of the most common uses of these equations on practical quantum systems. The examples include a practical laboratory session on a system used for quantum technology, e.g. experimentally determining coherence properties of a small superconducting quantum circuit, with the purpose of complementing the theoretical description with hands-on experience.

Syllabus: \url{https://www.chalmers.se/en/education/your-studies/find-course-and-programme-syllabi/course-syllabus/MCC180/}

\end{itemize}

\subsubsection{Superconducting devices: fundamentals and applications}
\label{app:chalmers:superconducting-devices-fundamentals-and-applications}

\begin{itemize}

\item Contact person: Floriana Lombardi

\item Contact email: \href{mailto:floriana.lombardi@chalmers.se}{floriana.lombardi@chalmers.se}

\item Description: Superconductivity is a fascinating phenomenon that allows us to observe quantum mechanical effects at the macroscopic scale. A tremendous importance of superconductivity for fundamental science can be seen from the fact that there are at least 12 Nobel laureates in physics, who obtained the price for research related to superconductivity. Besides being of tremendous interest in themselves and vehicles for development key concepts and methods in theoretical physics, superconductors have found important applications in modern society. Those range from high power applications and strong superconducting magnets used in medicine, diagnostics and particle accelerators; to most sensitive quantum devices capable of measuring about a trillionth part of the Earths magnetic field and a millionth part of the electron charge.

Syllabus: https://www.chalmers.se/en/education/your-studies/find-course-and-programme-syllabi/course-syllabus/MCC015/

\end{itemize}

\subsubsection{Modeling and fabrication of micro/nanodevices}
\label{app:chalmers:modeling-and-fabrication-of-micro-nanodevices}

\begin{itemize}

\item Contact person: Avgust Yurgens

\item Contact email: \href{mailto:avgust.yurgens@chalmers.se}{avgust.yurgens@chalmers.se}

\item Description: The course aims to give students an introduction to research and fabrication of components in a cleanroom environment, which is important for later activities both in research and in the micro- and nanotechnology industry. Learning outcomes (after completion of the course the student should be able to): fabricate parts of micro- or nano-devices; structure and plan project work; understand processing techniques involved in their project; know how to work safely in the MC2 clean room; write scientific reports and make clear presentation; put performed work and results in a bigger context.

Syllabus: \url{https://www.chalmers.se/en/education/your-studies/find-course-and-programme-syllabi/course-syllabus/MCC115/}

\end{itemize}

\subsection{Delft University of Technology (TU Delft)}

\subsubsection{Superconductor Quantum Bits (TN3166-B)}
\label{app:tu-delft:superconductor-quantum-bits-tn3166-b}

\begin{itemize}

\item Contact person: C. K. Andersen, L. DiCarlo

\item Contact email: c.k.andersen@tudelft.nl, l.dicarlo@tudelft.nl

\item Description: The course covers the phenomenological theory of superconductivity, Josephson junctions, superconducting devices, quantum circuits and cavities. Students learn to analyse quantised superconducting circuits and distinguish between different approaches to operating superconducting qubits. Credits: 5 ECTS. Study guide: \url{https://www.studyguide.tudelft.nl/courses/study-guide/educations/31158}

\end{itemize}

\subsubsection{Quantum Sensing and Measurement (TN3156)}
\label{app:tu-delft:quantum-sensing-and-measurement-tn3156}

\begin{itemize}

\item Contact person: A. Chatterjee, M. Rossi

\item Contact email: \href{mailto:anasua.chatterjee@tudelft.nl}{anasua.chatterjee@tudelft.nl},
\href{mailto:m.rossi-1@tudelft.nl}{m.rossi-1@tudelft.nl}

\item Description: Students relate classical and quantum noise to power spectral densities and shot noise, then use density matrices and Lindblad master equations to describe open systems. Continuous measurement links measurement backaction to the standard quantum limit. Tutorials and a simulation project give students practice modelling open and continuously monitored quantum systems. Credits: 4 ECTS. Study guide: \url{https://www.studyguide.tudelft.nl/courses/study-guide/educations/30804}

\end{itemize}

\subsubsection{Fundamentals of Quantum Information (QIST4310)}
\label{app:tu-delft:fundamentals-of-quantum-information-qist4310}

\begin{itemize}

\item Contact person: L. DiCarlo, M. Blaauboer

\item Contact email: \href{mailto:l.dicarlo@tudelft.nl}{l.dicarlo@tudelft.nl},
\href{mailto:m.blaauboer@tudelft.nl}{m.blaauboer@tudelft.nl}

\item Description: Students use states, gates, measurements and entanglement to analyse elementary quantum algorithms and error correction. A previous edition included a Quantum Inspire tutorial and algorithm homework. For 2026--27, a platform introduction and extra-credit work were scheduled after the 1 November reporting date. The platform offers simulators and circuit-level access to superconducting processors, including Tuna-17. Physical execution is not a course requirement established by the syllabus. Credits: 4 ECTS. Study guide: \url{https://www.studyguide.tudelft.nl/courses/study-guide/educations/31350}

\end{itemize}

\subsubsection{Theoretical Concepts of Quantum Hardware (AP3433)}
\label{app:tu-delft:theoretical-concepts-of-quantum-hardware-ap3433}

\begin{itemize}

\item Contact person: C. K. Andersen, M. F. Rimbach-Russ

\item Contact email: \href{mailto:c.k.andersen@tudelft.nl}{c.k.andersen@tudelft.nl},
\href{mailto:m.f.russ@tudelft.nl}{m.f.russ@tudelft.nl}

\item Description: Students model closed and open quantum systems, using superconducting circuits among the examples. They derive effective dynamics for single- and two-qubit gates and relate Hamiltonian engineering to qubit operations, readout and decoherence. A transmon-modelling notebook was used in a previous edition. Credits: 4 ECTS. Study guide: \url{https://www.studyguide.tudelft.nl/courses/study-guide/educations/31535}

\end{itemize}

\subsubsection{Modelling of Superconducting Devices (AP3472)}
\label{app:tu-delft:modelling-of-superconducting-devices-ap3472}

\begin{itemize}

\item Contact person: B. M. Terhal, S. Bosco, D. P. DiVincenzo

\item Contact email: b.m.terhal@tudelft.nl, s.bosco@tudelft.nl, d.p.divincenzo@tudelft.nl

\item Description: Starting from classical circuit Lagrangians and Hamiltonians, students quantize electrical networks and use black-box quantization to model superconducting devices. Weekly problems connect analytical and numerical models of transmons, flux qubits, couplers and amplifiers to qubit--cavity interactions and dissipative environments. The course uses Ciani, DiVincenzo and Terhal's \emph{Lecture Notes on Quantum Electrical Circuits}~\cite{ciani2024lecture}. Credits: 4 ECTS. Study guide: \url{https://www.studyguide.tudelft.nl/courses/study-guide/educations/31538}

\end{itemize}

\subsubsection{Qubit Dynamics and Quantum Control (QIST4300)}
\label{app:tu-delft:qubit-dynamics-and-quantum-control-qist4300}

\begin{itemize}

\item Contact person: V. V. Dobrovitski, M. Veldhorst

\item Contact email: v.v.dobrovitski@tudelft.nl, m.veldhorst@tudelft.nl

\item Description: Students analyse free and driven qubits in rotating frames, resonant Rabi oscillations, environmental noise, relaxation and dephasing. Bloch--Redfield and Lindblad descriptions connect these effects to spin echo, dynamical decoupling and Hamiltonian engineering. In a numerical group project, students use QuTiP notebooks to investigate a selected problem, such as Gaussian or Lorentzian noise, Bloch--Siegert shifts, subharmonic resonances or linear response, and present their results in a scientific report and an oral presentation. Credits: 4 ECTS. Study guide: \url{https://www.studyguide.tudelft.nl/courses/study-guide/educations/31349}

\end{itemize}

\subsubsection{Quantum Computer Architecture (QIST4400)}
\label{app:tu-delft:quantum-computer-architecture-qist4400}

\begin{itemize}

\item Contact person: F. Sebastiano, S. Feld

\item Contact email: f.sebastiano@tudelft.nl, s.feld@tudelft.nl

\item Description: Students trace quantum instructions through compilation, mapping and scheduling to classical control and readout hardware. Topics include error correction, transmitter and receiver architectures, frequency conversion, modulation and amplification. Cryogenic CMOS illustrates the constraints on electronics operated near the quantum processor. Credits: 5 ECTS. Study guide: \url{https://www.studyguide.tudelft.nl/courses/study-guide/educations/31353}

\end{itemize}

\subsubsection{Quantum Error Correction (AP3452)}
\label{app:tu-delft:quantum-error-correction-ap3452}

\begin{itemize}

\item Contact person: B. M. Terhal

\item Contact email: \href{mailto:b.m.terhal@tudelft.nl}{b.m.terhal@tudelft.nl}

\item Description: Students analyse stabilizer, topological, surface and bosonic codes and the conditions for fault-tolerant computation. Numerical exercises use Stim and PyMatching to simulate noisy surface-code circuits, decode syndromes and investigate how logical error rates depend on physical noise and code size. Credits: 4 ECTS. Study guide: \url{https://www.studyguide.tudelft.nl/courses/study-guide/educations/31537}

\end{itemize}

\subsubsection{Nanotechnology (AP3222)}
\label{app:tu-delft:nanotechnology-ap3222}

\begin{itemize}

\item Contact person: S. Goswami, R. A. Norte

\item Contact email: s.goswami@tudelft.nl, r.a.norte@tudelft.nl

\item Description: Students select materials, growth and etching processes, lithography, pattern transfer and characterization methods to design a fabrication sequence. In assessed cleanroom laboratory work they carry out a complete nanofabrication task. This track-related course develops fabrication skills relevant to quantum devices. Credits: 6 ECTS. Study guide: \url{https://www.studyguide.tudelft.nl/courses/study-guide/educations/31530}

\end{itemize}

\subsubsection{Electronics for Physicists (AP3652)}
\label{app:tu-delft:electronics-for-physicists-ap3652}

\begin{itemize}

\item Contact person: R. N. Schouten, C. K. Andersen, I. Esmaeil Zadeh

\item Contact email: r.n.schouten@tudelft.nl, c.k.andersen@tudelft.nl, i.esmaeilzadeh@tudelft.nl

\item Description: Students simulate, prototype and measure analogue and digital circuits built from passive and active components. Required laboratory exercises cover noise, interference, microwave techniques and instrumentation using oscilloscopes, signal generators, network analysers and lock-in amplifiers. The course primarily serves experimental PhD students and postdoctoral researchers. Motivated second-year MSc students may apply subject to availability. Credits: 3 ECTS. Study guide: \url{https://www.studyguide.tudelft.nl/courses/study-guide/educations/31170}

\end{itemize}

\subsection{Leibniz Supercomputing Centre (LRZ)}

\subsubsection{Practical Course: Experimental Evaluation and Characterization of Quantum Computing Systems}
\label{app:lrz:practical-course-experimental-evaluation-and-characterization-of-quantum-computing-systems}

\begin{itemize}

\item Contact person: Martin Schulz, Minh Chung

\item Contact email: schulzm(at)in.tum.de,
\href{mailto:minh.chung@lrz.de}{minh.chung@lrz.de}

\item Description: This course is organized jointly by TUM, LRZ and LMU, and is closely linked to the testbed program BEAST (Bavarian Energy, Architecture and Software Testbed) at LRZ. Its objective is to complement theoretical quantum-computing education with direct exposure to real quantum hardware and experimental system evaluation. The curriculum integrates High Performance Computing (HPC) with Quantum Computing (QC). Instruction combines weekly lectures, vendor talks, progressive assignments, and projects. 
    
    The course modules include 
    \begin{itemize}
    \begin{singlespacing}
    \item Quantum Computing Basics, covering quantum operations, tensor products, entanglement, simulation methods, cross-entropy benchmarking and VQE/hybrid algorithms; 
    \item Superconducting QC, which includes device characteristics, calibration procedures, error profiles, hardware-specific optimizations; 
    \item Trapped-ion QC; 
    \item Neutral-atom QC. 
    \end{singlespacing}
    \end{itemize}
    Assignments include cross-entropy benchmarking, variational quantum algorithms, topology-aware qubit mapping, error mitigation and pulse level control. The final projects address topics such as Knapsack problem and quantum mechanics molecular dynamics simulation. 
    
    The course runs for 10 weeks, with 2-3 hours sessions per week. Through this training, the course emphasizes experimental best practices to students, and prepare students to critically evaluate quantum hardware performance.

\end{itemize}

\subsection{Saarland University (UdS)}

\subsubsection{Introduction to Quantum Information}
\label{app:uds:introduction-to-quantum-information}

\begin{itemize}

\item Contact person: Frank Wilhelm-Mauch

\item Contact email: \href{mailto:f.wilhelm-mauch@fz-juelich.de}{f.wilhelm-mauch@fz-juelich.de}

\item Description: Outline: 1. Mathematical Techniques of quantum science 2. Entanglement 3. Classical and quantum circuits 4. Foundational Algorithms 5. Implementations of Quantum Computing 6. Adiabatic Quantum Computing 7. Error correction 8. Modern algorithm

\end{itemize}

\subsection{Technical University of Munich (TUM)}

\subsubsection{PushQuantum}
\label{app:tum:pushquantum}

\begin{itemize}

\item Description: PushQuantum is a student-led initiative that gives participants the opportunity to discover quantum technologies beyond the classroom. Its activities combine practical learning with interaction and collaboration, including hands-on workshops, hackathons, and visits to companies working in the quantum technology sector. The club is a place for students from different backgrounds to develop practical skills, learn about current developments, and get a better understanding of possible career opportunities in the quantum field.

\end{itemize}

\subsection{Technical University of Munich / Walther Meissner Institute (TUM/WMI)}

\subsubsection{Quantum Computing with Superconducting Qubits: Basic Concepts}
\label{app:tum-wmi:quantum-computing-with-superconducting-qubits-basic-concepts}

\begin{itemize}

\item Contact person: Christian Schneider, Vera Bader, Stefan Filipp

\item Contact email: \href{mailto:christian.schneider@wmi.badw.de}{christian.schneider@wmi.badw.de},
\href{mailto:vera.bader@wmi.badw.de}{vera.bader@wmi.badw.de},
\href{mailto:stefan.filipp@wmi.badw.de}{stefan.filipp@wmi.badw.de}

\item Description: How do quantum computers work? Which algorithms are available that may provide a 'quantum advantage' as compared to their classical counterparts? How can algorithms be optimized so that the underlying quantum hardware is used optimally? How far advanced is the current technology? And what are the challenges ahead? The course sheds light on these and related questions. As one of the most promising platforms for a fully operational quantum computing platform, superconducting qubits will be elaborated on and their operational principles will be discussed in detail. Other promising quantum computing platforms will also be discussed and compared with one another.\
The course will address the following topics:
\begin{itemize}
\begin{singlespacing}
\item Basic principles of qubits and quantum gates
\item Basic Algorithms such as Quantum teleportation, Grover's search algorithm, Quantum Fourier Transform or Shor's factorization algorithm
\item Quantum Algorithms for applications (variational algorithms for quantum chemistry, combinatorial optimization problem using quantum approximate optimization algorithm)
\item Superconducting quantum circuits for quantum computation (qubits, couplers)
\item Control and readout of superconducting qubits
\item Characterization of qubits, gates and quantum processors
\item Overview of other quantum computing platforms such as trapped ions and spin qubits

\end{singlespacing}

\end{itemize}
To complement the theoretical content of the lecture with practical experience, students get cloud access to a calibrated in-house quantum processor to apply the measurement techniques covered in the lecture. Later in the course, they can further practice their learned skills in a Qlympics challenge, a playful, challenge-based learning environment.\\
The module contains a lecture and an exercise.

\end{itemize}

\subsubsection{Quantum Computing with Superconducting Qubits: From Fabrication to Algorithms}
\label{app:tum-wmi:quantum-computing-with-superconducting-qubits-from-fabrication-to-algorithms}

\begin{itemize}

\item Contact person: Benjamin Lienhard, Stefan Filipp

\item Contact email: \href{mailto:benjamin.lienhard@wmi.badw.de}{benjamin.lienhard@wmi.badw.de},
\href{mailto:stefan.filipp@wmi.badw.de}{stefan.filipp@wmi.badw.de}

\item Description: Quantum computing is in the middle of the so-called Noisy Intermediate-Scale Quantum (NISQ) computing era that is characterized by the fact that computer architectures do not yet have error correction mechanisms, but first algorithms that finish within the available coherence time can already be tested on real quantum computer prototypes. These algorithms hold the promise to offer a wide variety of applications, such as in quantum chemistry, finance, or logistics. With these prospects, quantum computing enjoys a very high level of media attention, spurred even more by first signs of a quantum advantage on quantum processors with a few dozens of superconducting qubits as well as by publicly available cloud-based quantum computing services. Based on the first part of the course “Quantum Computing with Superconducting Qubits: Basic Concepts,” superconducting qubits will be elaborated on and their operational principles will be discussed in detail.

This advanced course addresses the following topics:
\begin{itemize}
\begin{singlespacing}
\item Introduction to quantum computing \& superconducting qubit architectures (review ‘Quantum Computing with Superconducting Qubits: Basic Concepts')
\item Different types of superconducting qubits (phase qubit, (generalized) flux qubit, fluxonium qubit, …)
\item Design of superconducting quantum circuits
\item Noise and de-coherence, Master-equation description, characterization measurements (Rabi, Ramsey, Spin-Echo, CPMG, …)
\item Multi-qubit systems, entangling gate, geometric gates
\item (Optimal) control for high-fidelity operations
\item Calibration \& Characterization (Error amplification sequences, randomized benchmarking, …)
\item Measurement of qubit (joint \& single-shot readout, reset protocols, quantum-limited amplifiers)
\item Hybrid systems (superconducting quantum circuits coupled to atoms, spins, phonons, …)
\item Error correction and error mitigation, bosonic (cat) codes
\item Applications: Quantum Simulation of Spins, Quantum Chemistry, Optimization, Machine Learning

\end{singlespacing}

\end{itemize}

\end{itemize}

\subsubsection{Advanced Lab Course}
\label{app:tum-wmi:advanced-lab-course}

\begin{itemize}

\item Contact person: Stefan Filipp, Hans Huebl

\item Contact email: \href{mailto:stefan.filipp@wmi.badw.de}{stefan.filipp@wmi.badw.de},
\href{mailto:study@nat.tum.de}{study@nat.tum.de}

\item Description: Advanced laboratory course within the physics curriculum that complements lectures. It provides students with the opportunity to apply previously acquired knowledge in a practical, research-oriented setting. Working in small groups, participants conduct complex experiments, analyze data, and present their findings in written reports and oral discussions. As part of a lecture collection, the lab course serves to deepen understanding by bridging theory and experimental practice while introducing students to scientific working methods.

\textit{Qubit Control and Characterization for Superconducting Quantum Processors}
The experiment introduces fundamental concepts of quantum mechanics such as the Bloch sphere, coherence, and qubit dynamics, and applies them to real quantum hardware.
Students learn how superconducting transmon qubits are operated, controlled with microwave pulses, and measured via resonator-based readout techniques. A major part of the course involves performing calibration procedures — such as spectroscopy, Rabi, Ramsey, and randomized benchmarking experiments — to optimize single-qubit gate performance and evaluate coherence properties ($T_1$ and $T_2$ times).
The goal is to provide hands-on experience with quantum computing hardware and programming, enabling students to understand and improve qubit performance in a realistic experimental setting.

\textit{Josephson Effects in Superconductors}
A low-temperature experiment at liquid helium temperature (4.2\,K) is conducted to investigate a superconducting tunnel junction, known as a Josephson junction. The system consists of two niobium electrodes (each about 100\,nm thick) separated by a thin aluminum oxide (AlO\textsubscript{x}) layer of approximately 17\,nm. The junction area is square-shaped with an edge length of about 20\,$\mu$m.
Josephson junctions exhibit a finite supercurrent (Josephson current) flowing through the tunneling barrier even at zero voltage. The maximum Josephson current $I_{\mathrm c}$ is determined by measuring the current–voltage (IV) characteristics of the junction.
The zero-voltage supercurrent depends on the phase difference $\phi$ between the macroscopic wave functions of the two superconducting electrodes and follows the relation $I_{\mathrm s}= I_{\mathrm c} \sin \phi$. This phase difference can be influenced by applying a magnetic field parallel to the tunneling barrier. As a result, the maximum Josephson current shows a characteristic dependence on the magnetic field, analogous to the diffraction pattern of a slit in optics. By recording this pattern, the Josephson penetration depth can be derived from its periodicity.
The experiment provides fundamental insights into the physics of Josephson junctions as well as into experimental techniques used in low-temperature research.

\textit{The Josephson Parametric Amplifier}
In superconducting quantum circuits, such as quantum bits, information is processed and transferred in the form of microwave quantum signals. Moreover, at the end of quantum information protocols, these signals have to be recorded by room temperature electronic devices. Since microwave quantum signals typically consist of very few photons, they must be ampliﬁed in order to achieve reasonable signal-to-noise ratios. Therefore, low-noise ampliﬁcation of quantum signals is crucial. Modern low-noise microwave ampliﬁers are built upon superconducting Josephson parametric devices, such as a ﬂux-driven Josephson Parametric Ampliﬁer (JPA), which allows to reach the standard quantum limit of ampliﬁcation and even go beyond it. The current JPA is formed by a superconducting quantum interference device (SQUID) combined with a superconducting coplanar waveguide resonator. The combined system acts as a tunable nonlinear microwave resonator, whose frequency can be varied in-situ via an external magnetic ﬁeld. A mechanical analogue would be a pendulum of variable length, allowing one to tune its eigenfrequency. Tunability of the nonlinear microwave resonator can be exploited to parametrically pump the JPA via application of a strong microwave signal at twice the resonant frequency. This, in turn, can result in a strong parametric ampliﬁcation of weak quantum signals incident at the JPA. The same parametric ampliﬁcation mechanism can be exploited further for generation of genuine quantum signals in the form of squeezed vacuum states.

\end{itemize}

\subsubsection{Seminar: Superconducting Quantum Circuits}
\label{app:tum-wmi:seminar-superconducting-quantum-circuits}

\begin{itemize}

\item Contact person: Vera Bader, Stefan Filipp

\item Contact email: \href{mailto:vera.bader@wmi.badw.de}{vera.bader@wmi.badw.de},
\href{mailto:stefan.filipp@wmi.badw.de}{stefan.filipp@wmi.badw.de}

\item Description: Within the seminar "Superconducting Quantum Circuits", students present state-of-the-art developments in modern quantum technology with superconducting quantum circuits. In this field, fundamental research in academia has meanwhile triggered highly dynamical activities from established large corporations (Google, IBM, Intel etc.) and ambitious startups (Rigetti, IQM, HQS etc.). In particular, superconducting quantum circuits belong to the few prime candidates for a scalable quantum computer.
The content of the seminar is focused on the following topics:
\begin{itemize}
\begin{singlespacing}
\item Foundations and applications of superconducting quantum circuits in quantum computing, quantum simulation, quantum communication, quantum sensing, and quantum metrology
\item Superconducting quantum technology: Resonators, waveguides, quantum bits, couplers, quantum-limited amplifiers, quantum processors, quantum error correction etc.
\item State-of-the-art fabrication and measurement techniques for superconducting quantum circuits
\item Investigation of the fundamental light-matter interaction "on a chip" using superconducting quantum circuits
\item Quantum information theoretical concepts: Entanglement, quantum gates, quantum algorithms, quantum memories, quantum measurements etc.
\item The coupling of nanomechanical systems and spin ensembles to superconducting circuits
\item Challenges: longer quantum coherence, higher gate fidelities, scalability to a large number of qubits etc.
\item Latest developments on the strive towards quantum advantages over conventional technology
\item Propagating quantum microwaves emitted by superconducting circuits: quantum resources, quantum microwave communication, quantum radar
\end{singlespacing}
\end{itemize}

\end{itemize}

\subsubsection{Journal Club}
\label{app:tum-wmi:journal-club}

\begin{itemize}

\item Contact person: Anirban Bhattacharjee, Stefan Filipp

\item Contact email: \href{mailto:anirban.bhattacharjee@wmi.badw.de}{anirban.bhattacharjee@wmi.badw.de},
\href{mailto:stefan.filipp@wmi.badw.de}{stefan.filipp@wmi.badw.de}

\item Description: The journal club focuses on research in the field of superconducting qubits and is open to all members of the academic community, including BSc, MSc, PhD students, and postdoctoral researchers. The aim is to provide a collaborative and interdisciplinary environment to explore the latest developments in superconducting quantum circuits and related topics.
Participants take responsibility for a specific journal and present the most recent publications from that source, providing an overview of new results, methods, and trends in the field of superconducting qubits. Each session highlights current advances in areas such as qubit design, coherence optimization, quantum control, error mitigation, and scalable quantum architectures.
In addition, one selected paper is discussed in detail during each meeting, allowing for a deeper examination of the methodology, results, and implications of the work.
The journal club encourages active participation, critical discussion, and exchange of ideas, fostering a strong understanding of both foundational and cutting-edge topics across all levels of experience.\

\end{itemize}

\subsection{University of Cologne (UZK)}

\subsubsection{Quantum Information Theory}
\label{app:uzk:quantum-information-theory}

\begin{itemize}

\item Contact person: Felix Motzoi

\item Contact email: \href{mailto:f.motzoi@fz-juelich.de}{f.motzoi@fz-juelich.de}

\item Description: Targeted at graduate students with a background in quantum mechanics, this course dives into the specialized field of superconducting qubits, one of the leading physical implementations of quantum computing. Students will gain an in-depth understanding of the design, manipulation, and optimization of superconducting qubits, as well as the challenges related to decoherence and error correction, with a strong hands-on component. The course bridges theoretical quantum mechanics and experimental physics, emphasizing the practicalities of building a functioning quantum computer. \
The course will address the following topics:
1.Information and Quantum Information;
2.Anatomy a Quantum Computer;
3.Bits and Gates with Quantum Mechanics;
4.Running a Quantum Computer ;
5.An Algorithm for Quantum Simulation;
6.Entanglement and Quantifying Non-classicality;
7.The Bell Test Experiment;
8.Quantum Cryptography;
9.Distribution Learning;
10.Grover search and Deutsch-Jozsa;
11.Quantum Errors and Error-Correction;
12.Phase estimation and Factoring;
13.Quantum Equation Solving

\end{itemize}

\subsubsection{Quantum Sensing and Control}
\label{app:uzk:quantum-sensing-and-control}

\begin{itemize}

\item Contact person: Matthias Mueller

\item Contact email: \href{mailto:ma.mueller@fz-juelich.de}{ma.mueller@fz-juelich.de}

\item Description: This course offers a comprehensive introduction to the principles and applications of quantum sensing, focusing on how quantum systems can be engineered to achieve measurement precision beyond classical limits. Designed for advanced students in physics, engineering, or related fields, it develops a unified understanding of sensing by combining quantum mechanics with statistical estimation theory. Students will explore how quantum states, dynamics, and noise processes influence measurement sensitivity, while gaining practical insight into modern sensing protocols and control techniques. Key topics include quantum measurement theory, parameter estimation, and noise characterization, with an emphasis on real-world implementations such as atomic clocks, magnetometry, and interferometry. \
The course will address the following topics:
1. Introduction to Quantum Sensing;
2. Classical Measurements (Statistical Methods I);
3. Quantum Maps and Measurements;
4. Fisher Information for Quantum Measurements;
5. Sensing of Time-Dependent Deterministic Signals;
6. Stochastic Processes (Statistical Methods II);
7.Noisy Quantum Dynamics;
8. Noise Spectroscopy and Reconstruction;
9. Robust Pulses and Pulse Sequences

\end{itemize}

\subsubsection{Introduction to Superconducting Qubits}
\label{app:uzk:introduction-to-superconducting-qubits}

\begin{itemize}

\item Contact person: Felix Motzoi

\item Contact email: \href{mailto:f.motzoi@fz-juelich.de}{f.motzoi@fz-juelich.de}

\item Description: Targeted at graduate students with a background in quantum mechanics, this course dives into the specialized field of superconducting qubits, one of the leading physical implementations of quantum computing. Students will gain an in-depth understanding of the design, manipulation, and optimization of superconducting qubits, as well as the challenges related to decoherence and error correction, with a strong hands-on component. The course bridges theoretical quantum mechanics and experimental physics, emphasizing the practicalities of building a functioning quantum computer. 
\
The course will address the following topics:
1.QC Blueprint and DiVincenzo criteria;
2.QC execution: operators and math;
3.Quantization of macroscopic circuits;
4.Blackbox quantization and diagonalization;
5.Qubit manipulation;
6.Error sources and optimization;
7.Optimization of qutrit dynamics;
8.Two qubit direct gates;
9.Mediated two-qubit gates;
10.Dispersive, homodyne measurement;
11.Readout and measurement statistics;
12.Decoherence mechanisms;

\end{itemize}

\subsection{University of the Basque Country (EHU)}

\subsubsection{Quantum Computing and Quantum Information I}
\label{app:ehu:quantum-computing-and-quantum-information-i}

\begin{itemize}

\item Contact person: Mikel Sanz, I\~nigo Egusquiza

\item Contact email: \href{mailto:mikel.sanz@ehu.eus}{mikel.sanz@ehu.eus},
\href{mailto:inigo.egusquiza@ehu.eus}{inigo.egusquiza@ehu.eus}

\item Description: What is quantum information, and how does it relate to the emerging field of quantum computing? Which fundamental concepts from information theory carry over to the quantum regime, and which must be reformulated? How are quantum circuits constructed, and what algorithms offer a potential quantum advantage over classical methods? What are the key mathematical tools---from unitary decompositions to complexity theory---needed to understand and design quantum algorithms? And how do quantum resources such as entanglement and magic states enable computational speedups? The course sheds light on these and related questions. As a central framework for modern quantum information processing, the theory of open quantum systems and the Kraus representation will be elaborated on and their operational principles will be discussed in detail. Other foundational topics in quantum computation and algorithms will also be covered and compared with their classical counterparts.\
The course will address the following topics:
\begin{itemize}
\begin{singlespacing}
\item Quantum Information and foundational concepts
  \begin{itemize}
  \item Information theory: general concepts, typicality, and Shannon theory
  \item Divergences and metrics, both classical and quantum mechanical
  \item Classical channels and their quantum analogues
  \item Open quantum systems and the Kraus representation theorem
  \end{itemize}
\item Quantum Computation and Quantum Algorithms
  \begin{itemize}
  \item Introduction to classical computation and reversible computation
  \item Classical--quantum computational equivalence
  \item Decomposition of unitaries: Givens rotations
  \item Quantum circuits and circuit models
  \item Classical and quantum complexity theory
  \item Solovay--Kitaev theorem and efficient gate approximation
  \item Fundamental structures: Pauli and Clifford groups, Gottesman--Knill theorem
  \item Quantum resources and their role in computational advantage
  \end{itemize}
\end{singlespacing}
\end{itemize}
The module contains lecture-based sessions and seminars. The planned workload is as follows:
\begin{itemize}
\begin{singlespacing}
\item Lecture-based: 40 face-to-face hours, 60 non face-to-face hours (100 hours total)
\item Seminar: 10 face-to-face hours, 15 non face-to-face hours (25 hours total)
\end{singlespacing}
\end{itemize}

\end{itemize}

\subsubsection{Quantum Computing and Applications}
\label{app:ehu:quantum-computing-and-applications}

\begin{itemize}

\item Contact person: Lianao Wu, G\'eza Toth

\item Contact email: \href{mailto:lianao.wu@ehu.eus}{lianao.wu@ehu.eus},
\href{mailto:geza.toth@ehu.eus}{geza.toth@ehu.eus}

\item Description: What are the core principles of advanced quantum computing, and how can quantum circuits be shown to be universal? Which physical platforms best satisfy DiVincenzo's criteria, and how can decoherence be mitigated via error correction and dynamical decoupling? Which algorithms, communication protocols, and entanglement-based techniques provide genuine quantum advantages? The course addresses these questions, linking abstract quantum information theory to concrete physical implementations and applications.\
The course will address the following topics:
\begin{itemize}
\begin{singlespacing}
\item Advanced quantum computing: circuit model, universality, equivalent computations, DiVincenzo's criteria, physical realizations (NMR, trapped ions, superconducting qubits)
\item Decoherence and error correction: system--bath interaction, relaxation and dephasing, decoherence-free subspaces, dynamical decoupling, break-even point, QECC and Knill--Laflamme conditions
\item Quantum algorithms: quantum Fourier transform, phase estimation, Shor's algorithm, quantum simulation, Grover's algorithm, self-protected algorithms
\item Quantum communication and no-cloning: teleportation, quantum cryptography, one-time pad, quantum money, QKD (BB84, E91), quantum random number generation
\item Quantum entanglement: EPR paradox, local hidden variables, Bell inequalities, separability, entanglement criteria (partial transposition), witnesses, measures, experiments
\item Quantum sensing and metrology: parameter estimation (Bayesian vs.\ frequentist), quantum Cram\'er--Rao bound, quantum Fisher information, interferometers, entanglement-enhanced metrology, spin squeezing, experiments
\end{singlespacing}
\end{itemize}
The module contains lecture-based sessions and seminars. The planned workload is as follows:
\begin{itemize}
\begin{singlespacing}
\item Lecture-based: 30 face-to-face hours, 45 non face-to-face hours (75 hours total)
\item Seminar: 10 face-to-face hours, 15 non face-to-face hours (25 hours total)
\end{singlespacing}
\end{itemize}

\end{itemize}

\subsubsection{Quantum Technologies}
\label{app:ehu:quantum-technologies}

\begin{itemize}

\item Contact person: Jorge Casanova, I\~nigo Egusquiza

\item Contact email: jorge.casanova@ehu.eus, inigo.egusquiza@ehu.eus

\item Description: Which physical
platforms can host a quantum technology, and what does each of them demand of
its experimenter? How does a superconducting circuit become a qubit, and why
does the same Josephson element give rise to charge, flux and fluxonium
regimes? At which energy scales does each platform operate, and what does that
imply for its control, its readout and its coherence? The course addresses
these questions through three platforms treated in depth---nitrogen-vacancy
centres, trapped ions and superconducting circuits---chosen so that students
can compare the physical resources, the natural gate mechanisms and the
limitations of each. The superconducting-circuit part is the one directly
relevant to OSQ+, and it is developed from first principles rather than
assumed. The course will address the following topics:

\begin{itemize}

\item Nitrogen-vacancy centres: nuclear magnetic resonance at the nanoscale,
sensing and metrology at room temperature, heterodyne detection, entangling
operations between electron and nuclear spins

\item Trapped ions: Paul and Penning traps, the Lamb--Dicke parameter, driving
and sidebands, the Cirac--Zoller scheme, the M{\o}lmer--S{\o}rensen gate

\item Superconducting circuits: superconductivity, tunnelling and the Josephson
effect, modelling and quantisation of electrical circuits, charge qubits and
the transmon regime, flux qubits and the fluxonium, interference-based and
flux-controlled qubits, and protected designs such as the 0--$\pi$ and KITE
qubits

\end{itemize}

The superconducting block is built up from classical circuit theory and the
Josephson relations before the circuit is quantised, so that students arriving
from engineering recognise the starting point and those arriving from physics
recognise the destination; Vool and Devoret and Garc\'ia Ripoll are its main
references. The module contains lecture-based sessions and seminars. The
planned workload is as follows:

\begin{itemize}

\item Lecture-based: 30 face-to-face hours, 45 non face-to-face hours (75 hours
total)

\item Seminar: 10 face-to-face hours, 15 non face-to-face hours (25 hours
total)

\end{itemize}

\end{itemize}

\subsubsection{Quantum Labs}
\label{app:ehu:quantum-labs}

\begin{itemize}

\item Contact person: David Novoa, Joseba Zubia

\item Contact email: david.novoa@ehu.eus,,
\href{mailto:joseba.zubia@ehu.eus}{joseba.zubia@ehu.eus}

\item Description: What does it take to
measure a quantum state rather than to compute with one? How is a single photon
produced on demand, and how can a genuinely non-classical source be told apart
from a faint classical one? How is a correlation certified as non-classical,
and how does experimental uncertainty propagate into that claim? Quantum Labs
is the experimental course of the programme, and roughly half of it is spent at
the bench. Its implementation platform is photonic rather than superconducting,
but the competences it builds are the platform-independent experimental ones:
aligning and operating instrumentation, acquiring and analysing data from a
real device, reconstructing quantum states from measurement records, and
treating uncertainty explicitly. Each topic is paired with a laboratory
experiment. The course will address the following topics:

\begin{itemize}

\item Physics of the laser and laser--matter interaction: spontaneous and
stimulated emission, rate equations for multilevel lasing, laser types and
laboratory safety, beam characterisation, time-resolved spectroscopy

\item Generation of quantum light: nonlinear quantum optics, frequency mixing,
spontaneous parametric down-conversion, squeezing

\item Characterisation of quantum light: heralded single photons, entangled
photon pairs, photon statistics and the second-order correlation function,
the Hanbury Brown--Twiss effect, Bell inequalities, quantum state tomography

\item Quantum interferometry: wave--particle duality, single-photon Michelson
and Mach--Zehnder interferometry, indistinguishability and the
Hong--Ou--Mandel effect

\item Quantum communication and sensing: random number generation, quantum key
distribution and the BB84 protocol, magnetometry with nitrogen-vacancy centres

\item Uncertainty in experimental science: fundamentals of uncertainty and
error propagation

\end{itemize}

Two features are worth noting in the context of this paper. The laboratory is
the point at which students from different backgrounds converge on a common
experimental practice, independently of the platform on which they later
specialise. And assessment rests on written reports in which students analyse
data they have taken themselves and answer specific questions about the
measurement, a format that remains robust in the presence of generative AI
tools. The module contains lecture-based sessions, seminars and laboratory
work. The planned workload is as follows:

\begin{itemize}

\item Lecture-based: 10 face-to-face hours, 15 non face-to-face hours (25 hours
total)

\item Seminar: 10 face-to-face hours, 15 non face-to-face hours (25 hours
total)

\item Applied laboratory-based groups: 20 face-to-face hours, 30 non
face-to-face hours (50 hours total)

\end{itemize}

\end{itemize}

\subsection{Université Grenoble Alpes (UGA)}

\subsubsection{Solid State Qubits}
\label{app:uga:solid-state-qubits}

\begin{itemize}

\item Contact person: Nicolas Roch, Tristan Meunier

\item Contact email: \href{mailto:nicolas.roch@neel.cnrs.fr}{nicolas.roch@neel.cnrs.fr}

\item Description: This course introduces quantum information processing through the lens of solid-state experimental platforms. Starting from an overview of the different qubit types -- atoms, photons, and solid-state devices -- the course covers in depth two major implementations: superconducting qubits, including their circuit Hamiltonians, qubit manipulation, circuit quantum electrodynamics, decoherence, and multi-qubit systems; and spin qubits, including semiconducting spin qubits, single and double quantum dots, molecular qubits with implementations of Grover's algorithm, and NV centers with optical detection. A final chapter addresses prospects for quantum computing, including scalability, new materials, and hybrid circuits.

\end{itemize}

\subsubsection{Transmon Qubit Calibration Practicals}
\label{app:uga:transmon-qubit-calibration-practicals}

\begin{itemize}

\item Contact person: Quentin Ficheux, Wiebke Hasch-Guichard

\item Contact email: \href{mailto:quentin.ficheux@neel.cnrs.fr}{quentin.ficheux@neel.cnrs.fr},
\href{mailto:wiebke.hash-guichard@neel.cnrs.fr}{wiebke.hash-guichard@neel.cnrs.fr}

\item Description: This hands-on laboratory course offers students a unique opportunity to calibrate superconducting transmon qubits from scratch on real quantum hardware hosted at Institut N\'eel. Working on a dedicated dilution refrigerator equipped with state-of-the-art microwave electronics, students carry out the full calibration sequence of a chip with multiple uncoupled transmon qubits -- starting from resonator and qubit spectroscopy to identify transition frequencies, through time-domain measurements to extract coherence properties (T1 and T2), and culminating in the benchmarking of single-qubit gates. The course bridges the theoretical concepts covered in Solid State Qubits and Quantum Algorithms with the day-to-day realities of experimental quantum computing research.

\end{itemize}

\subsubsection{Quantum Algorithms}
\label{app:uga:quantum-algorithms}

\begin{itemize}

\item Contact person: Alain Champenois, Valentin Savin

\item Contact email: \href{mailto:alain.champenois@quobly.io}{alain.champenois@quobly.io},
\href{mailto:valentin.savin@quobly.io}{valentin.savin@quobly.io}

\item Description: This course makes quantum algorithms and their implementations accessible to a broader audience, explaining the principles of quantum programming as distinct from classical programming. It covers the full arc from classical computing models and the motivation for quantum speedup, through landmark algorithms such as Grover's search and Shor's factorization, to more applied topics including quantum error correction (stabilizer formalism, surface codes), quantum annealing, and hybrid classical-quantum approaches such as QAOA and the Variational Quantum Eigensolver (VQE) for quantum chemistry. The course is taught in part by local researchers.

\end{itemize}

\subsubsection{Quantum Algorithm Practicals -- IBM-Q}
\label{app:uga:quantum-algorithm-practicals-ibm-q}

\begin{itemize}

\item Contact person: Alain Champenois,  Valentin Savin

\item Contact email: \href{mailto:alain.champenois@quobly.io}{alain.champenois@quobly.io},
\href{mailto:valentin.savin@quobly.io}{valentin.savin@quobly.io}

\item Description: This hands-on practical course focuses on the implementation of elementary quantum algorithms on superconducting quantum processors and simulators using the IBM-Q cloud platform. Following a ``learning by doing'' approach in small groups, students install Qiskit on their laptops, set up their IBM Quantum accounts, and develop practical skills in Python programming, quantum circuit design, and algorithm implementation. This course is a direct complement to the Quantum Algorithms lecture, allowing students to translate theoretical concepts into working code executed on real quantum hardware.

\end{itemize}

\subsubsection{QIQE and Nanophysics Seminars}
\label{app:uga:qiqe-and-nanophysics-seminars}

\begin{itemize}

\item Contact person: Franck Balestro, David Ferrand

\item Contact email: \href{mailto:franck.balestro@neel.cnrs.fr}{franck.balestro@neel.cnrs.fr},
\href{mailto:david.ferrand@neel.cnrs.fr}{david.ferrand@neel.cnrs.fr}

\item Description: A series of regular and extended seminars common to the Nanophysics and QIQE Master 2 specialities complements the regular course offer during the fall semester. Topics include mechanical systems in the quantum regime, simulation of devices for spin qubits, and spin qubits with NV centers. The series also features sessions dedicated to professional development and career orientation, including a presentation by the director of the Physics Doctoral School on PhD opportunities and a talk by the CEO of a quantum startup using superconducting circuits, giving students a concrete perspective on entrepreneurship and career paths in the quantum technology ecosystem.

\end{itemize}

\subsubsection{From Nanofabrication in Research Labs to VLSI}
\label{app:uga:from-nanofabrication-in-research-labs-to-vlsi}

\begin{itemize}

\item Contact person: Franck Bassani, Philippe Rodriguez, Yannick Le Tiec, Giselle Elbaz

\item Description: Taught by researchers and engineers from CEA Grenoble, this course bridges small-scale academic fabrication and large-scale industrial semiconductor manufacturing. The first part covers the main nanofabrication and characterization techniques used in cleanrooms in research and semi-industrial environments, illustrated through concrete examples from the Minatech Campus in Grenoble, including thin film deposition, lithography and etching processes, ion implantation, chemical mechanical polishing, molecular bonding, and characterization techniques. The second part describes device technologies from bulk to FinFET and FDSOI transistors, discusses the evolution toward new computing paradigms such as in-memory computing, and concludes with an overview of beyond-CMOS devices. The course is particularly valuable for students interested in the fabrication side of quantum hardware.

\end{itemize}

\section{Non-university education activities}
\label{app:nonuniversity}

\subsection{Aalto University (Aalto)}

\subsubsection{Aalto University Executive Education and Professional Development}
\label{app:aalto:aalto-university-executive-education-and-professional-development}

\begin{itemize}

\item Target group: executives and professionals

\item Description: Provides education in cutting-edge scientific, engineering, and business-related themes (including quantum), promoting lifewide learning opportunities for current and future business leades.

\item Web: \url{https://www.aaltoee.fi/en}

\item Contact person: Web-based contact

\end{itemize}

\subsubsection{Summer schools and international scientific meetings}
\label{app:aalto:summer-schools-and-international-scientific-meetings}

\begin{itemize}

\item Target group: PhD and MSc students, policymakers, general public

\item Description: Researchers at Aalto have the opportunity to organize conferences, scientific meetings, and other events related to quantum technologies, benefiting from co-funding from InstituteQ. Examples of such meetings are Finnish Quantum Days (various universities in Finland), Low-Temperature Quantum Detectors 2025 conference (Helsinki), Spring School on Quantum Optics in Coherent Circuits (Kilpisj\"arvi), Open Quantum Systems and Mesoscopic Physics Winter School (Vierum\"aki), Designs for a Cooler Planet discussion on Finland's Quantum Strategy (Espoo), and the InstituteQ Colloquia series (various universities in Finland).

\item Web: \url{https://instituteq.fi/news-events/}

\item Contact person: Mahdi Moghaddam

\item Contact email: \href{mailto:mahdi.moghaddam@aalto.fi}{mahdi.moghaddam@aalto.fi}

\end{itemize}

\subsubsection{Seminars}
\label{app:aalto:seminars}

\begin{itemize}

\item Target group: PhD students and postdocs

\item Description: Aalto organizes various seminars for researchers, aiming at exposing students and postdocs to topics of specific interest for our research groups. Aalto Quantum Physics seminar offers regular meetings, typically with external speakers. Aalto Entangled Seminar is a grass-root initiative aimed at improving presentation skills and discussing research in an informal setting.

\item Web: \url{https://www.aalto.fi/en/department-of-applied-physics/aalto-quantum-physics-seminars}

\item Contact person: Luca Magazz\`u, Megan Dransfield, Ilya Moskalenko, Marko Kuzmanovi\'c

\end{itemize}

\subsection{Chalmers University of Technology (Chalmers)}

\subsubsection{WACQT Summer School}
\label{app:chalmers:wacqt-summer-school}

\begin{itemize}

\item Target group: PhD students in quantum technology in Sweden

\item Description: The Wallenberg Centre for Quantum Technology (WACQT) organizes a summer school for its PhD students every other year since 2019, with 50--70 participants. The most recent one took place 18--22 August 2022 outside Gothenburg, Sweden. Its program included lectures on the topics ``Quantum machine learning'', ``Quantum metrology'', ``Superconducting quantum devices'', ``Photonic quantum memories'', ``Trapped ion quantum computation'', and ``Quantum error correction'', as well as a half-day workshop on how to do popular science presentations.
Its published programme covered quantum materials, devices, circuits and computing architectures. It paired laboratory and cleanroom visits, including exposure to cryogenic measurement setups, with company interactions and group analysis and presentation of scientific literature.

\item Web: \url{https://www.chalmers.se/en/research/centres/wacqt/graduate-school/summer-school-2025/}

\item Contact person: Peter Samuelsson

\item Contact email: \href{mailto:peter.samuelsson@fysik.lu.se}{peter.samuelsson@fysik.lu.se}

\end{itemize}

\subsubsection{Hackathons}
\label{app:chalmers:hackathons}

\begin{itemize}

\item Target group: University students, PhD students, and working professionals in Sweden

\item Description: Chalmers hosts a yearly quantum hackathon, in Gothenburg, Sweden, through the Wallenberg Centre for Quantum Technology (WACQT) and its Research Arena for Quantum Computing, at Chalmers Next Labs. Over one weekend, teams are formed to tackle real industry challenges, explore what quantum technology can do, and run their solutions on IBM quantum computers.

\item Web: \url{https://www.chalmers.se/en/research/centres/wacqt/wacqt-quantum-technology-testbed/quantum-hackathon-2027/}

\item Contact person: Sofie Sk\"onvall

\item Contact email: \href{mailto:sofie.skonvall@chalmersnextlabs.se}{sofie.skonvall@chalmersnextlabs.se}

\end{itemize}

\subsection{Delft University of Technology (TU Delft)}

\subsubsection{QuantumLab Delft / Qlabs}
\label{app:tu-delft:quantumlab-delft-qlabs}

\begin{itemize}

\item Target group: Secondary-school pupils and teachers.

\item Description: QuantumLab Delft is a hands-on laboratory environment for secondary-school pupils, offering activities for school classes as well as individual \textit{profielwerkstuk} projects. Students work with experiments related to modern physics and quantum mechanics, including topics such as quantum conductance, quantum cryptography, tunnelling, spectroscopy, and NV-centre-based sensing. The aim is to build intuition for concepts such as quantization, measurement, coherence, and experimental quantum physics before students enter higher education. QuantumLab Delft is part of the broader Quantum Delta NL Qlabs network, which connects regional education hubs for pupils under 18 and supports shared educational resources, workshops, and teacher engagement.

\item Web: \url{https://oit.tudelft.nl/QLabDelft/main/qlabdelft.html}
\url{https://quantumdelta.nl/quantum-labs-qlabs}

\end{itemize}

\subsubsection{Tools from the Quantum Industry}
\label{app:tu-delft:tools-from-the-quantum-industry}

\begin{itemize}

\item Target group: Doctoral students, researchers and engineers

\item Description: QuTech Academy organised workshops on 9--10 December 2024 and 10--11 December 2025. The 2024 edition drew more than 100 participants, with talks and demonstrations from six companies and QuTech demonstrator teams. TU Delft doctoral students attending the full 2024 workshop were eligible for Graduate School credits. Topics across the workshops included circuit design and electromagnetic simulation, microwave instrumentation, control electronics, calibration, readout and integration of experimental hardware and software.

\item Web: \url{https://qutechacademy.nl/new-workshop-tools-from-the-quantum-industry-9-10-dec/}
\url{https://qutechacademy.nl/recap-tools-from-the-quantum-industry-workshop/}
\url{https://qutechacademy.nl/workshop-tools-from-the-quantum-industry/}

\item Contact person: QuTech Academy

\item Contact email: Contact email: info-qutechacademy@tudelft.nl

\end{itemize}

\subsubsection{IEEE EDS Quantum Technologies Summer School}
\label{app:tu-delft:ieee-eds-quantum-technologies-summer-school}

\begin{itemize}

\item Description: QuTech and TU Delft's Department of Quantum \& Computer Engineering organised the school on 20--22 August 2025. Its published programme covered quantum materials, devices, circuits and computing architectures. It paired laboratory and cleanroom visits, including exposure to cryogenic measurement setups, with company interactions and group analysis and presentation of scientific literature.

\item Web: \url{https://qutech.nl/qtsummerschool/}

\end{itemize}

\subsubsection{Delft Quantum Showcase}
\label{app:tu-delft:delft-quantum-showcase}

\begin{itemize}

\item Description: QuTech and Quantum Delta Delft organised editions on 12 May 2025 and 27 October 2026. The 2026 symposium and exhibition brought educational programmes and research groups together with Quantum Inspire and quantum technology companies. Exhibitors included the QIST MDP Quantum Inspire Project. Students could explain their work to prospective users and explore professional roles.

\item Web: \url{https://qutech.nl/event/delftquantumshowcase/}
\url{https://qutech.nl/event/delft-quantum-showcase-2026/}

\end{itemize}

\subsubsection{Masterclass Quantum Technologies for public professional
}
\label{app:tu-delft:masterclass-quantum-technologies-for-public-professional}

\begin{itemize}

\item Target group: Public professionals, including government and policy professionals

\item Description: Organised by the TU Delft Academy for Public Professionals at TU Delft | Campus The Hague, this masterclass is designed specifically for public professionals. Dr Christian Andersen (QuTech) explains both the promise and the hype of quantum computing, from basic principles to prospective applications such as drug development and encryption, and introduces key developments in quantum computers. Participants practise separating hype from innovation by assessing a recent industry press release. The masterclass ends with a look at a real quantum chip and an introduction to programming a quantum computer, in which participants test code on an openly available platform. It aims to build quantum literacy among public-sector professionals rather than to provide specialised technical training.

\item Web: \url{https://www.tudelft.nl/en/2025/den-haag/the-hope-and-the-hype-of-quantum-in-masterclass-quantum-technologies}
\url{https://www.tudelft.nl/en/campus-the-hague/education/education-for-public-professionals}

\item Contact person: Christian Andersen (QuTech)

\item Contact email: \href{mailto:c.k.andersen@tudelft.nl}{c.k.andersen@tudelft.nl}

\end{itemize}

\subsection{IQM Quantum Computers (IQM)}

\subsubsection{IQM Quantum School}
\label{app:iqm:iqm-quantum-school}

\begin{itemize}

\item Target group: New to quantum (university students, working professionals, quantum-curious)

\item Description: IQM Quantum School ran in December 2025 and again in August 2026, together reaching about 1500 students worldwide for 9 hours of lecture+interactive lab focused on the following learning goals:
\begin{itemize}
    \item Identify real-world problems where quantum computing provides transformative advantages over classical approaches
    \item Master the fundamental distinction between classical bits and quantum qubits, including their unique properties
    \item Design, build, and execute your own quantum circuits confidently using the IQM Resonance platform
    \item Understand and apply superposition, entanglement, and interference in algorithm design
    \item Comprehend how superconducting quantum computers translate pulses into quantum operations
    \item Recognize noise sources and their impact on quantum computation scaling
    \item Assess whether a problem is suitable for quantum acceleration or better solved classically
    \item Evaluate which quantum operations are practical on current and near-term devices
\end{itemize}

\item Web: \url{https://schools.iqmacademy.com}
\url{https://www.iqmacademy.com/quantumschool/}

\item Contact person: Daniel Bulmash

\item Contact email: \href{mailto:daniel.bulmash@iqm.tech}{daniel.bulmash@iqm.tech}

\end{itemize}

\subsubsection{Webinars and hackathons}
\label{app:iqm:webinars-and-hackathons}

\begin{itemize}

\item Target group: University students, early PhD students, and quantum professionals

\item Description: IQM runs webinars on an ad-hoc basis which are archived here. It has run its own hackathon, Quantum Hack, in Madrid and provides challenges and mentorship for ~five other hackathons per year.

\item Web: \url{https://iqm.tech/resources/webinars-podcasts/}
\url{https://iqm.tech/quantum-hack/}

\item Contact person: Niklas Steinmann, Daniel Bulmash 

\item Contact email: \href{mailto:niklas.steinmann@iqm.tech}{niklas.steinmann@iqm.tech},
\href{mailto:daniel.bulmash@iqm.tech}{daniel.bulmash@iqm.tech}

\end{itemize}

\subsection{Leibniz Supercomputing Centre (LRZ)}

\subsubsection{HPC--QC Integration Training}
\label{app:lrz:hpc-qc-integration-training}

\begin{itemize}

\item Target group: Master and PhD students

\item Description: LRZ regularly provides specialized training on the practical operation and use of quantum computing systems in HPC environments. The training is offered to internal and external participants, frequently in collaboration with quantum-hardware vendors. Its objective is to bridge the gap between high-level quantum programming and execution on real quantum processors, with particular emphasis on system characterization and hybrid HPC--QC workflows. Participants gain practical experience in evaluating quantum processors as time-dependent computational resources and learn how quantum processors can be integrated as accelerators into HPC workflows.

\item Contact person: Luigi Iapichino

\item Contact email: \href{mailto:luigi.iapichino@lrz.de}{luigi.iapichino@lrz.de}

\end{itemize}

\subsection{Munich Quantum Valley gGmbH / Walther Meissner Institute (MQV/WMI)}

\subsubsection{MQV gGmbH - Industry-research exchange}
\label{app:mqv-wmi:mqv-ggmbh-industry-research-exchange}

\begin{itemize}

\item Target group: Industry partners

\item Description: The MQV gGmbH is developing a hands-on education program designed to connect the latest developments in quantum research with the needs of industry. The program will provide a range of learning opportunities, spanning introductory workshops to more specialized courses covering quantum computing and applications.
As an integral part of the MQV ecosystem, the program will draw on expertise from leading researchers and industry partners while promoting knowledge transfer in both directions. It will also provide participants with a pathway towards collaborative quantum technology development, including opportunities to engage with the broader \href{https://www.munich-quantum-valley.de/de/industrie/quantum-pathway}{"Quantum Pathway"} and gain access to quantum hardware.
Building on the experience gained through the successful \href{https://www.lll.tum.de/ueber-uns/ql3-quantum-lifelong-learning/}{"Quantum LifeLong Learning"} initiative, the program will offer continued exchange through the MQV Partner Network.

\item Contact person: Sascha Mehlhase

\item Contact email: \href{mailto:sascha.mehlhase@munich-quantum-valley.de}{sascha.mehlhase@munich-quantum-valley.de}

\end{itemize}

\subsection{Saarland University (UdS)}

\subsubsection{WEH Teaching academy}
\label{app:uds:weh-teaching-academy}

\begin{itemize}

\item Target group: Motivated High-School teachers

\item Description: Within a 3-day program that targets motivated high school teachers around the topic of solid state physics, we are offering a lecture and discussion on the status of quantum computing and their stolid-state implementations

\item Web: \url{https://www.dpg-physik.de/veranstaltungen/2022/festkoerperphysik}

\item Contact person: Prof. Axel Lorke

\item Contact email: \href{mailto:axel.lorke@uni-due.de}{axel.lorke@uni-due.de}

\end{itemize}

\section{Public education resources and services offered}
\label{app:resourcesandservices}

\subsection{Aalto University (Aalto)}

\subsubsection{Open educational materials on quantum science and technologies}
\label{app:aalto:open-educational-materials-on-quantum-science-and-technologies}

\begin{itemize}

\item Target group: non-experts and higher

\item Description: InstituteQ offers a collection of online resources and teaching materials for those interested in starting to learn quantum technologies, organized by learning skills, such that any specific learning goal is reasonably addressed.

\item Web: \url{https://instituteq.fi/open-educational-materials-on-quantum-science-and-technologies/}

\item Contact person: InstituteQ EduQ team

\end{itemize}

\subsection{Chalmers University of Technology (Chalmers)}

\subsubsection{Lecture notes on quantum computing}
\label{app:chalmers:lecture-notes-on-quantum-computing}

\begin{itemize}

\item Target group: MSc students, interested professionals

\item Description: The lecture notes for the course Quantum computing (see description in Appendix B) have been made freely available online through arXiv, and have been used in courses in several other universities around the world.

\item Web: \url{https://arxiv.org/abs/2311.08445}

\item Contact person: Anton Frisk Kockum

\item Contact email: \href{mailto:anton.frisk.kockum@chalmers.se}{anton.frisk.kockum@chalmers.se}

\end{itemize}

\subsubsection{Open house}
\label{app:chalmers:open-house}

\begin{itemize}

\item Target group: the general public

\item Description: As part of the International Science Festival Gothenburg, the Wallenberg Centre for Quantum Technology (WACQT) at Chalmers has an open house with inspiring talks, visits to our labs to see quantum technology in action, and coffee while chatting with researchers.

\item Web: \url{https://www.chalmers.se/en/current/calendar/wacqt-open-house-2026/}

\item Contact person: Johan Veiga Benesch

\item Contact email: \href{mailto:johan.benesch@chalmers.se}{johan.benesch@chalmers.se}

\end{itemize}

\subsection{Delft University of Technology (TU Delft)}

\subsubsection{QuTech Academy and online professional education}
\label{app:tu-delft:qutech-academy-and-online-professional-education}

\begin{itemize}

\item Target group: University students, professionals, educators, and external learners.

\item Description: QuTech Academy brings together educational resources connected to QuTech, including MSc courses, thesis opportunities, online learning, and seminar-based education. TU Delft also offers online and professional courses on quantum computing, quantum hardware, and the use of Quantum Inspire. Examples include ``The Hardware of a Quantum Computer'' and ``Quantum Hardware and its Applications with Quantum Inspire''. Additional resources include the School of Quantum and the QuTech360 seminar series. Together, these activities extend quantum education beyond formal degree programmes and provide accessible routes for students and professionals to engage with current developments in quantum technology.

\item Web: \url{https://qutechacademy.nl/}
\url{https://qutechacademy.nl/online-learning/online-courses/}
\url{https://www.qutube.nl/}

\item Contact email: \href{mailto:info-qutechacademy@tudelft.nl}{info-qutechacademy@tudelft.nl}

\end{itemize}

\subsubsection{Lecture Notes on Quantum Electrical Circuits}
\label{app:tu-delft:lecture-notes-on-quantum-electrical-circuits}

\begin{itemize}

\item Target group: MSc and PhD students and researchers

\item Description: his open-access textbook by A. Ciani, D. P. DiVincenzo and B. M. Terhal links circuit quantisation to superconducting device models~\cite{ciani2024lecture}. Its authors include researchers affiliated with TU Delft/QuTech and Forschungszentrum J\"ulich. It is used in Delft's Modelling of Superconducting Devices course (App.~\ref{app:tu-delft:modelling-of-superconducting-devices-ap3472}).

\item Web: \url{https://doi.org/10.59490/tb.85}

\end{itemize}

\subsubsection{qgym tutorial notebooks for quantum compilation}
\label{app:tu-delft:qgym-tutorial-notebooks-for-quantum-compilation}

\begin{itemize}

\item Target group: Students and researchers in computer science, machine learning and quantum engineering.

\item Description: qgym provides configurable environments for initial qubit mapping, routing and gate scheduling~\cite{qgym2023}. Jupyter notebooks prepared for an IEEE Quantum Week tutorial introduce training and benchmarking of reinforcement learning agents. Learners can vary the processor coupling graph or the agent's objective and compare the resulting circuits with a baseline compiler.

\item Web: \url{https://github.com/QuTech-Delft/qgym}
\url{https://qutech-delft.github.io/qgym/}

\item Contact person: Sebastian Feld

\item Contact email: \href{mailto:s.feld@tudelft.nl}{s.feld@tudelft.nl}

\end{itemize}

\subsubsection{Quantum Inspire}
\label{app:tu-delft:quantum-inspire}

\begin{itemize}

\item Target group: University students, educators, researchers, professionals and external learners.

\item Description: Quantum Inspire is a public quantum computing platform developed by QuTech (TU Delft and TNO) for education, research and experimentation. Its Tuna-5, Tuna-9 and Tuna-17 processors use transmon qubits and flux-tunable couplers. The QX emulator supports simulations of up to 26 qubits. Registered users can run circuits free of charge for eligible non-commercial educational and research purposes, subject to operational availability and applicable terms. Users can write cQASM and visualise circuits in the browser, or access the platform through its API and Python software development kit, with Qiskit and PennyLane integrations. The knowledge base and tutorial notebooks cover introductory concepts, elementary algorithms, hardware-aware transpilation, qubit characterisation and repetition codes. Mid-circuit measurements support exploration of dynamic circuits and selected error correction protocols. At TU Delft, students use Quantum Inspire in MSc courses, including QIST, and in quantum-related projects. Comparing simulated and measured results lets students investigate noise, device connectivity and experimental variability without operating cryogenic equipment or control electronics.

\item Web: \url{https://www.quantum-inspire.com/}

\item Contact person: Vivek Sinha

\item Contact email: \href{mailto:v.sinha@tudelft.nl}{v.sinha@tudelft.nl}

\end{itemize}

\subsection{HUN-REN Wigner Research Centre for Physics (Wigner)}

\subsubsection{QCanvas}
\label{app:wigner:qcanvas}

\begin{itemize}

\item Target group: Graduate and undergraduate students, secondary school students, educators

\item Description: QCanvas is a free, open-access web platform for teaching and learning quantum computing. It works as an infinite shared canvas, closer to Miro or Figma than to a code editor, so a whole lesson lives on one board, with explanatory text and diagrams next to circuits that students can edit, simulate and run. It covers both qubit and photonic circuits, extends through plugins, and can send circuits to real simulators and hardware.

\item Web: \url{https://www.qcanvas.org/}

\item Contact person: Zoltán Zimborás

\end{itemize}

\subsubsection{Quantum Circuit Repository (QCR)}
\label{app:wigner:quantum-circuit-repository-qcr}

\begin{itemize}

\item Target group: Researchers who want their work to be discoverable and reproducible, and educators looking for material they can reuse instead of rebuilding from scratch.

\item Description: QCR is an open repository for quantum circuits, algorithms, code and teaching material. Anything published there receives a permanent identifier, so it can be cited in a paper, linked from a course, and found again later by someone trying to reproduce the result.

\item Web: \url{https://qcrepository.org/}

\item Contact person: Zoltán Zimborás

\end{itemize}

\subsection{IQM Quantum Computers (IQM)}

\subsubsection{IQM Academy}
\label{app:iqm:iqm-academy}

\begin{itemize}

\item Target group: Anyone from newbies to quantum up to active researchers

\item Description: IQM Academy is a fully open, free learning platform for anyone interested in quantum computing. IQM Academy includes 13 learning modules with interactive widgets and exercises, covering topics ranging from introductory material to modules useful to researchers. Example modules include "Foundations of quantum computing," "Implementing textbook quantum algorithms," and "Quantum error correction." IQM Academy is intended to be approachable and interactive rather than encyclopedic. It focuses on high-level concepts that are useful on long time scales, and its aim is to give anyone the core information needed to dig into whatever topic they are interested in next. IQM Academy also includes a growing library of 20+ tutorial Jupyter notebooks which demonstrate concepts and workflows in practice on IQM's cloud quantum computers.

\item Web: \url{https://iqmacademy.com}

\item Contact person: Daniel Bulmash

\item Contact email: \href{mailto:daniel.bulmash@iqm.tech}{daniel.bulmash@iqm.tech}

\end{itemize}

\subsubsection{IQM Resonance}
\label{app:iqm:iqm-resonance}

\begin{itemize}

\item Target group: Anyone interested in running quantum circuits

\item Description: IQM Resonance is a cloud quantum computing service. It operates on a freemium model, allowing free circuit-level execution on three different quantum computers with up to 54 qubits in multiple topologies. Pulse-level access is available to premium users.

\item Web: \url{https://resonance.iqm.tech}

\end{itemize}

\subsection{Orange Quantum Systems (OrangeQS)}

\subsubsection{OrangeQS Juice \& Quantify}
\label{app:orangeqs:orangeqs-juice-quantify}

\begin{itemize}

\item Target group: University students and researchers working hands-on with superconducting qubits in a cryogenic R\&D setup.

\item Description: Juice is an open-source operating system that provides a unified control center for quantum R\&D and production workflows. It brings system monitoring, measurement control, and data analysis together in a clear dashboard environment that can be accessed and controlled remotely by multiple users. Users can create custom extensions using editable installs and open APIs that connect with their apps and services. Quantify is an essential part of Juice, used to communicate with control electronics and schedule experiments. Quantify was developed as an open-source, Python-based, high-level data acquisition framework for quantum-computing and solid-state physics experiments.

\item Web: \url{https://juice.orangeqs.com/}
\url{https://gitlab.com/orangeqs/juice}
\url{https://quantify-os.org/}
\url{https://gitlab.com/quantify-os/quantify}
\url{https://docs.orangeqs.com/}
\url{https://community.orangeqs.com/}

\item Contact person: Amber Van Hauwermeiren

\item Contact email: \href{mailto:amber@orangeqs.com}{amber@orangeqs.com}

\end{itemize}

\subsubsection{Virtual Quantum R\&D Lab}
\label{app:orangeqs:virtual-quantum-r-d-lab}

\begin{itemize}

\item Target group: University students with a desire to learn about characterization and tune-up of superconducting qubits in a cryogenic R\&D setup, but without access to the required infrastructure.

\item Description: Cryogenic hardware, RF equipment and quantum devices are difficult to access for students. Therefore OrangeQS is making a demo tool available, originally developed to showcase its OrangeQS Suite of frameworks and apps. In a pilot with Dutch Universities, the virtual Quantum R\&D Lab environment is being tested out for education. The following elements are interesting for education
\begin{itemize}
    \item Superconducting Qubit Tools: Documentation of SCQT, including 15 extensive tutorials on most basic and advanced single and multi-qubit experiments, making use of pulse-level simulator, based on Lindblad equation.
    \item GRACE: Documentation of the GRaph-based Automated Calibration Execution (GRACE) used to build a dependency graphs.
    \item Virtual Juice Box: A virtual server is created that imitates a lab computer(s) used to connect to components, store and process data. The folders on this virtual 'Juice Box' server are persistent, so users can create notebooks and store files. 
    \item Juice dashboard: System Overview, Service Logs, Task Manager, Fridge Monitor.
    \item Juice extensions: Instrument Monitor, Plot Monitor, Graph Monitor, Test Control.
    \item Tools: JupyterLab, InfluxDB, VS Code, Bluefors Control Software, Nextcloud, Qiskit.
Through a forum hosted by OrangeQS (\verb;https://community.orangeqs.com/;), the community can support students and teachers to understand, implement and  build on top of the expanding open-source frameworks Juice \& Quantify.
\end{itemize}

\item Web: \url{https://demo.orangeqs.com/}

\item Contact person: Amber Van Hauwermeiren

\item Contact email: \href{mailto:amber@orangeqs.com}{amber@orangeqs.com}

\end{itemize}

\subsection{Saarland University (UdS)}

\subsubsection{Self-study option for Introduction to Quantum Information}
\label{app:uds:self-study-option-for-introduction-to-quantum-information}

\begin{itemize}

\item Target group: Working professionals in computer science

\item Description: Materials of the upper-level undergraduate quantum inforamtion course are offered as a self-study deck with weekly consulations

\item Contact person: Frank Wilhelm-Mauch

\item Contact email: \href{mailto:f.wilhelm-mauch@fz-juelich.de}{f.wilhelm-mauch@fz-juelich.de}

\end{itemize}

\subsection{Walther Meissner Institute (WMI)}

\subsubsection{Superconducting quantum processors presented as exhibits}
\label{app:wmi:superconducting-quantum-processors-presented-as-exhibits}

\begin{itemize}

\item Target group: General public, students, school pupils, and visitors interested in science and technology.

\item Description: Superconducting quantum processors developed at WMI are presented as exhibits at the Deutsches Museum Nürnberg, the Futurium in Berlin, and the Heinz-Nixdorf MuseumsForum in Paderborn, as well as in the special exhibitions “Light and Matter” at the Deutsches Museum München (in collaboration with MCQST) and “Seeing the Unseen” at the ERES Foundation in Munich.  The chips provide visitors with a tangible example of quantum hardware and offer an insight into the physical implementation of superconducting quantum technologies. The exhibit helps connect ongoing research at WMI with a broader public audience by showcasing an actual device used in quantum research.

\item Contact person: Julius Feigl

\item Contact email: \href{mailto:julius.feigl@wmi.badw.de}{julius.feigl@wmi.badw.de}

\end{itemize}

\subsubsection{Booths at Public Science and Technology Events in Collaboration with MQV}
\label{app:wmi:booths-at-public-science-and-technology-events-in-collaboration-with-mqv}

\begin{itemize}

\item Target group: General public, families, school pupils, students, and people interested in science and technology.

\item Description: In collaboration with MQV, interactive booths at public events such as trade fairs, FORSCHA, and the Inselfest introduce visitors to the fundamentals of quantum computing and superconducting qubits. The activities explain how qubits differ from classical bits, how superconducting qubits are physically realized, and how they can be controlled to perform quantum operations. Through demonstrations and discussions with researchers, visitors can gain an accessible insight into the development and fabrication of superconducting quantum hardware.

\item Web: \url{https://www.munich-quantum-valley.de/education/outreach}

\item Contact person: Klaus Liegener, MQV

\item Contact email: \href{mailto:Klaus.Liegener@wmi.badw.de}{Klaus.Liegener@wmi.badw.de},
\href{mailto:info@munich-quantum-valley.de}{info@munich-quantum-valley.de}

\end{itemize}

\subsubsection{Open Day and TUM Campus Open Day}
\label{app:wmi:open-day-and-tum-campus-open-day}

\begin{itemize}

\item Target group: General public, prospective students, students, school pupils, and families.

\item Description: During the Tag der offenen Tür on 3 October and the TUM Campus Open Day, the WMI opens its research facilities to the public through scientific talks and guided laboratory tours. Visitors can learn about superconductivity and quantum technologies and gain insights into the research and experimental infrastructure used to develop superconducting qubits. The event provides a direct opportunity to explore the laboratories and learn how superconducting quantum devices are designed, fabricated, and investigated.

\item Web: \url{https://www.munich-quantum-valley.de/education/outreach}

\item Contact person: Klaus Liegener

\item Contact email: \href{mailto:Klaus.Liegener@wmi.badw.de}{Klaus.Liegener@wmi.badw.de}

\end{itemize}

\section{Miscellaneous: thesis work, internship, etc.}
\label{app:misc}

\subsection{Aalto University (Aalto)}

\subsubsection{Thesis work}
\label{app:aalto:thesis-work}

\begin{itemize}

\item Description: Aalto offers topics for BSc and MSc theses in the field of quantum, as well as special assignments. Both experimental and theoretical research work is available. It is possible to do the M.Sc. and Ph.D. thesis research in an industrial environment, with a thesis advisor from a company and a supervising professor from Aalto.

\item Web: \url{https://www.aalto.fi/en/study-at-aalto}

\item Contact person: group leaders

\end{itemize}

\subsubsection{Summer internships}
\label{app:aalto:summer-internships}

\begin{itemize}

\item Description: Summer internships are available for research work in quantum, covering typically 3 months in the summer.

\item Web: Web pages of the departments.

\item Contact person: group leaders

\end{itemize}

\subsection{Chalmers University of Technology (Chalmers)}

\subsubsection{Thesis work}
\label{app:chalmers:thesis-work}

\begin{itemize}

\item Description: Chalmers offers several BSc and MSc theses every year in both experiments and theory of quantum technology (mostly quantum computing). MSc theses can be carried out at companies. There are also industry PhD positions.

\item Web: \url{https://www.chalmers.se/en/centres/wacqt/education/master-thesis-work/}
\url{https://www.chalmers.se/en/research/centres/wacqt/industry-and-utilisation/partnership/}

\end{itemize}

\subsubsection{Internships}
\label{app:chalmers:internships}

\begin{itemize}

\item Description: Chalmers offers several internships every year in both experiments and theory of quantum technology (mostly quantum computing).

\end{itemize}

\subsection{Delft University of Technology (TU Delft)}

\subsubsection{Thesis work}
\label{app:tu-delft:thesis-work}

\begin{itemize}

\item Description: TU Delft and QuTech offer MSc thesis projects that allow students to work directly within active quantum research groups. In the MSc Applied Physics track ``Physics for Quantum Devices and Quantum Computing'', the thesis forms a major research component of the programme. The MSc Quantum Information Science \& Technology (QIST) likewise includes an extensive thesis project, following multidisciplinary coursework and team projects. Thesis topics can connect students to experimental and theoretical research across quantum hardware, quantum information, control, and quantum computing. QIST also offers a business-oriented route in which students can carry out an application-oriented research project in collaboration with a company. The business orientation pairs a 30~ECTS research thesis with 14~ECTS of business or entrepreneurship study, or an internship. The Applied Physics MSc has a separate 30~ECTS professional orientation. Its research and development route offers non-academic internships and systems engineering projects in which multidisciplinary teams address company-defined problems under academic guidance. Industry practitioners also contribute to assessment: Kelvin Loh and Adriaan Rol of Orange Quantum Systems served on the graduation committee for Arumugan's MSc thesis on superconducting qubit control pulse distortions~\cite{Arumugan2023}.

\item Web: \url{https://qutechacademy.nl/thesis-projects/}

\item Contact email: \href{mailto:info-qutechacademy@tudelft.nl}{info-qutechacademy@tudelft.nl}

\end{itemize}

\subsubsection{QIST Multidisciplinary Team Project (MDP)}
\label{app:tu-delft:qist-multidisciplinary-team-project-mdp}

\begin{itemize}

\item Description: The Multidisciplinary Team Project (QIST4500) is a 15~ECTS curricular activity that occupies a full academic quarter, the first quarter of the second year of the joint TU Delft--Leiden MSc QIST programme. Teams of four to five students from different educational backgrounds tackle open-ended challenges combining quantum technology with skills such as software development, mechanical or electrical engineering, systems thinking, design and education. The coordinators invite proposals from QuTech and beyond, including from academic and doctoral researchers and technical or support staff. Project providers typically meet their team for about an hour each week. Students define the problem, plan the work and develop a solution. Problem-statement and midterm reviews provide formative feedback before a summative final review. Students present their work, write a scientific report and reflect on collaboration and the societal and ethical implications of their design~\cite{Ercan2026Homologation}.

\emph{QI Buddy (2025).} QuTech reports that a student team built a prototype chat assistant and circuit builder for beginners using Quantum Inspire. Retrieval-augmented generation drew on curated documentation and tutorial notebooks. Users could inspect, edit and test Qiskit circuits generated from natural-language requests before submitting them for execution. The team evaluated the prototype through technical benchmarks and user feedback. In a quantum phase estimation exercise, students identified and corrected a logical error in generated code and compared the QX emulator results with measurements from Tuna-5.

\emph{Quantum Optimizer Workflow (2026).} A second team explored how a conversational interface could guide users through combinatorial optimisation. The prototype supported Max-Cut, travelling salesman and knapsack problems. A language model helped interpret user inputs and suggest parameters, while deterministic software formulated the mathematical problem and constructed the QAOA circuit. The workflow linked parameter initialisation, classical optimisation, quantum error mitigation and interpretation of results. Students integrated the Tuna-17 backend and constructed a noise model from published calibration data. They ran experiments on the physical processor, but limited availability and long waits prevented completion of the hardware dataset. Their systematic comparisons therefore used simulation. The QI Buddy team presented its work at Tools from the Quantum Industry in December 2025, and the QAOA team presented at the Delft Quantum Showcase in October 2026.

\item Web: \url{https://www.studyguide.tudelft.nl/courses/study-guide/educations/31354}

\item Contact person: Alexandre Artaud  and Christian Andersen

\item Contact email: \href{mailto:a.a.f.m.artaud@tudelft.nl}{a.a.f.m.artaud@tudelft.nl},
\href{mailto:c.k.andersen@tudelft.nl}{c.k.andersen@tudelft.nl}

\end{itemize}

\subsubsection{Bachelor end projects in hardware-aware quantum compilation}
\label{app:tu-delft:bachelor-end-projects-in-hardware-aware-quantum-compilation}

\begin{itemize}

\item Description: Training path: Computer Science and Engineering BSc, CSE3000 Research Project. Five projects completed in June 2026 under the joint mentorship of Sebastian Feld, Akash Kundu and M. T. J. Spaan examined how compilation objectives translate into decisions by a classical learning agent. Durmaz varied the gates visible to a router and the SWAP operations it could choose~\cite{Durmaz2026}. Lentini compared placement rewards based on distance and fidelity against downstream circuit quality~\cite{Lentini2026}. Govenko tested whether progressively larger training topologies helped a mapping agent generalise~\cite{Govenko2026}. Pietrzak used gate commutation and calibration information to schedule circuits~\cite{Pietrzak2026}. Cernatinschi compared routing objectives based on SWAP count and schedule length, testing the trade-off in heuristic and learning-based routers~\cite{Cernatinschi2026}. Together the projects illustrate how students specify actions, observations and rewards, select a baseline and test whether a convenient metric captures the physical objective.

\item Contact person: Sebastian Feld

\item Contact email: \href{mailto:s.feld@tudelft.nl}{s.feld@tudelft.nl}

\end{itemize}

\subsection{IQM Quantum Computers (IQM)}

\subsubsection{IQM Spark}
\label{app:iqm:iqm-spark}

\begin{itemize}

\item Description: IQM Spark is a 5-qubit quantum computer which is purchased by and installed at the educational institution. Spark is intended to enable both researchers and students to work hands-on at any level of the stack. In addition to circuit execution through standard SDKs, pulse-level access is available through IQM’s open source library IQM Pulla, enabling a wide range of physics- and calibration-related experiments. Institutions have full ownership over the machine and can also choose to allow students access to the control software and electronics racks, enabling educational activities at the instrument level.

\item Web: \url{https://iqm.tech/products/iqm-spark/}

\end{itemize}

\subsection{Technical University of Munich / Walther Meissner Institute (TUM/WMI)}

\subsubsection{Thesis work}
\label{app:tum-wmi:thesis-work}

\begin{itemize}

\item Description: WMI offers BSc, MSc, and PhD projects covering a broad range of topics, including fabrication, measurement and control, design, new architectures, applications, and theory. PhD projects can focus on a single area or combine different fields. Shared PhD projects with industry partners, e.g. ZI and Infineon, provide opportunities for students to conduct research at the interface between academic research and industrial development.

\item Web: \url{https://www.wmi.badw.de/career}

\item Contact email: \href{mailto:applications@wmi.badw.de}{applications@wmi.badw.de}

\end{itemize}

\subsubsection{TUM PREP}
\label{app:tum-wmi:tum-prep}

\begin{itemize}

\item Description: The Practical Research Experience Program (TUM PREP) offers outstanding Bachelor’s and Master’s students from selected partner universities in North America, Imperial College London, and Nanyang Technological University in Singapore the opportunity to spend approximately eight weeks at TUM working on a predefined research project. Participants work in small research teams under the supervision of TUM researchers, gaining practical experience in an academic research environment while developing their scientific and methodological skills.

\item Web: \url{https://www.international.tum.de/global/prep/}

\item Contact email: \href{mailto:prep@tum.de}{prep@tum.de}

\end{itemize}


\bibliography{references}

\end{document}